\documentclass[12pt]{amsart}
\usepackage{amsthm}
\usepackage{fullpage}
\usepackage[utf8]{inputenc}
\usepackage[english]{babel}
\usepackage{amsmath, amssymb, dsfont, stmaryrd }
\usepackage{mathrsfs, enumerate, csquotes, color,float}
\newcommand{\abs}[1]{\left\lvert#1\right\rvert}
\usepackage[hidelinks]{hyperref}
\usepackage{tikz,pgfplots}
\pgfplotsset{%
	every x tick/.style={black, thin},
	every y tick/.style={black, thick},
	every tick label/.append style = {font=\footnotesize},
	every axis label/.append style = {font=\footnotesize},
	compat=1.12
}

\usetikzlibrary{math} 

\renewcommand{\vec}[1]{\mathbf{#1}}

\newcommand{\R}{\mathbb{R}}
\DeclareMathOperator{\supp}{supp}
\DeclareMathOperator{\dist}{dist}

\renewcommand{\leq}{\leqslant}	
\renewcommand{\geq}{\geqslant}

\DeclareMathOperator{\Id}{Id}
\newcommand{\N}{\mathbb{N}}

\newcommand{\C}{{\mathbb C}}

\newcommand{\D}{\mathrm{D}_{\rm Airy}}

\newtheorem{theorem}{Theorem}[section]

\newtheorem{lemma}[theorem]{Lemma}
\newtheorem{corollary}[theorem]{Corollary}
\newtheorem{proposition}[theorem]{Proposition}
\theoremstyle{definition}
\newtheorem{definition}[theorem]{Definition}
\newtheorem{remark}[theorem]{Remark}

\makeatletter

\@addtoreset{equation}{section}
\makeatother

\newcommand{\DL}{\mathrm{D}_L}

\newcommand{\phiwkb}{\varphi^{\rm wkb}_h}
\begin{document}
	
	\title{WKB approximations for semiclassical Schrödinger operators on planar domains with linear electric potentials}

	\author[M. Averseng]{Martin Averseng} 
	\address[M. Averseng]{Univ Angers, CNRS, LAREMA, F-49000 Angers, France}
	\email{martin.averseng@univ-angers.fr}

	\author[N. Frantz]{Nicolas Frantz} 
	\address[N. Frantz]{Univ Angers, CNRS, LAREMA, F-49000 Angers, France}
	\email{nicolas.frantz@univ-angers.fr}

	\author[F. Moncler]{François Moncler} 
	\address[F. Moncler]{Univ Angers, CNRS, LAREMA, F-49000 Angers, France}
	\email{francois.moncler@univ-angers.fr}
	
	\author[N. Raymond]{Nicolas Raymond}
	\address[N. Raymond]{Univ Angers, CNRS, LAREMA, Institut Universitaire de France, F-49000 Angers, France}
	\email{nicolas.raymond@univ-angers.fr}

	\begin{abstract}
		We consider the Dirichlet realization of 
		$\mathscr{L}(h) = -h^2 \Delta + x_1$ in a domain $\Omega \subset \mathbb{R}^2$ which admits a unique non-degenerate left-most point $x^* \in \partial \Omega$. Assuming that $\partial \Omega$ is sufficiently flat, we construct a WKB approximation of the groundstate $\Psi_h$ as $h \to 0$, and show that this approximation is asymptotically equivalent to the pointwise values of $\Psi_h$ in a tubular neighborhood of the boundary, of size $O(h^{2/3})$ in the normal direction and $O(1)$ in the tangential direction. In particular, we fully characterize the exponential decay of $\Psi_h$ along the tangential direction, refining results following from semiclassical Agmon estimates. The decay in the tangential direction is of the form $e^{-(\varphi_0 + h^{2/3}\varphi_1)/h}$, where $\varphi_0$ corresponds to the expected geodesic distance under the standard Agmon metric, while the second term $\varphi_1$ is negative near $x^*$ and appears to be a ``purely quantum'' contribution.  As an application, we prove a semiclassical tunneling result when $\mathscr{L}(h)$ is defined on a domain $\Omega$ that is symmetric about the $x_1$-axis. 
	\end{abstract}

	\maketitle

	\section{Main result and discussion}
	
	We start by stating our main result in \S\ref{sec:statement} before discussing related literature in \S\ref{sec:literature}. 
	
	\subsection{Statement of the main result}
	\label{sec:statement}
	
\begin{figure}
		\includegraphics*[width=0.4\textwidth]{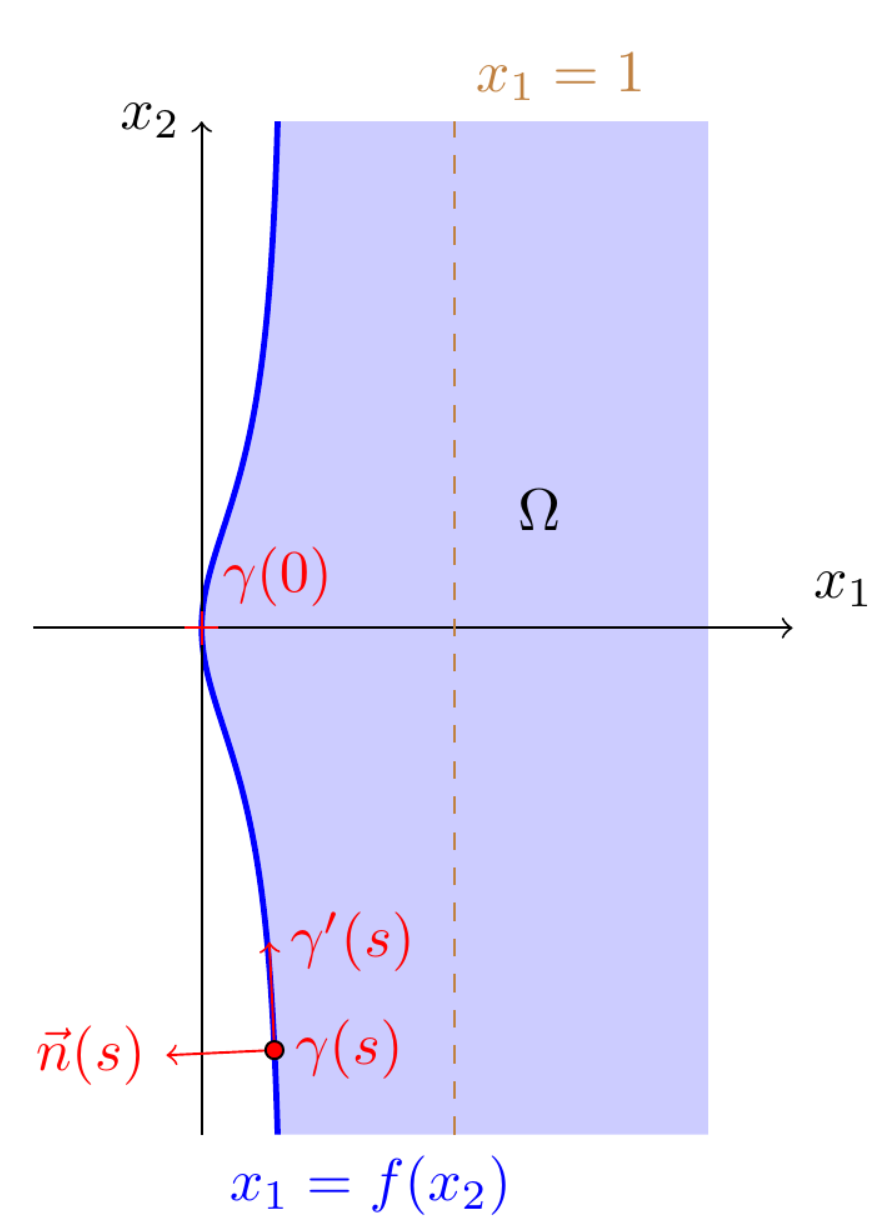}
		\caption{Sketch of an admissible domain}
		\label{fig:admissible}
	\end{figure}

	The class of domains considered in this paper are the {\em admissible domains} in the sense of the following definition (see Figure~\ref{fig:admissible}).	
	\begin{definition}[Admissible domain]
		\label{def:admissible}
		An open set $\Omega \subset \R^2$ is {\em admissible} if it is of the form $\Omega = \{(x_1,x_2) \,|\, x_1 > f(x_2)\}$, where $f$ lies in the space $C^\infty_{\rm bounded}(\R)$ of smooth bounded functions with bounded derivatives of any order, and satisfies
		$0 \leq f \leq 1$, $f(0) = f'(0) = 0$, $f''(0) > 0$ and $\liminf_{|x_2|\to \infty} f(x_2) > 0$. 
	\end{definition}

	Given $\Omega$ an admissible domain and $h > 0$, we consider the unbounded operator 
	\begin{equation}
	\label{eq:defL_1}
	(\mathscr{L}(h) u)(x) = -h^2 \Delta u(x) + (x \cdot \vec e_1) u(x)
	\end{equation}
	(where $\vec e_1$ is the first vector of the canonical basis of $\R^2$), with domain 
	\begin{equation}
	\label{eq:defL_2} 
	\mathrm{D}_{\mathscr{L}} := \{u \in H^2(\Omega) \cap H^1_0(\Omega) \,\,\mid \,\, (x \cdot \vec e_1) u \in L^2(\Omega)\}\,.
	\end{equation}
	By the analysis in \cite{CoKrPeRaySt:22}, the bottom of the spectrum of $\mathscr{L}(h)$ is discrete. For $h$ small enough, the smallest eigenvalue $\lambda(h)$ is simple and admits the asymptotic expansion 
	\begin{equation}
	\label{eq:asymptotic_lambda(h)}
	\lambda(h) = |z_1|h^{2/3} + h\sqrt{\frac{\kappa_0}{2}} + O(h^\frac43)
	\end{equation}
	where $z_1 \approx -2.33811$ is the largest zero of the Airy function $\textup{Ai} : \R \to \mathbb{R}$ and $\kappa_0$ is the curvature of $\partial \Omega$ at its left-most point.  Moreover, from the min-max principle and Kato's inequality \cite[Lemma A]{kato1973Schrodinger}, if $\Psi_h$ is an eigenfunction of $\mathscr{L}(h)$ associated to the bottom eigenvalue $\lambda(h)$, then so is $|\Psi_h|$. Hence, for $h$ small enough, there exists a unique $L^2$-normalized and non-negative eigenfunction $\Psi_h$ of $\mathscr{L}(h)$ associated to $\lambda(h)$, which we call the {\em groundstate} of $\mathscr{L}(h)$. 
	The main results of this paper, Theorem~\ref{thm:main_part1} and Corollary \ref{cor:main} below, give a WKB approximation of this groundstate as $h \to 0$. 
	
	For reasons discussed below, our approach requires the boundary $\partial \Omega$ to be sufficiently flat. To quantify this notion, we introduce some notation. If $\Omega$ is admissible, one can define a unique parametrization $\gamma : \R \to \R^2$ of $\partial \Omega$ such that $\|\gamma'(s)\| = 1$ for all $s \in \R$, $\gamma(0) = (0,0)$ and $\gamma'(0) = \vec e_2$ (see Figure \ref{fig:admissible}). We denote by $\vec n(s)$ the outward-pointing unit normal vector to $\partial \Omega$ at $\gamma(s)$ and let
	$$\kappa(s) :=  \textup{det}(\gamma'(s),\gamma''(s))$$
	be the oriented curvature. 
	With these conventions, one can check that $\kappa(0) > 0$ and that the following identities hold
	\begin{equation}
		\label{eq:Frenet}
		\gamma''(s) = -\kappa(s) \vec n(s)\,, \quad \vec n'(s) = \kappa(s)\gamma'(s) \qquad \forall s \in \R.
	\end{equation}
	\begin{definition}[$R$-flat boundary]
		\label{def:Rflat}
		For $R > 0$, we say that $\partial\Omega$ is {\em $R$-flat} if
		\begin{itemize}
			\item[(i)]  $|\kappa(s)| \leq R^{-1}$ for all $s \in \R$.
			\item[(ii)] $|\mathbf{n}(s)-\mathbf{n}(0)|\leq R^{-1}$  for all $s \in \R$.\footnote{In fact, the condition (ii) is somewhat superfluous, because for $R > 2$, one can show that (i) implies $|\mathbf{n}(s)-\mathbf{n}(0)| \leq \frac{2}{R}$ for all $s \in \R$.}
		\end{itemize}
	\end{definition}
	Note that, given an admissible domain $\Omega_1$ and $R > 0$, one obtains a new admissible domain $\Omega_\lambda$ with an $R$-flat boundary by flattening $\Omega_1$ along the $x_1$ direction, \emph{i.e.}, by applying the  transformation $(x_1,x_2) \mapsto  (\lambda x_1,x_2)$ for  $\lambda \in (0,1)$ small enough. 
	
	If $\Omega$ has an $R$-flat boundary, then $\partial \Omega$ admits a uniformly wide tubular neighborhood, in the sense that the map
	\begin{equation}
	\label{eq:defPhi}
	X : \R \times [0,\tfrac{R}{2}] \to \R^2\,, \qquad 
	X(s,t) :=  \gamma(s) - t \vec n(s)
	\end{equation}
	(where $s$ and $t$ stand for the tangential and normal coordinate, respectively) induces a smooth diffeomorphism on its image, with $X(\mathbb{R} \times \{0\}) = \partial \Omega$ (see Lemma \ref{lem:tubular} below). We denote by $\Omega_R := X(\R \times (0,\tfrac{R}{2})) \subset \Omega$ the corresponding open tube. Under this diffeomorphism, the electric potential $x \cdot \vec e_1$ becomes $V(s) + t \alpha(s)$, where
	\begin{equation}
	\label{eq:defValpha}
	V(s) := \gamma(s) \cdot \vec e_1\,, \quad \alpha(s) := -\vec n(s) \cdot \vec e_1\,.
	\end{equation}
	We also introduce  
	\begin{equation}
	\label{eq:def_omega}
	\omega(s) := \alpha(s) - 2 \kappa(s)V(s)\,.
	\end{equation}
	Using \eqref{eq:Frenet}, one finds the following asymptotic expansions when $s \to 0$:
	\begin{equation}
		\label{eq:asymptotics_Valphaomega}
		V(s) = \frac{\kappa(0)}{2}s^2 + O(s^3)\,, \quad \alpha(s) = 1 - \frac{\kappa(0)^2}{2}s^2\,, \quad \omega(s) = 1 - \frac{3\kappa(0)^2}{2} s^2 + O(s^3).
	\end{equation}

	For any point $x = X(s,t)$ in the tube $\Omega_R$, we define a WKB Ansatz of the form
	\begin{equation}
		\label{eq:Ansatz_N}
		\Psi^{\rm wkb}_h(x) = \frac{e^{-\phiwkb(s)/h}}{\sqrt{1 - t \kappa(s)}} (a_0(s,h^{-2/3}t) + h^{1/3}a_1(s,h^{-2/3}t) + \ldots + h^{N/3} a_N(s,h^{-2/3}t))
	\end{equation}
	where the {\em WKB phase} $\phiwkb$ is $h$-dependent and given by  
	\begin{equation}
	\label{eq:def_phiwkb}
	\phiwkb(s) := \varphi_0(s) + h^\frac23 \varphi_1(s)\,,
	\end{equation}
	\begin{equation}
	\label{eq:def_phi0phi1}
	\varphi_0(s) := \left|\int_{0}^s \sqrt{V(u)}\,du\right|\,, \quad \varphi_1(s) := |z_1|\int_{0}^s \frac{\omega(u)^{\frac23}-1}{2 \varphi_0'(s)}\,du,
	\end{equation}
	and the functions $a_0,\ldots,a_N$ belong to $C^\infty(\R; \mathscr{S}(\overline{\R_+}))$ (where $\mathscr{S}(\overline{\R_+})$ stands for the set of restrictions to $\R_+$ of functions in the Schwartz class $\mathscr{S}(\R)$) and satisfy the Dirichlet condition at $t = 0$, i.e,
	\begin{equation}
	\label{eq:dir_an}
	a_0(s,0) = \ldots = a_N(s,0) = 0 \quad \textup{for all } s \in \R.
	\end{equation}
	 By abuse of notation, we will also write 
	$\phiwkb(x) := \phiwkb(s)$ when $x = X(s,t)$. The function $a_0$ is explicitly given by 
	\begin{equation}
			\label{eq:def_a0_intro}
			a_0(s,t)=\omega(s)^{\frac16}\mathrm{Ai}\left(\omega(s)^{\frac13} t - |z_1| \right)  f_0(s)\,,
		\end{equation}
		\begin{equation}
			\label{eq:def_f0_intro}
			f_0(s) = \exp \left(-\int_{0}^s \frac{\varphi_{0}^{\prime\prime}(u)-\sqrt{\tfrac{V''(0)}{2}}}{2\varphi_{0}^{\prime}(u)} \, du\right).
		\end{equation}

	To state our result, we use the notation
	$$\|f\|_{W^{M,\infty}(U)} := \sup_{x \in U} \max_{|\alpha|\leq M} |\partial^\alpha f(x)|\,, \quad \partial^\alpha := \partial_{x_1}^{\alpha_1} \partial_{x_2}^{\alpha_2}.$$
	\begin{theorem}[WKB approximation]
		\label{thm:main_part1}
		Given $A > 0$, there exists $R > 0$ such that the following holds. Let $\Omega$ be an admissible domain with an $R$-flat boundary and let $\mathscr{L}(h)$ be defined by \eqref{eq:defL_1}--\eqref{eq:defL_2}. Then for every $M \in \mathbb{N} = \{0,1,2,\ldots\}$, there exists $N \in \mathbb{N}$, $(\Psi^{\rm wkb}_h)_{h > 0}$, and an Ansatz of the form \eqref{eq:Ansatz_N} satisfying 
			\begin{equation}
				\|e^{\phiwkb/h}(\Psi_h -\Psi^{\rm wkb}_h)\|_{W^{M,\infty}(\mathcal{K})} = O(h^M) \quad \textup{ as } h \to 0
			\end{equation}
		for any compact set $\mathcal{K} \subset X([-A,A] \times [0,\tfrac{R}{2}))$, where for each $h > 0$, $\Psi_h$ is an eigenfunction of $\mathscr{L}(h)$ associated to its bottom eigenvalue $\lambda(h)$.  
	\end{theorem}
	
	\begin{corollary}[Pointwise asymptotics for the groundstate]
		\label{cor:main}
		Under the same assumptions as in Theorem \ref{thm:main_part1}, for all $(s,t) \in [-A,A] \times (0,+\infty)$, the groundstate of $\mathscr{L}(h)$ satisfies
		$$\Psi_h(X(s,th^{2/3})) \underset{h \to 0}{\sim} \frac{a_0(s,t)}{C_{\rm Ai} h^{\frac7{12}}}\exp\left(-\frac{\varphi_0(s)+ h^{\frac23} \varphi_1(s)}{h}\right).$$
	\end{corollary}
	
	\begin{remark}~
	\begin{enumerate}[1.]
	\item  From \eqref{eq:asymptotics_Valphaomega}, the asymptotic behavior of $\varphi_0$ and $\varphi_1$ as $s \to 0$ is
		\begin{equation}
			\label{eq:asymptotics_phi0phi1}
			\varphi_0(s) = \frac12 \sqrt{\frac{\kappa(0)}{2}}s^2 + O(s^3)\,, \quad \varphi_1(s) = - |z_1|\left(\frac{\kappa(0)}{2}\right)^{3/2}s^2 + O(s^3).
		\end{equation}
	In particular, $\varphi_1(s) < 0$ for $s \in [-s_0,s_0]\setminus \{0\}$, $s_0 > 0$ small enough. Thus, the contribution $e^{-\varphi_1/h^{1/3}}$ cannot be neglected in Corollary \ref{cor:main}. 
	\item The function $\varphi_0$ has a standard interpretation in terms of the Agmon metric, whereas the second term $h^{2/3}\varphi_1$ seems to represent a ``purely quantum'' contribution, as discussed in more details below. 
	\item Corollary \ref{cor:main} is a tunneling result: it shows that the groundstate is exponentially small {\em but non-zero} far from the leftmost point of $\Omega$. In \S\ref{sec:tunneling}, we apply Theorem \ref{thm:main_part1} to deduce a splitting formula for the first two eigenvalues when $\Omega$ is a symmetric domain about the horizontal axis with two non-degenerate left-most points (see Figure \ref{fig:double_well} and Theorem \ref{thm:tunnel}). 
	\item The exponent $\frac7{12} = \frac{\frac12 + \frac23}{2}$ comes from the $L^2$ normalization and the fact the groundstate is concentrated in a region of size $O(h^{1/2})$ in the tangential variable and $O(h^{2/3})$ in the normal variable.
	\item The assumption of $R$-flatness is used mainly to ensure the existence of a tubular neighborhood of $\partial \Omega$ extending sufficiently far in the $x_1$-coordinate, see Lemma \ref{lem:penetration_depth}. We can then replace the operator $\mathscr{L}(h)$ by the Dirichlet realization of $-h^2\Delta + x_1$ in the tube $\Omega_R$, up to small errors (as shown with a crude Agmon estimate in \S \ref{sec:tube}). 
	\item If we drop the assumption that $\partial \Omega$ is sufficiently flat, it is possible (but beyond the scope of this paper) to show a similar result for $s$ in a sufficiently small interval $[-s_0,s_0]$. 
	\end{enumerate}
	\end{remark}

	\subsection{Discussion of Theorem \ref{thm:main_part1} and related results}
	\label{sec:literature}
	The spectrum of semiclassical Schrödinger operators with linear electric potential (also known as Stark Hamiltonians) has been recently studied in \cite{CoKrPeRaySt:22,read2026stark} (in dimension 2) and \cite{fahs2023semiclassical} (in arbitrary dimension). The semiclassical limit $h \to 0$ corresponds to the regime of strong electric fields, and the accurate computation of eigenvalue shifts induced by such fields plays an important role in applications, \emph{e.g.}, for quantum confined semiconductor devices. For a more complete discussion of the physical motivation and literature, we refer to \cite{CoKrPeRaySt:22,fahs2023semiclassical}. Let us also mention that the results of \cite{CoKrPeRaySt:22} have been used to propose a new quantum probing method in \cite{Pedersen2022}. 
	
	In \cite{CoKrPeRaySt:22}, the Dirichlet realization of $-h^2 \Delta + x_1$ is considered on a bounded domain with a non-degenerate left-most point, and a two-term asymptotic expansion of its $n$ bottom eigenvalues is derived for any $n \in \mathbb{N}$. The work \cite{read2026stark} also gives the asymptotics of the number of low-lying eigenvalues in the semiclassical limit. The results of \cite{CoKrPeRaySt:22} are generalized in \cite{fahs2023semiclassical} to arbitrary space dimension, with an asymptotic expansion of the $n$ bottom eigenvalues to all orders. Such asymptotic expansions are essentially obtained by using the Taylor approximation of the operator near the left-most point of the boundary in tubular coordinates. The main challenge is to justify these approximations; for this, one of the main tool is the theory of {\em Agmon estimates}. 
	
	Agmon estimates also play a central role in the present work. They quantify the exponential decay at infinity of eigenfunctions of Schrödinger operators with confining potentials. They were developed by Agmon in \cite{agmon1982lectures}, following work by O'Connor \cite{oconnor1973exponential} and Combes and Thomas \cite{combes1973asymptotic}. When applied in the semiclassical regime, these estimates also lead to exponential decay in bounded regions as $h \to 0$, an idea pioneered by Helffer and Sjöstrand in \cite{helffer1984multiple}. The principle can be roughly summarized as follows: for a Schrödinger operator $-h^2 \Delta + U$ on a domain $\Omega$, if the real-valued potential $U \geq 0$ admits a unique non-degenerate global minimum at a point $x^* \in \Omega$, then the groundstate $\Psi_h$ satisfies $e^{\frac{(1 - \varepsilon) \Phi}{h}} \Psi_h \in L^2$ (with a uniform bound on this $L^2$ norm as $h \to 0$) for any $\varepsilon > 0$, where $\Phi(x)$ is the distance from $x$ to $x^*$ in the Agmon metric $U(x)\,dx^2$. An equivalent definition of $\Phi$, via the Hamiltonian theory of geometric optics (see for instance \cite{lanczos1970variational}), is through the eikonal equation 
	$$|\nabla \Phi(x)|^2 = U(x)\,, \quad \Phi(x^*) = 0,$$
	which appears in the identity
	$$\textup{Re}(e^{\Phi/h} (-h^2\Delta + U) e^{-\Phi/h}) = -h^2 \Delta + U - |\nabla \Phi|^2$$
	(observe that with $\Phi$ replaced by $\Phi_\varepsilon := (1 - \varepsilon)^{1/2} \Phi$, one obtains $-h^2 \Delta + \varepsilon U$, which is again a Schrödinger operator with a confining potential, and this is the basic idea to obtain the Agmon estimate).  If the minimum of $U$ is reached on the boundary, \emph{i.e.}, $x^* \in \partial \Omega$, then the corresponding result \cite[Theorem 1.5]{agmon1982lectures} is that $e^{\frac{(1-\varepsilon) \Phi_\Omega}{h}} \Psi_h \in L^2(\Omega)$ (again, uniformly as $h \to 0$) for all $\varepsilon > 0$, where $\Phi_\Omega(x)$ is again the distance from $x$ to $x^*$ in the Agmon metric, but with geodesics restricted to remain in $\overline{\Omega}$ (Agmon showed in \cite[Theorem 1.4]{agmon1982lectures} that $\Phi_\Omega$ again satisfies a suitable eikonal inequality). In case where $x^* \in \Omega$, it is in fact known that the groundstate has the form $\Psi_h(x) = e^{-\Phi(x)/h}a_h(x)$ for some polynomially bounded amplitude $a_h(x)$ (this can be shown using WKB approximations, see for instance \cite[Chapter 3]{dimassi1999spectral}). In particular, the Agmon distance $\Phi$ completely describes the exponential localization. But to the best of our knowledge, the same is not known in the second case $x^* \in \partial \Omega$, and in fact, Corollary \ref{cor:main} shows that this is not true in one of the simplest instances of the problem (namely, with $U(x) = x_1$ and $\Omega$ an admissible domain). 
%
	
	Corollary \ref{cor:main} 
	shows that the sharp decay is of the form $e^{-(\varphi_0(s) + h^{2/3}\varphi_1(s))/h}$. The first term $\varphi_0$ corresponds to the Agmon distance $\Phi_\Omega$ discussed above: indeed, under our $R$-flatness assumption, one can show that any geodesic between the origin and a point $x \in \partial \Omega$ lies entirely in $\partial \Omega$ (we outline an argument in Appendix \ref{app:geodesics}), and for $x = X(s,0)$, the geodesic distance to the origin is then given by $\Phi_\Omega(x) = \int_{0}^s \sqrt{V(u)}\,du = \varphi_0(s)$. But to obtain the sharp exponential decay, one must include the   ``correction'' term $e^{-\varphi_1(s)/h^{1/3}}$. By \eqref{eq:asymptotics_phi0phi1}, $\varphi_1(s)$ is strictly negative for $s \neq 0$ small enough; hence, roughly speaking, the Agmon distance $\Phi_\Omega$ alone overestimates the true exponential decay by an infinitely large factor as $h \to 0$. 
	The expression of $\varphi_1$, and more specifically its dependence on the zero of the Airy function, hints at the fact that this term is imputable to the Dirichlet boundary condition. We show that the correct weight function $\Phi$ is governed by the solution of a sort of ``quantized eikonal inequality'' of the form
	\begin{equation}
		\label{eq:Q_eikonal}
		\lambda_1\left(\mathscr{A}^\Phi(s;h)\right) - \lambda(h) \geq 0,
	\end{equation}
	where $\mathscr{A}^\Phi(s;h)$ is the Dirichlet realization of
	$$\mathscr{A}^\Phi(s;h) = -h^2\partial_t^2 + t \alpha(s) + V(s) - \lambda(h) - \frac{\Phi'(s)^2}{(1 - t \kappa(s))^2}$$ 
	acting on $L^2(\R_+)$, and $\lambda_1(\mathscr{A}^\Phi(s;h))$ denotes its smallest eigenvalue. Showing Agmon estimates for weights that satisfy this type of inequalities is one of the main novelties of the present work. We also note that eq.~\eqref{eq:Q_eikonal} could be interpreted as requiring the positivity of the principal operator-valued symbol of $e^{\Phi/h}(\mathscr{L}(h)-\lambda)e^{-\Phi/h}$, with the partial quantification only with respect to the tangential variable. 
	
	Recently, Agmon estimates for a flat Bloch-Torrey operator (replacing $x_1$ by $ix_1$ in the definition of $\mathscr{L}(h)$, and discarding curvature terms when expressing this operator in tubular coordinates) were established in \cite{AFHR2025b}. A natural question is whether one can improve that result to include a $h^{2/3}$ contribution as in the present self-adjoint case.

	\subsection{Outline of the paper}

	In \S\ref{sec:tube}, we use normal coordinates in a tubular neighborhood of $\partial \Omega$ to reduce the study of $\mathscr{L}(h)$ to that of an operator $L(h)$ acting on the flat strip $\R \times (0,\tfrac{R}{2})$, using a ``crude'' Agmon estimate to control the truncation errors. In \S\ref{sec:WKB}, we construct WKB quasimodes for $L(h)$. In \S\ref{sec:tangential_ellip}, we prove the ellipticity of $e^{\phi/h}(L(h)-\lambda)e^{-\phi/h}$ for weight functions $\phi$ that satisfy a suitable version of the quantized eikonal inequality \eqref{eq:Q_eikonal}. In \S\ref{sec:subsolution}, we construct a particular such weight function. In \S\ref{sec:proofs}, we use these tools to prove Theorem \ref{thm:main_part1} and Corollary \ref{cor:main}. Finally, we present an application to tunneling in \S\ref{sec:tunneling}.

	\subsection*{Acknowledgement}
	
	N.F. thanks the Région Pays de la Loire for the Connect Talent Project HiFrAn 2022 07750 led by Clotilde Fermanian Kammerer. This work was also supported by the ANR-25-CE40-7296 grant (La Gabare).

	\subsection*{Use of AI}
	
	This paper was realized without the use of any AI software. 
	
	\section{Reduction to a tubular neighborhood}
	\label{sec:tube}
	
	The main result of this section, Proposition \ref{prop:reduction_tube} below, reduces the study of the operator $\mathscr{L}(h)$ to that of an operator $L(h)$ corresponding, via a change of coordinates, to the Dirichlet realization of $-h^2 \Delta+ x_1$ in a tubular neighborhood of $\partial \Omega$. The neighborhood is given by the following result.
		
	\begin{lemma}
		\label{lem:tubular}
		Let $\Omega$ be an admissible domain with an $R$-flat boundary. Then the tubular coordinates defined by the map $X$ of \eqref{eq:defPhi} give rise to an injective map 
		$$X : \R \times [0,\tfrac{R}{2}] \to X(\R \times [0,\tfrac{R}{2}])$$
		with Jacobian determinant
		\begin{equation}
			\label{eq:defm}
			|\textup{det}\, D X(s,t)| = m(s,t) := 1 - t \kappa(s) \geq \frac12.
		\end{equation}
		Moreover, denoting by $\Omega_R$ the open tube
		$$\Omega_R := X\big(\R \times (0,\tfrac{R}{2})\big),$$
		one has $\Omega_R \subset \Omega$,  $\partial \Omega = X(\R \times \{0\})$ and $ \partial \Omega_R$ is the disjoint union $\partial \Omega \cup X\big(\R \times \{\tfrac{R}{2}\}\big)$.   
	\end{lemma}
	The proof is presented in Appendix \ref{app:tube}.
	We introduce the following unitary transformation
	\begin{equation}
		\label{eq:def_Uphi}
		\mathcal{U}_X : L^2(\Omega)\to L^2(\R \times (0,\tfrac{R}{2}))\,, \quad (\mathcal{U}_X f)(s,t) := m(s,t)^{1/2} f(X(s,t)).
	\end{equation}
	Under this transformation, the operator $-h^2 \Delta + x_1$ becomes the operator $L(h)$ that we introduce now.
	\begin{definition}[The operator $L(h)$]
	\label{def:L(h)}
	Let $\Omega$ be an admissible domain with an $R$-flat boundary. For all $(s,t) \in \mathbb{R} \times [0,\tfrac{R}{2}]$, let $m(s,t)$ be defined by \eqref{eq:defm}. 
	The {\em flat operator} $L(h)$ is the unbounded operator on $L^2(\R \times (0,\tfrac{R}{2}))$ (with the usual inner product) defined by 
	$$L(h) = (hD_t)^2  + (m^{-1/2} (hD_s)m^{-1/2})^2+ t\alpha(s) + V(s) - \frac{h^2 \kappa(s)^2}{4 m(s,t)^2}$$
	(where we use the notation $D_t := \frac{1}{i} \partial_t$ and similarly for $D_s$, with $(s,t) \in \mathbb{R} \times (0,\tfrac{R}{2})$ the tangential and normal coordinates)
	with domain 
	$$\mathrm{D}_{L}(R) := H^2(\R \times (0,\tfrac{R}{2})) \cap H^1_0(\R \times (0,\tfrac{R}{2})).$$
	\end{definition}
	
	Note that we impose Dirichlet conditions on the domain of $L(h)$, not only on the ``left'' side of the strip, $\R \times \{0\} = X^{-1}(\partial \Omega)$, but also on the ``right'' side $\R \times \{\tfrac{R}{2}\}$. Thus, $L(h)$ is unitarily equivalent (through the map $\mathcal{U}_X$) not to $\mathscr{L}(h)$, but more exactly to the Dirichlet realization of $-h^2 \Delta + x_1$ on the tube $\Omega_R$, that we shall denote by $\widetilde{\mathscr{L}}(h)$. 
	\begin{lemma}
		\label{lem:unitary_eq}
		Let $\Omega \subset \R^2$ be an admissible domain with an $R$-flat boundary. Then for all $M \in \mathbb{N}$, the map $\mathcal{U}_X$ induces an isomorphism from $H^M(\Omega_R)$  to $H^M(\R \times (0,\tfrac{R}{2}))$ and from $H^1_0(\Omega_R)$ to $H^1_0(\R \times (0,\tfrac{R}{2}))$. Moreover, 
		\begin{equation}
		\label{eq:LhLtildeh}
			L(h) = \mathcal{U}_X \widetilde{\mathscr{L}}(h) \mathcal{U}_X^*
		\end{equation}
		on $D_L(R)$, where $\widetilde{\mathscr{L}}(h)$ is the Dirichlet realization of $-h^2 \Delta + x_1$ on $\Omega_R$. 
	\end{lemma}
	\begin{proof}
		The maps $X$ and $X^{-1}$ are smooth by Lemma \ref{lem:tubular} and the global inversion theorem. Thus $\mathcal{U}_X$ and $\mathcal{U}_X^{-1}$ preserve the $H^M$ spaces as well as the boundary conditions since $X$ maps the boundary of the tube $\Omega_R$ to the boundary of the strip $\R\times (0,\tfrac{R}{2})$. The identity \eqref{eq:LhLtildeh} follows from the standard expression of the Laplace operator in curvilinear coordinates, see for instance \cite[eq.~(2.1.13)]{jost2017riemannian}.
	\end{proof}
	It follows in particular from Lemma \ref{lem:unitary_eq} that $L(h)$ is self-adjoint. The main result of this section is the following. 
	
	\begin{proposition}[Reduction to tubular coordinates]
		\label{prop:reduction_tube}
		Let $\Omega \subset \R^2$ be an admissible domain and let $(\mathscr{L}(h),\mathrm{D}_{\mathscr{L}})$ be defined by \eqref{eq:defL_1}--\eqref{eq:defL_2}. Suppose that $\Omega$ is $R$-flat and let $(L(h),\mathrm{D}_L(R))$ be the operator of Definition \ref{def:L(h)}. Let $X$ be given by \eqref{eq:defPhi}. Then
		\begin{itemize}
		\item[(i)] The spectra of both $L(h)$ and $\mathscr{L}(h)$ lie in $\overline{\mathbb{R}_+}$, and there exists $c > 0$ such that both $\mathscr{L}(h)$ and $L(h)$ have purely discrete spectrum in $[0,c]$. For every $n \in \mathbb{N}$, there exists $h_0$ such that both operators have at least $n$ eigenvalues in $[0,c]$ (counted with multiplicities), denoted by $\big(\lambda_k(\mathscr{L}(h))\big)_{k = 1}^n$ and  $\big(\lambda_k(L(h))\big)_{k = 1}^n$.
		\item[(ii)] For every $B > 0$ and $n \in \mathbb{N}$, there exists $R_0$ such that if $R \geq R_0$ then
		\begin{equation}
		\label{eq:eigenvalue_estimate_tube}
		\left|\lambda_k\big(L(h)\big)-\lambda_k\big(\mathscr{L}(h)\big)\right| =  O(e^{-B/h}) \quad \textup{ as $h \to 0$ },
		\end{equation}
		for all $k \in \{1,\ldots,n\}$. Moreover, if $(\psi_h)_{h > 0}$ is a family of $L^2$-normalized eigenfunctions of $L(h)$ associated to $\lambda_k\big(L(h)\big)$, then there exists a family $(\Psi_h)_{h > 0}$ of eigenfunctions of $\mathscr{L}(h)$ associated to $\lambda_k\big(\mathscr{L}(h)\big)$, such that 
		\begin{equation}
			\label{eq:pointwise_estim_tube}
			\|\mathcal{U}_X\Psi_h - \psi_h \|_{W^{M,\infty}(K)} = O(e^{-B/h}) \quad \textup{ as } h \to 0
		\end{equation}
		for any compact set $K \subset \R \times [0,\tfrac{R}{2})$ and any $M \in \mathbb{N}$. 
		\end{itemize}
	\end{proposition}
	 
	In view of Lemma \ref{lem:unitary_eq}, Proposition \ref{prop:reduction_tube} can be thought of as a comparison between the bottom of the spectrum of $\mathscr{L}(h)$ and $\widetilde{\mathscr{L}}(h)$. The key property is that the low-energy eigenfunctions of these two operators are vanishingly small away from regions where ${x_1 \lesssim h^{2/3}}$, as we now show using an Agmon estimate. 
	To state it, we introduce the function $\Phi(x) := \frac{2}{3}x_1^{3/2}$, which is a solution over $\R \times \R_+$ of the eikonal equation
	$$|\nabla \Phi|^2 = x_1\,, \quad \Phi(0) = 0.$$
	\begin{proposition}[Agmon estimate in the $x_1$-variable]
		\label{prop:Agmon_x1}
		Let $\Phi_\varepsilon := (1-\varepsilon)^{1/2} \Phi$. For all $\rho > 0$ and $\varepsilon > 0$, there exists $C_{\rho,\varepsilon} > 0$ such that the inequality
		\begin{equation}
			\label{eq:Agmon_x1}
			\|h\nabla (e^{\Phi_\varepsilon/h}\psi)\|_{L^2(\Omega)} + \|\sqrt{x_1} e^{\Phi_\varepsilon/h}\psi\|_{L^2(\Omega)} + h^{1/3}\|e^{\Phi_\varepsilon/h}\psi\|_{L^2(\Omega)} \leq C_{\rho,\varepsilon}h^{1/3}\|\psi\|_{L^2(\Omega)}^2
		\end{equation}
		holds for all $\Omega \subset \R_+ \times\R$, $h > 0$ and $\psi \in \{u \in H^2(\Omega) \cap H^1_0(\Omega) \textup{ s.t. }  x_1 u \in L^2(\Omega)\}$ satisfying $(-h^2\Delta + x_1) \psi = \lambda \psi$ on $\Omega$ with $\lambda \leq \rho h^{2/3}$.
	\end{proposition}
	\begin{remark}
		\begin{enumerate}[1.]
		\item For $h = 1$, part of this result is an example used by Agmon in his celebrated lecture notes, see \cite[eq.~(1.31)]{agmon1982lectures}. 
		\item The estimate \eqref{eq:Agmon_x1} holds for any open set $\Omega \subset \R \times \R_+$, but the decay in $e^{-\Phi_\varepsilon/h}$ is far from optimal if $\Omega$ is an admissible domain. To prove Theorem \ref{thm:main_part1}, we shall need a stronger Agmon estimate taking into account the geometry. This will be done in~\S\ref{sec:tangential_ellip}. 
		\item The proof below works not just for the two-dimensional setting $\R_+ \times \R$, but also on $\R_+ \times \R^n$ for all $n \in \mathbb{N}$ (including $n = 0$). 
		\end{enumerate}
	\end{remark}
	Proposition \ref{prop:Agmon_x1} follows from the standard Agmon theory, but given the central role of Agmon estimates in this work, we include a short but complete proof. We follow the same lines as \cite[Proposition 2.1]{CoKrPeRaySt:22}, with some adaptation to account for the fact that of $\Omega$ may be unbounded. 
	\begin{proof} Let $v \in C^\infty_c(\R)$ be such that $0 \leq v(y) \leq \sqrt{y}$ for all $y \in \R$ and let 
	\begin{equation}
		\label{eq:def_phi_with_v}
		\phi(x) := \sqrt{1-\varepsilon}\int_{0}^{x_1} v(y)\,dy.
	\end{equation}
		Then $\phi \in C^\infty(\R^2)$ is a bounded function with bounded derivatives satisfying
		\begin{equation}
			\label{eq:phix1}
			x_1 - |\nabla \phi|^2 \geq \varepsilon x_1\,, \quad |\nabla \phi|\leq \sqrt{x_1} \quad  \textup{and} \quad \phi(x) \leq \frac{2}{3}x_1^{3/2}
		\end{equation}
		Let $A : H^2(\Omega) \cap L^2(\Omega,x_1^2dx) \to L^2(\Omega)$, where 
		$$L^2(\Omega,\mu dx) := \{f \in L^1_{\rm loc}(\Omega) \textup{ s.t. } \int_{\Omega} |f(x)|^2\mu(x)\,dx < \infty\},$$
		be the operator defined by
		$$A := e^{\phi/h}(-h^2\Delta + x_1 - \lambda)e^{-\phi/h} + 2\rho h^{2/3} \mathds{1}_{\{\varepsilon x_1 \leq 4\rho h^{2/3}\}}.$$ 
		If $\psi$ satisfies $(-h^2 \Delta + x_1) \psi = \lambda \psi$, then
		\begin{align*}
			\|A (e^{\phi/h} \psi)\|_{L^2(\Omega)}& \leq \|e^{\phi/h}\underbrace{(-h^2 \Delta + x_1 - \lambda) \psi}_{= 0}\| + 2\rho h^{2/3} \|\mathds{1}_{\{\varepsilon x_1 \leq 4\rho h^{2/3}\}}e^{\phi/h}\|_{\infty} \|\psi\|_{L^2(\Omega)} \\
			& \leq  C_{\rho,\varepsilon} h^{2/3} \|\psi\|_{L^2(\Omega)}
		\end{align*}
		where $C_{\rho,\varepsilon} = \exp(\frac23 (\frac{4\rho}{\varepsilon})^{3/2})$.
		On the other hand, using the identity 
		$$e^{\phi/h} (-\Delta) e^{-\phi/h} = -\Delta  - |\nabla \phi|^2  + (\nabla \phi \cdot \nabla + \nabla \cdot \nabla \phi),$$
		and integration by parts, one finds that for all $u \in H^2(\Omega) \cap H^1_0(\Omega) \cap L^2(\Omega,x_1dx)$,  
		$$\textup{Re}(\langle Au,u\rangle) = \|h \nabla u\|^2_{L^2(\Omega)} + \int_{\Omega} \left\{(x_1 - |\nabla \phi|^2) - \lambda + 2\rho \mathds{1}_{\{\varepsilon x_1\leq 4\rho h^{2/3}\}}\right\}|u|^2\,dx.$$
		When $\lambda \leq \rho h^{2/3}$, using the first property in \eqref{eq:phix1}, this gives
		\begin{align*}
			\textup{Re}(\langle Au,u\rangle_{L^2(\Omega)})
			&\geq \|h \nabla u\|^2_{L^2(\Omega)} + \int_{\Omega} \bigg\{\frac{\varepsilon x_1}{2} + \overbrace{\frac{\varepsilon x_1}{2} + 2\rho h^{2/3}\mathds{1}_{\{\tfrac{\varepsilon x_1}{2}\leq 2\rho h^{2/3}\}} - \rho h^{2/3}}^{\geq \rho h^{2/3}}\bigg\}|u|^2\,dx\\
			&\geq \|h \nabla u\|^2_{L^2(\Omega)} + \frac\varepsilon 2\|\sqrt{x_1}u\|_{L^2(\Omega)}^2 + \rho h^{2/3} \|u\|^2_{L^2(\Omega)}.
		\end{align*}
		Applying this estimate to $u = e^{\phi/h} \psi$ (which still belongs to $H^2(\Omega) \cap H^1_0(\Omega) \cap L^2(\Omega,x_1\,dx)$ since $\phi$ is bounded with bounded derivatives), and denoting by $C_{\rho,\varepsilon}$ any constant depending only on $\rho$ and $\varepsilon$, we obtain 
		\begin{align*}
			&\|h \nabla (e^{\phi/h}\psi)\|^2_{L^2(\Omega)} + \|\sqrt{x_1}u\|^2_{L^2(\Omega)} + h^{2/3} \|e^{\phi/h}\psi\|^2_{L^2(\Omega)} \\
			& \hspace{6cm}\leq 	C_{\rho,\varepsilon} \textup{Re}(\langle A(e^{\phi/h}\psi),e^{\phi/h} \psi\rangle_{L^2(\Omega)}) \\ 
			&\hspace{6cm} \leq \frac{h^{2/3}}{2} \|e^{\phi/h}\psi\|^2_{L^2(\Omega)} + C_{\rho,\varepsilon}h^{-2/3}\|A (e^{\phi/h} \psi)\|^2_{L^2(\Omega)}\\
			&\hspace{6cm} \leq \frac{h^{2/3}}{2}\|e^{\phi/h}\psi\|^2_{L^2(\Omega)} + C_{\rho,\varepsilon} h^{2/3}\|\psi\|^2_{L^2(\Omega)}.
		\end{align*}
		Absorbing the first term of the right-hand side in the left-hand side, this gives
		$$\|h \nabla (e^{\phi/h}\psi)\|^2_{L^2(\Omega)} + \|\sqrt{x_1}e^{\phi/h} \psi\|^2 + h^{2/3} \|e^{\phi/h}\psi\|^2_{L^2(\Omega)} \leq C_{\rho,\varepsilon} h^{2/3} \|\psi\|^2_{L^2(\Omega)}.$$
		Next, we use that $\|h\nabla(e^{\phi/h}\psi)\|_{L^2(\Omega)} \leq \|(\nabla \phi) e^{\phi/h} \psi\|_{L^2(\Omega)} + \|e^{\phi/h} (h\nabla \psi)\|_{L^2(\Omega)}$ and recall from \eqref{eq:phix1} that $|\nabla \phi| \leq \sqrt{x_1}$, to obtain 
		$$\|e^{\phi/h} h \nabla \psi\|^2_{L^2(\Omega)} + \|\sqrt{x_1}e^{\phi/h} \psi\|^2 + h^{2/3} \|e^{\phi/h}\psi\|^2_{L^2(\Omega)} \leq C_{\rho,\varepsilon} h^{2/3} \|\psi\|^2_{L^2(\Omega)}.$$
		Applying this inequality with $\phi$ as in \eqref{eq:def_phi_with_v}, for a sequence of functions $v$ converging monotonically to $y \mapsto \sqrt{y}$, and applying the Fatou lemma, we obtain the same inequality with $\phi$ replaced by $\Phi_\varepsilon$. Finally, we use again that $h\nabla( e^{\Phi_\varepsilon/h}\psi) = e^{\Phi_\varepsilon/h}(\nabla\Phi_\varepsilon \psi + \nabla \psi)$ and the fact that $|\nabla \Phi_\varepsilon|\leq x_1$ to conclude. 
	\end{proof}
	
	Due to Proposition \ref{prop:Agmon_x1} and Lemma \ref{lem:bottom_eigenvalues}, the low-energy eigenfunctions of $\mathscr{L}(h)$ or $\widetilde{\mathscr{L}}(h)$ have an exponential decay of the form $e^{-cx_1^{3/2}/h}$. Thus, in regions close to the truncation boundary $\partial \Omega_R \setminus \partial \Omega$, they can be bounded by $e^{-B/h}$ with the size of the constant $B$ related to the depth of the tubular neighborhood with respect to the $x_1$-variable. The next lemma gives a lower bound for this penetration depth.

	\begin{lemma}[Penetration depth of the tubular neighborhood]
		\label{lem:penetration_depth}
		For any $\varepsilon > 0$, there exists $R > 0$ such that if $\partial \Omega$ is $R$-flat, then
		\begin{equation}
			\label{eq:penetrate}
			\big[\tfrac{R}{2} + 1,+\infty\big) \times \R\,\,\subset \,\,\Omega \setminus \Omega_{R}\,\, \subset \,\,\big[ (1 - \varepsilon)\tfrac{R}{2}- 1,+\infty\big) \times \R.
		\end{equation}
	\end{lemma}
	The proof is presented in Appendix \ref{app:tube}.

We also need the following asymptotics on the low-lying eigenvalues of $\mathscr{L}(h)$. 
	\begin{lemma}
		\label{lem:bottom_eigenvalues}
		Given $n \in \mathbb{N}$, for $h$ small enough, the first $n$ eigenvalues of $\mathscr{L}(h)$ are simple and satisfy
		$$\lambda_k(\mathscr{L}(h)) = |z_1|h^{2/3} + (2k - 1) \sqrt{\tfrac{\kappa(0)}{2}}h + O(h^{4/3}), \qquad 1 \leq k \leq n.$$
	\end{lemma}
	\begin{proof}
		This follows from the proofs in \cite{CoKrPeRaySt:22}.
	\end{proof}

	We can now prove Proposition \ref{prop:reduction_tube}.
	
	\begin{proof}[Proof of Proposition \ref{prop:reduction_tube}]
	For (i), the spectrum of $\mathscr{L}(h)$ lies in $\overline{\R_+}$ since for all $\psi \in \mathrm{D}_{\mathscr{L}}$, $\langle (-h^2 \Delta + x_1) \psi,\psi \rangle \geq 0$. The same is true for $\widetilde{\mathscr{L}}(h)$, and thus for $L(h)$ by unitary equivalence (Lemma~\ref{lem:unitary_eq}). We next show that the spectrum of $\mathscr{L}(h)$ is purely discrete near the origin; the same argument extends without change for $\widetilde{\mathscr{L}}(h)$ and thus for $L(h)$ by unitary equivalence. Let $\chi \in C^\infty_c(\R^2)$ be such that $\chi \geq 0$ and $\chi > 0$ in a neighborhood of the origin. 
			Then, using the fact that $\Omega$ is admissible (especially, that $\liminf_{x_1 \in \Omega} x_1 > 0$), we deduce that
			$$\exists c > 0\,: \,\, \forall x \in \Omega\,, \quad  x_1+\chi(x)\geq c.$$
			For any $\lambda \in [0,\frac{c}{2}]$, it follows that
			$\mathscr{L}(h)-\lambda+\chi(x) \geq \frac{c}{2}$ in the sense of quadratic forms, showing that  $\mathrm{sp}(\mathscr{L}(h)+ \chi)\subset\left[\frac{c}{2},+\infty\right)$.
			But since $\chi$ is a compact perturbation of $\mathscr{L}(h)$ (this follows from the Rellich compactness theorem \cite{rellich1930satz}, \cite[Theorem 6.3]{adams2003sobolev} since $\supp \chi$ is compact) the Weyl theorem (see, \emph{e.g.}, \cite[Theorem XIII.14]{reed1978methods}) ensures that
			$$\mathrm{sp}_{\mathrm{ess}}(\mathscr{L}(h)) =\mathrm{sp}_{\mathrm{ess}}(\mathscr{L}(h) + \chi) \subset \textup{sp}(\mathscr{L}(h)+\chi) \subset \left[\tfrac{c}{2},+\infty\right).$$
	
	We now turn to (ii). Let $K \subset \R \times [0,\tfrac{R}{2})$ be a compact set and let $\mathcal{K} = X(K)$. In what follows, it will be convenient to introduce a pair of smooth functions $\chi_1,\chi_2$ on $\mathbb{R}^2$ with $\chi_2 \equiv 1$ on $\supp \chi_1$, and such that for $j = 1,2$,
	\begin{equation}
		\label{eq:def_chin}
		\begin{gathered}
			\chi_j(x) = 1 \textup{ on } \mathcal{K} \cup \{x_1 \leq R/4\}\,, \quad 0 \leq \chi_j \leq 1\,, \quad |\nabla \chi_j|\leq C \,\, \textup{ and } \,\, \chi_j = 0 \textup{ on } \Omega \setminus \Omega_R 
		\end{gathered}
	\end{equation}
	where $C$ only depends on $K$ and $R$. Such functions can be constructed using the Urysohn lemma, since $\dist(\mathcal{K} \cup \{x_1 \leq R/4\},\partial \Omega_R \setminus \partial \Omega) > 0$ when $R$ is large enough by Lemma \ref{lem:penetration_depth}.

	We now show the eigenvalue estimate \eqref{eq:eigenvalue_estimate_tube}. By domain monotonicity (as in Lemma \ref{lem:bottom_eigenvalues}), we have $\lambda_k(\mathscr{L}(h)) \leq \lambda_k(\widetilde{\mathscr{L}}(h)) = \lambda_k(L(h))$, so we only need to prove an upper bound for $\lambda_k(L(h))- \lambda_k(\mathscr{L}(h))$.	To this end, let us denote by $H$ the space $H^1_0(\Omega) \cap L^2(\Omega,x_1dx)$, let $b : H \times H \to \mathbb{R}$ the bilinear form associated to $\mathscr{L}(h)$, \emph{i.e.}, 
	$$b(f,g) := \int_{\Omega} (h^2 \nabla f \cdot \nabla g + x_1fg  + fg)dx$$
	and let $Q(f) := b(f,f)$. Let $\psi_1,\ldots,\psi_n$ be an orthonormal basis of eigenfunctions of $\mathscr{L}(h)$ associated to its $n$ first eigenvalues. Let $\psi \in \textup{Span}(\{\psi_1,\ldots,\psi_n\})$ and let $\varepsilon > 0$. By Proposition \ref{prop:Agmon_x1}, we have $Q(e^{\Phi_\varepsilon/h}\psi_j) \leq C \|\psi_j\|^2$, hence using the inequality $Q(\sum_{j = 1}^n f_j) \leq n \sum_{j = 1}^n Q(f_j)$ and the Pythagoras theorem, 
	\begin{equation}
	\label{eq:Agmonpsi}
	Q(e^{\Phi_\varepsilon/h} \psi) \leq Cn\|\psi\|^2 \quad \textup{for all } \psi \in \textup{Span}(\{\psi_1,\ldots,\psi_n\}).
	\end{equation}
	
	
	The key idea is that, taking $\chi$ equal to one of the functions $\chi_j$ defined in \eqref{eq:def_chin}, $(1-\chi)\psi$ is small, due to the exponential decay of $\psi$ in the $x_1$ variable. More precisely, one has
	\begin{equation}
	\label{eq:Q(1-chi)psi}
	Q((1-\chi) \psi) \leq e^{-B/h}\|\psi\|^2_{L^2(\Omega)}
	\end{equation}
	where, here and in the remainder of this proof, we denote by $B = B(R) > 0$ a generic quantity depending only on $R$, with the property that $R/B(R) \to 0$ when $R \to \infty$. To see that \eqref{eq:Q(1-chi)psi} holds, we use \eqref{eq:Agmonpsi} together with the inequality
	$$Q(fg) \leq 2(\|f\|^2_\infty + h^2\|\nabla f\|_\infty^2)Q(g),$$
	applied with $f = (1 - \chi)e^{-\Phi_\varepsilon/h}$ and $g = e^{\Phi_\varepsilon/h}\psi$. We have 
	$\|f\|_{\infty} \leq e^{-CR^{3/2}/h}$ for some $C > 0$, since $x_1 \geq R/4$ on $\supp (1-\chi)$, and $\|\nabla f\|_\infty \leq \|(1-\chi)\nabla \Phi_\varepsilon e^{-\Phi_\varepsilon/h}\| + \|\nabla \chi e^{-\Phi_\varepsilon/h}\| \leq Ce^{-CR^{3/2}/h}$ for similar reasons. Note that \eqref{eq:Q(1-chi)psi} implies that
	\begin{equation}
	\label{eq:chipsii_chipsij}
	|\langle \chi \psi,\chi \tilde{\psi}\rangle - \langle \psi,\tilde{\psi}\rangle| \leq e^{-B/h}\qquad \textup{for all } \psi,\tilde{\psi} \in \textup{Span}(\{\psi_1,\ldots,\psi_n\})
	\end{equation}
	and it follows that $E_n := \textup{Span}(\{\chi \psi_1,\ldots,\chi\psi_n\})$ is of dimension $n$ for $h$ small enough.
	
	Now given $\chi \psi \in E_n$ with unit $L^2(\Omega)$ norm, we write
	\begin{align*}
	Q(\chi \psi) &= Q(\psi - (1-\chi)\psi)\\
	&\leq Q(\psi) + Q((1-\chi)\psi) + 2 Q((1-\chi) \psi)^{1/2} Q(\psi)^{1/2}\\
	& \leq \lambda_n(\mathscr{L})\|\psi\|_{L^2(\Omega)}^2 + e^{-B/h}\|\psi\|_{L^2(\Omega)}^2 + 2\sqrt{\lambda_n(\mathscr{L})} e^{-B/{2h}}\|\psi\|_{L^2(\Omega)}^2\\
	&\leq \left(\lambda_n(\mathscr{L}) + e^{-B/h}\right)\|\psi\|_{L^2(\Omega)}^2\\
	& \leq \lambda_n(\mathscr{L}) + e^{-B/h}
	\end{align*}
	where we used that $\lambda_n(\mathscr{L}) \leq 1$ for $h$ small enough thanks to Lemma \ref{lem:bottom_eigenvalues}, and that by eq.~\eqref{eq:chipsii_chipsij}, $\|\psi\|_{L^2(\Omega)}^2 \leq 1 + e^{-B/h}$. Since $Q(\chi \psi) = \langle \widetilde{\mathscr{L}}(h) (\chi \psi),\chi \psi \rangle_{L^2(\Omega)}$, it follows from the min-max theorem (see \cite[Proposition 6.24]{helffer2013spectral}) that $\lambda_n(\widetilde{\mathscr{L}}(h)) \leq \lambda_n(\mathscr{L}) + e^{-B/h}$. 
	
	Finally, we show the estimate \eqref{eq:pointwise_estim_tube}. Let $(\psi_h)_{h > 0}$ be a family of $L^2$-normalized eigenfunctions of $L(h)$ associated to $\lambda_k(L(h))$. For every $h > 0$, let $\widetilde{\Psi}_h := \mathcal{U}_X \psi_h$, so that $\widetilde{\Psi}_h$ is an $L^2$-normalized eigenfunction of $\widetilde{\mathscr{L}}(h)$ associated to $\lambda_k(\widetilde{\mathscr{L}}(h))$. 
	
	Using the same method as above on $\Omega_R$ instead of $\Omega$, we see that 
	\begin{equation}
		\label{eq:(1-chij)psitilde}
		\|(1 - \chi_j) \widetilde{\Psi}_h\|_{H^1_h(\Omega_R)} \leq e^{-B/h}
	\end{equation}
	Hence, noticing that $[\Delta,\chi_2] \chi_1 = 0$ (since $\chi_2 = 1$ on $\supp \chi_1$), and denoting $\lambda_k = \lambda_k(\mathscr{L}(h))$ and $\widetilde{\lambda}_k = \lambda_k(\widetilde{\mathscr{L}}(h))$ to alleviate notation, 
	\begin{align}\nonumber
	\|(\mathscr{L}(h)-\lambda_k) (\chi_2 \widetilde{\Psi}_h)\|_{L^2(\Omega)}& = 	\|(\widetilde{\mathscr{L}}(h)-\lambda_k) (\chi_2 \widetilde{\Psi}_h)\|_{L^2(\Omega_R)}\\\nonumber
	&\leq \|[-h^2\Delta,\chi_2] (1-\chi_1)\widetilde{\Psi}_h)\|_{L^2(\Omega_R)} + |\lambda_k - \widetilde{\lambda}_k|\|\chi_2\widetilde{\Psi}_h\|\\\nonumber
	& \leq C h \|(1-\chi_1) \widetilde{\Psi}_h\|_{H^1_h(\Omega_R)} + e^{-B/h}\\
	& \leq e^{-B/h}.
	\label{eq:quasimodeL(h)}
	\end{align}
	
	Now let $\eta > 0$ be such that for $h$ small enough, 
	$$[\lambda_k - \eta h,\lambda_k + \eta h] \cap \sigma(\mathscr{L}(h)) = \{\lambda_k\}$$
	(such an $\eta$ exists by Lemma \ref{lem:bottom_eigenvalues}). Let $\Pi_k^{\mathscr{L}}(h)$ be the orthogonal projection onto $\textup{ker}(\mathscr{L}(h)-\lambda_k)$. By the functional calculus of self-adjoint operators (using Propositions 8.33 and 8.36 of
	\cite{cheverry2021guide}), one has for all $z \in [\lambda_k - \tfrac{\eta}{2} h,\lambda_k + \tfrac{\eta}{2}h]\setminus\{\lambda_k\}$, 
	\begin{equation}
		\label{eq:Frantz_trick}
		(\Id - \Pi_k^{\mathscr{L}}(h))(\mathscr{L}(h) - z)^{-1} = g_z(\mathscr{L}(h))
	\end{equation}
	where
	$g_z(x) := \mathds{1}_{\R \setminus \{\lambda_k\}}(x)(x-z)^{-1}$ satisfies $|g_z(x)|\leq \frac{2}{\eta h}$ for all $x \in \sigma(\mathscr{L}(h))$ when $h$ is small enough. Thus 
	$$\|(\Id - \Pi_k^{\mathscr{L}}(h))(\mathscr{L}(h) - z)^{-1} u\|_{L^2(\Omega)} \leq \frac{2}{\eta h} \|u\|_{L^2(\Omega)}.$$
	Applying this to $u = (\mathscr{L}(h) - z)v$, it follows that 
	$$\|(\Id - \Pi_k^{\mathscr{L}}(h))v\|_{L^2(\Omega)}\leq \frac{2}{\eta h} \|(\mathscr{L} - z) v\|_{L^2(\Omega)}$$
	for all $v \in \mathrm{D}_{\mathscr{L}}$ and all $z \in [\lambda_k- \tfrac{\eta}{2}h,\lambda_k+ \tfrac{\eta}{2}h] \setminus \{\lambda_k\}$. The same inequality must also hold for $z = \lambda_k$ by continuity. Using \eqref{eq:quasimodeL(h)}, we deduce that 
	$$\|(\Id - \Pi_k^{\mathscr{L}}(h)) (\chi_2\widetilde{\Psi}_k)\|_{L^2(\Omega)} \leq e^{-B/h}.$$
	Putting
	$\Psi_h := \Pi_k^{\mathscr{L}}(h) (\chi_2\widetilde{\Psi}_h)$, we obtain
	$$\|\widetilde{\Psi}_h - \Psi_h\|_{L^2(\Omega_R)} \leq \|(1 - \chi_2)\widetilde{\Psi}_h \|_{L^2(\Omega_R)} + \|(\Id - \Pi_k^{\mathscr{L}}(h))(\chi_2\widetilde{\Psi}_h)\|_{L^2(\Omega)} \leq e^{-B/h}.$$

	To conclude the proof, we must now obtain a pointwise version of the previous estimate. We start by obtaining estimates in any Sobolev norm, and conclude with Sobolev embeddings. First, we claim that 
	$\|\Psi_h - \widetilde{\Psi}_h\|_{H^1(\Omega_R)} \leq e^{-B/h}$. Indeed, by the previous estimate and \eqref{eq:Q(1-chi)psi}--\eqref{eq:(1-chij)psitilde} (using integration by parts and the fact that $\chi_2(\Psi_h - \widetilde{\Psi}_h) \in H^1_0(\Omega_R))$, 
	\begin{align*}
		\|\Psi_h - \widetilde{\Psi}_h\|_{H^1(\Omega_R)} 
		&\leq e^{-B/h} + \|\chi_2 (\Psi_h - \widetilde{\Psi}_h)\|_{H^1(\Omega_R)}\\
		& \leq e^{-B/h} + \|\chi_2 (\Psi_h - \widetilde{\Psi}_h)\|^{1/2}_{L^2(\Omega_R)} \|\Delta [\chi_2 (\Psi_h - \widetilde{\Psi}_h)]\|^{1/2}_{L^2(\Omega_R)}\\
		& \leq e^{-B/h} + \|\Delta [\chi_2 (\Psi_h - \widetilde{\Psi}_h)]\|_{L^2(\Omega_R)}\\
		& \leq e^{-B/h} + \|[\Delta,\chi_2] (\Psi_h - \widetilde{\Psi}_h)\|_{L^2(\Omega_R)} + \|\chi_2 (x_1-\lambda_k) (\Psi_h - \widetilde{\Psi}_h)\|_{L^2(\Omega_R)}\\
		& \leq e^{-B/h} + \|[\Delta,\chi_2] (1 - \chi_1)(\Psi_h - \widetilde{\Psi}_h)\|_{L^2(\Omega_R)} + (\tfrac{R}{2} + 1 + |\lambda_k|) \|\Psi_h - \widetilde{\Psi}_h\|_{L^2(\Omega_R)}\\
		& \leq e^{-B/h} + \|(1 - \chi_1) (\Psi_h - \widetilde{\Psi}_h)\|_{H^1(\Omega_R)}\\
		& \leq e^{-B/h}.
	\end{align*}
	Next, since for all $M \in \mathbb{N}$, 
	$$\|\Delta (\Psi_h - \widetilde{\Psi}_h)\|_{H^M(\Omega_R)} = \|(x_1 - \lambda) (\Psi_h - \widetilde{\Psi}_h)\|_{H^M(\Omega_R)} \leq (\tfrac{R}{2} + 1 + |\lambda_k|) \|\Psi_h-\widetilde{\Psi}_h\|_{H^M(\Omega_R)}$$
	we can use the elliptic regularity of the Laplace operator (see \cite[Thm 4.16]{mclean2000strongly}) to deduce by induction that ${\|\Psi_h - \widetilde{\Psi}_h\|_{H^M(\Omega')} \leq e^{-B/h}}$ for any $M \in \mathbb{N}$ and any open set $\Omega'$ such that $\overline{\Omega'} \Subset \Omega_R$. Choosing $\Omega'$ such that $K \subset \Omega'$, and using the Sobolev embedding theorem \cite[Theorem 6.3]{adams2003sobolev}, we conclude that 
	$\|\Psi_h - \widetilde{\Psi}_h\|_{W^{M,\infty}(K)} \leq e^{-B/h}$ for all $M \in \mathbb{N}$. The estimate \eqref{eq:pointwise_estim_tube} follows by the mapping properties of $X$ stated in Lemma \ref{lem:unitary_eq}.
	\end{proof}

	\section{WKB construction in tubular coordinates}
	
	\label{sec:WKB}
	
	In this section, we construct an approximate solution to the eigenvalue problem 
	\begin{equation}
	\label{eq:WKB_explanation}
	(L(h) - \lambda) \psi = 0
	\end{equation}
	with unknown $\psi$ and $\lambda$, where $L(h)$ is the operator introduced in Definition \ref{def:L(h)}. For every $h > 0$, the approximate solution $(\psi_h^{\rm wkb},\lambda^{\rm wkb}(h))$ is sought under the form   
	\begin{equation}
	\label{eq:def_Ansatz}
	\psi_h^{\rm wkb}(s,t) := e^{-\phiwkb(s)/h} \sum_{n = 0}^N h^{n/3}a_n(s,h^{-\frac23}t)\,, \quad \lambda^{\rm wkb}(h) = h^{2/3}\sum_{n = 0}^N \lambda_n h^{n/3},
	\end{equation}
	where $\phiwkb$ is as in \eqref{eq:def_phiwkb}, and the functions $a_0,\ldots,a_N \in C^\infty(\R,\mathscr{S}(\R_+))$ and coefficients $\lambda_0,\ldots,\lambda_N \in \R$ are to be determined, subject to the Dirichlet condition \eqref{eq:dir_an}. The goal of this section is to prove the following result, showing that one can choose these coefficients and functions so that \eqref{eq:WKB_explanation} holds on any compact, up to an error of size $h^J e^{-\phiwkb(s)/h}$, with $J$ as large as desired. 
	\begin{proposition}[WKB construction]
	\label{prop:WKBconstruction}
		Let $\lambda_0 := |z_1|$, $\lambda_1 := \sqrt{\tfrac{V''(0)}{2}}$ and let $a_0$ be defined by \eqref{eq:def_a0_intro}. 
		Given $J > 0$, one can find $N$ and $a_1,\ldots,a_N \in C^\infty(\R,\mathscr{S}(\R))$, with $a_j(s,0) = 0$ for all $j \in \{1,\ldots,N\}$,  $\lambda_2,\ldots,\lambda_N \in \mathbb{R}$ such that 
		for any compact $K \subset \R \times [0,\tfrac{R}{2}]$ and any $M \in \mathbb{N}$, $\psi_h^{\rm wkb}$ and $\lambda^{\rm wkb}(h)$ in \eqref{eq:def_Ansatz} satisfy
		\begin{equation}
		\label{eq:estim_WKBconstruction}
		\max_{\alpha_1+ \alpha_2 \leq M}\left\|\partial_s^{\alpha_1} (h^{2/3}\partial_t)^{\alpha_2} \left(e^{\phiwkb/h}\Big(L(h) - \lambda^{\rm wkb}(h)\Big) \psi_h^{\rm wkb}\right)\right\|_{L^\infty(K)} = O(h^{J})
		\end{equation}
		when $h \to 0$.
	\end{proposition}
	
	\begin{definition}[WKB Ansatz of order $J$]
		A pair $(\psi_h^{\rm wkb},\lambda^{\rm wkb}(h))$ satisfying the properties in Proposition \ref{prop:WKBconstruction}, is called a WKB Ansatz of order $J$. We refer to $\psi_h^{\rm wkb}$ as the WKB quasimode, to $\lambda^{\rm wkb}(h)$ as the WKB eigenvalue, and to $a_h(s,t) := \sum_{n = 0}^N h^{n/3}a_n(s,h^{-2/3}t)$ as the WKB amplitude of $\psi_h^{\rm wkb}$. 
	\end{definition}
	
	We shall also need the following estimate for the $L^2$ norm of a WKB quasimode. 
	\begin{lemma}[$L^2$ norm of the WKB quasimode]
		\label{lem:WKBL2norm}
		Let $\psi_h^{\rm wkb}$ be a WKB quasimode of order $J \in \mathbb{N}$. Then for any smooth compactly supported function $\chi \in C^\infty_c(\R^2)$ satisfying $\chi \equiv 1$ in a neighborhood of the origin,
			\begin{equation}
				\label{eq:estim_norme_wkb}
				\|\chi \psi_h^{\rm wkb}\|_{L^2(\R \times (0,R/2))} \underset{h\to 0}\sim C_{\rm Ai}h^{\frac7{12}},
			\end{equation} 
			where $C_{\rm Ai} := \sqrt{\int_{0}^\infty \textup{Ai}(t - |z_1|)^2\,dt}$. 
	\end{lemma}
	Proposition \ref{prop:WKBconstruction} and Lemma \ref{lem:WKBL2norm} imply an $L^2$ bound on the error between $\psi_h^{\rm wkb}$ and a true eigenfunction of $L(h)$. 
	\begin{corollary}[Approximation in the $L^2$ norm]
		\label{cor:approxL2}
		For any $J > 0$, there exists $J'$ such that if $(\psi_h^{\rm wkb},\lambda^{\rm wkb}(h))$ is a WKB Ansatz of order $J'$,  then as $h \to 0$, 
		\begin{equation}
		\label{eq:dist_lambdaWKB}
		\lambda_1\big(L(h)\big) = \lambda^{\rm wkb}(h) + O(h^J).
		\end{equation}
		Moreover, for any $\chi \in C^\infty_c(\R^2)$ satisfying $\chi\equiv 1$ in a neighborhood of the origin,
		\begin{equation}
		\label{eq:L2_error_chiWKB}
		\|(\Id - \Pi_1(h))(\chi \psi_h^{\rm wkb})\|_{L^2(\R \times (0,R/2))} = O(h^J)
		\end{equation}
		where $\Pi_1(h)$ is the orthogonal projection onto $\textup{ker}(L(h) - \lambda_1(h))$ with respect to the $L^2$ inner product. 
	\end{corollary}
	\begin{proof}
		We claim that 
		\begin{equation}
		\label{eq:claim_L2_residual_chiWKB}
		\big\|(L(h) - \lambda^{\rm wkb}(h)(\chi \psi_h^{\rm wkb})\big\|_{L^2(\R \times (0,R/2))} = O(h^{J'}).
		\end{equation}
		By the spectral theorem, we then have 
		$$\textup{dist}(\lambda^{\rm wkb},\sigma(L(h))) \leq \frac{\|(L(h) - \lambda^{\rm wkb})(\chi \psi_h^{\rm wkb})\|_{L^2(\R \times (0,R/2))}}{\|(\chi \psi_h^{\rm wkb})\|_{L^2(\R \times (0,R/2))}} = O(h^{J' - \frac7{12}})$$
		and \eqref{eq:dist_lambdaWKB} follows by choosing $J' > J + \frac7{12}$, also using Proposition \ref{prop:reduction_tube} (ii) and Lemma \ref{lem:bottom_eigenvalues} to see that no other element of the spectrum of $L(h)$ can be close to $\lambda^{\rm wkb}(h)$. To obtain the estimate \eqref{eq:L2_error_chiWKB}, we use the same method as in the proof of Proposition \ref{prop:reduction_tube} (see \eqref{eq:Frantz_trick}). 
		
		It remains to show \eqref{eq:claim_L2_residual_chiWKB}. For this, we write 
		\begin{align}
		\nonumber
		&\big\|(L(h) - \lambda^{\rm wkb}(h)(\chi \psi_h^{\rm wkb})\big\|_{L^2(\R \times (0,R/2))} \\
		&\hspace{3cm} \leq \big\|(L(h) - \lambda^{\rm wkb}(h))e^{-\phiwkb/h}a_h\big\|_{L^2(K \setminus K_\varepsilon)} + \|e^{-\phiwkb/h} r\|_{L^2(K_\varepsilon)}
		\label{eq:decomp_phiWKB}
		\end{align}
		where $r := e^{\phiwkb/h} (L(h) - \lambda^{\rm wkb}(h)) \psi^{\rm wkb}_h$, $K = \supp \chi$ and $K_\varepsilon := [-\varepsilon,\varepsilon]\times [0,\varepsilon]$ with $\varepsilon > 0$ small enough so that $\chi \equiv 1$ on $K$. Choosing $h$ small enough, we have so that $(\phiwkb)''(0) > 0$ (we see this \emph{e.g.} using \eqref{eq:asymptotics_phi0phi1}), hence reducing $\varepsilon > 0$ if necessary, we can ensure that $\phiwkb \geq 0$ on $[-\varepsilon,\varepsilon]$. On $K \setminus K_\varepsilon$, we have $\varphi_0 \geq \varphi(\varepsilon) > 0$ and $\varphi_1$ is bounded (since $K$ is compact), thus for $h$ small enough, there exists $c_0 > 0$ such that $\phiwkb \geq c_0$ on $K \setminus K_\varepsilon$. Using the smoothness of $a_h$ and the properties of the exponential, it follows that
		\begin{equation}
		\label{eq:decomp_phiWKB1}
		\big\|(L(h) - \lambda^{\rm wkb}(h)) e^{-\phiwkb/h} a_h\big\|_{L^2(K \setminus K_\varepsilon)} = O(e^{-\frac{c_0}{2h}})
		\end{equation}
		as $h \to 0$. On the other hand, we have
		\begin{equation}
		\label{eq:decomp_phiWKB2}
		\|e^{-\phiwkb/h} r\|_{L^2(K_\varepsilon)} \leq C \|r\|_{W^{0,\infty}(K_\varepsilon)} = O(h^{J'})
		\end{equation}
		by Proposition \ref{prop:WKBconstruction}, since $\phiwkb \geq 0$ on $[-\varepsilon,\varepsilon]$. The combination of \eqref{eq:decomp_phiWKB1} and \eqref{eq:decomp_phiWKB2} in \eqref{eq:decomp_phiWKB} gives \eqref{eq:claim_L2_residual_chiWKB}. 
	\end{proof}


	The remainder of this section is devoted to the proof of Proposition \ref{prop:WKBconstruction} and Lemma \ref{lem:WKBL2norm}. We start by recalling and establishing some useful facts concerning the Airy operator and its first eigenfunction. 	
	
	\subsection{Some properties of the Airy operator}\label{sec.Airy}
	The Airy operator is the self-adjoint operator $\mathscr{A}  := D_t^2 + t$ with domain
	\begin{equation}
		\label{eq:defD}
		\D := \big\{f \in H^2(\R_+) \cap H^1_0(\R_+)\,\mid\, t f \in L^2(\R_+)\big\}
	\end{equation}
	It is well-known (see, \emph{e.g.}, \cite[Section 14.5]{helffer2013spectral}) that $\mathscr{A}$ is self-adjoint with compact resolvent and that its spectrum consists of simple eigenvalues given by 
	$$\textup{sp}(\mathscr{A}) = \{|z_n| \,\mid\, n \in \N \setminus \{0\}\},$$ 
	(where $z_n < 0$ is the $n$-th largest zero of the Airy function on $\R$) with corresponding eigenfunctions given by
	$t \mapsto \mathrm{Ai}\left(t + z_n\right)$. Similarly for $s \in \R$, we consider the self-adjoint operator
	$$\mathscr{A}_s = D_t^2 + \omega(s)t$$
	acting on $L^2(\R_+)$ with the same domain $\mathrm{D}$.
	For $s \in \R$, let $A_s : \R_+ \to \R$ be defined by 
	\begin{equation}
		\label{eq:defAs}
		A_s(t) := C_{\mathrm{Ai}}\omega(s)^{\frac16}\mathrm{Ai}\left(\omega(s)^{\frac13} t - |z_1| \right) \quad \textup{for all } t \in [0,+\infty),
	\end{equation}
	where $C_{\mathrm{Ai}}$ is chosen so that $\|A_s(\cdot)\|^2_{L^2(\R_+)} = 1$.	Thus, $A_s$ satisfies
	\begin{equation}
		\label{eq:AsdsAs}
		(\mathscr{A}_s - |z_1|\omega(s)^{\frac23}) A_s = 0 \quad \textup{and} \quad \langle A_s,\partial_s A_s\rangle_{L^2(\R_+)} = \frac{d}{ds} (\|A_s\|^2_{L^2(\R_+)}) = 0.
	\end{equation}
	
	We shall also introduce function spaces on $\R_+$ with some exponential decay, 
	$$H^k_{\exp}(\rho) = \{f \in L^2(\R_+) \,\mid\,  e^{\rho t } \partial_t^j f \in L^2(\R_+)\,,\,\, j = 0,\ldots,k\}=e^{-\rho t}H^k(\R_+)$$
	which are Hilbert spaces for the norm
	$$\|f\|^2_{H_{\exp}^k(\rho)} := \sum_{j = 0}^k \|e^{\rho  t } \partial_t^j f\|^2_{L^2}.$$
	Let $H^\infty_{\exp}(\rho) := \bigcap_{k \in \N} H^k_{\exp}(\rho)$, endowed with the Fréchet topology induced by the seminorms $f \mapsto \|f\|_{H^k_{\exp}(\rho)}$ for $k \in \N$. We now show some elementary properties satisfied by these spaces.
	
	\begin{proposition}[Properties of the spaces $H^\infty_{\exp}(\rho)$]~
		\label{prop:Hexp_elem}
		\begin{itemize}
			\item[(i)] If $f \in C^\infty(\R, H^2(\R_+))$, then $e^{-\rho t} f \in C^\infty(\R, H^2_{\exp}(\rho))$.
			\item[(ii)] If $f \in C^\infty(\R, H^k_{\exp}(\rho))$ and $\partial_t^2 f \in C^\infty(\R, H^k_{\exp}(\rho))$, then $f \in C^\infty(\R, H^{k+2}_{\exp}(\rho))$. 
			\item[(iii)] The embedding $H^\infty_{\exp}(\rho) \subset \mathscr{S}(\overline{\R_+})$ holds and is continuous. 
			\item[(iv)] the function $s \mapsto A_s$ belongs to $C^\infty(\R,H^\infty_{\exp}(\rho))$ for all $\rho > 0$.
		\end{itemize}
	\end{proposition}
	\begin{proof}
		\begin{enumerate}
			\item[(i)] This follows from the definition of $H^2_{\exp}(\rho)$.
			\item[(ii)] Consider $f \in C^\infty(\R, H^k_{\exp}(\rho))$ such that $\partial_t^2 f \in C^\infty(\R, H^k_{\exp}(\rho))$. We have $ f=e^{-\rho t}\tilde f$, with $\tilde f\in H^k(\R_+)$ and we can write $\partial_t^2 f =g$ for some $g=e^{-\rho t} \tilde g$ with $\tilde g\in H^k(\R_+)$. Thus, $(\partial_t-\rho)^2\tilde f=\tilde g$. By elliptic regularity, we infer that $\tilde f\in H^{k+2}(\R_+)$.

			\item[(iii)] This follows from the Sobolev embedding theorem (\cite[Theorem 6.3]{adams2003sobolev}).
			\item[(v)] This follows from the classical asymptotic behavior of $\textup{Ai}$ for large arguments
			\begin{equation}
				\label{eq:decayAiry}
				\frac{d^m}{dx^m}\textup{Ai}(x) \sim_{x \to \infty} \frac{d^m}{dx^m}\frac{e^{-\frac23x^{\frac32}}}{2\sqrt{\pi}x^{1/4}}.
				\qedhere
			\end{equation} 
		\end{enumerate}
	\end{proof}

	In the proof of Proposition \ref{prop:WKBconstruction}, we shall need to solve equations in the complement of the kernel of $\mathscr{A}_s - |z_1|\omega(s)^{\frac23}$, with control on the smoothness and decay of the solutions. For this, we use the following lemma (see also \cite[Corollaire 5.1.3]{Raymond09}).	
	\begin{lemma}
		\label{lem:Grushin}
		Let $\rho > 0$ and let $F \in \mathscr{C}^\infty(\mathbb R,H^\infty_{\exp}(\rho))$ be such that $\langle F(s,\cdot), A_s \rangle = 0$ for all $s \in \R$. Then, for every $s \in \R$, there is a unique $B_s \in \mathrm{D}$ satisfying
		\begin{align}
			\label{eq:Bs1}
			\Big( \mathscr{A}_s - |z_1|\omega(s)^{\frac23} \Big) B_s &= F(s,\cdot) \\\label{eq:Bs2}
			\langle B_s,A_s\rangle_{L^2(\R_+)} &= 0 \quad \textup{for all $s \in \R$.}
		\end{align}
		Furthermore, the map $s \mapsto B_s$ belongs to  $C^\infty(\R,H_{\exp}^\infty(\rho'))$
		for some $\rho' > 0$.
	\end{lemma}
	\begin{proof}
		We use a Grushin method. For $s \in \R$, let $\mathscr{M}_s : \D \times \C \to L^2(\R_+) \times \C$ (where $\D$ is defined in \eqref{eq:defD}) be defined by 
		$$\mathscr{M}_s \begin{pmatrix}
			u\\
			\lambda
		\end{pmatrix} := \begin{pmatrix}
			\mathscr{A}_s - |z_1|\alpha(s)^\frac23 & \cdot A_s\\
			\langle \cdot,A_s \rangle & 0 
		\end{pmatrix}\begin{pmatrix}
			u\\
			\lambda
		\end{pmatrix} := \begin{pmatrix}
			(\mathscr{A}_s - |z_1|\alpha(s)^\frac23) u + \lambda A_s\\
			\langle u,A_s \rangle
		\end{pmatrix}.$$
		The operator $\mathscr{M}_s$ is bounded for every $s \in \R$; moreover, using that the spaces $\operatorname{Im}(\mathscr{A}_s - |z_1|\alpha(s)^\frac23)$ and $\operatorname{Ker}(\mathscr{A}_s - |z_1|\alpha(s)^\frac23) = \operatorname{Vect}(\{A_s\})$ are orthogonal (since $\mathscr{A}_s$ is self-adjoint), it is easy to check that $\mathscr{M}_s$ is bijective. Thus, $\mathscr{M}_s \in \mathrm{GL}(\D \times \C,L^2(\R_+) \times \C)$, and its inverse belongs to $\mathrm{GL}(L^2(\R_+) \times \C,\D \times \C)$  by the Banach isomorphism theorem. In particular, there exists a unique $(B_s, \lambda_s) \in \D\times \C$ such that 
		\begin{equation}
			\label{eq:BsLambdas}
			\mathscr{M}_s \begin{pmatrix}
				B_s \\
				\lambda_s
			\end{pmatrix} = \begin{pmatrix}
				F_s\\
				0
			\end{pmatrix} \quad \textup{\emph{i.e.}} \quad \begin{array}{rcl}
				(\mathscr{A}_s - |z_1|\alpha(s)^\frac23) B_s + \lambda_s A_s &=& F_s\\
				\langle B_s,A_s \rangle&=&0.
			\end{array}
		\end{equation}
		Since $F_s \in \{A_s\}^{\perp}$, it follows that $\lambda_s = 0$; hence $B_s$ satisfies \eqref{eq:Bs1}-\eqref{eq:Bs2}. To conclude, we must show that the map $s \mapsto B_s$ belongs to $C^\infty(\R,H^\infty_{\exp}(\rho'))$ for some $\rho' > 0$.
		
		To this end,  given $c > 0$, we consider
		$$X_c := \begin{pmatrix}
			e^{-ct} & 0 \\
			0 & 1
		\end{pmatrix} : L^2(\R_+) \times \C \to e^{-ct}L^2(\R_+) \times \C$$
		(where $e^{-ct}$ denotes pointwise multiplication by the function $t \mapsto e^{-ct}$). Observe that since $X_c(\D \times \C) \subset \D \times \C$, the chain rule gives
		\begin{equation}
			\label{eq:Ms_Msc}
			\forall (u,\lambda) \in \D \times \C\,, \quad \mathscr{M}_s\, X_c \begin{pmatrix}
				u \\
				\lambda
			\end{pmatrix}= X_c \,\mathscr{M}_s^c \begin{pmatrix}
				u \\
				\lambda
			\end{pmatrix}
		\end{equation}
		where $\mathscr{M}_s^c : \D \times \C \to L^2(\R_+) \times \C$ is the bounded operator defined by
		$$
		\mathscr{M}_s^c \begin{pmatrix}
			u\\ \lambda \end{pmatrix}
		= \begin{pmatrix}
			\big[(D_t + ic)^2 + \alpha(s)t - |z_1|\alpha(s)^{2/3}\big] u + \lambda e^{ct}A_s\\
			\langle u,e^{-ct}A_s \rangle
		\end{pmatrix}
		$$
		(note that $t \mapsto e^{ct} A_s$ is in $L^2(\R_+)$ by the decay property of the Airy function, see Proposition \ref{prop:Hexp_elem}). Moreover, notice that 
		$$\mathscr{M}^c_s - \mathscr{M}_s = \begin{pmatrix}
			2ic D_t - c^2 & \cdot ((e^{ct}-1)A_s)\\
			\langle \cdot, (e^{-ct}-1)A_s\rangle & 0
		\end{pmatrix} \in \mathscr{L}(\D \times \C,L^2(\R_+) \times \C)\,,$$
		and in particular,  
		$\lim_{c \to 0^+} \|\mathscr{M}_s^c - \mathscr{M}_s\|_{\mathscr{L}(\D \times \C,L^2(\R_+) \times \C)} = 0$. Since $\mathrm{GL}(\D \times \C,L^2(\R_+) \times \C)$ is open in $\mathscr{L}(\D \times \C,L^2(\R_+) \times \C)$, we conclude that $\mathscr{M}_s^c \in \mathrm{GL}(\D \times \C,L^2(\R_+) \times \C)$ for $c$ small enough. 
		
		Now, let us write
		$\begin{pmatrix}
			F_s\\0
		\end{pmatrix} = X_c \begin{pmatrix}
			\widetilde{F}_s\\
			0
		\end{pmatrix}$
		where $\widetilde{F}_s = e^{ct} F_s$ belongs to $L^2(\R_+)$ for $c < \rho$ (by assumption on $F_s$). By what precedes, there exists (a unique) $(\widetilde{B}_s, \widetilde{\lambda}_s) \in \D \times \C$ such that 
		$\mathscr{M}_s^c \begin{pmatrix}
			\widetilde{B}_s\\ \widetilde{\lambda}_s
		\end{pmatrix} = \begin{pmatrix}
			\widetilde{F}_s\\0
		\end{pmatrix}$.  
		By \eqref{eq:Ms_Msc}, we then have 
		$$\mathscr{M}_s\, X_c  \begin{pmatrix}
			\widetilde{B}_s\\ \widetilde{\lambda}_s
		\end{pmatrix} = X_c\, \mathscr{M}_s^c \begin{pmatrix}
			\widetilde{B}_s\\
			\widetilde{\lambda}_s
		\end{pmatrix} = X_c\begin{pmatrix}
			\widetilde{F}_s \\ 0
		\end{pmatrix} = \begin{pmatrix}
			F_s \\ 0
		\end{pmatrix}\,.$$
		By uniqueness of the solution $B_s,\lambda_s$ to \eqref{eq:BsLambdas} we conclude that 
		$$B_s = e^{-ct}\widetilde{B_s}\,, \quad \widetilde{\lambda_s} = \lambda_s = 0.$$		
		Thus, $B_s \in H^0_{\exp}(c)$. In fact, we have shown that 
		$$\begin{pmatrix}
			B_s \\ 0
		\end{pmatrix} = X_c \,(\mathscr{M}_s^c)^{-1} \begin{pmatrix}
			e^{ct} \widetilde{F}_s\\
			0
		\end{pmatrix},$$
		and since the maps $s \mapsto \mathscr{M}_s^c$ and $s \mapsto e^{ct} \widetilde{F}_s$ belong respectively to $C^\infty(\R;\mathscr{L}(\D\times \C,L^2(\R_+) \times \C))$ and $C^\infty(\R,L^2(\R_+))$, by multiplication of smooth maps, composition (with the map $(T \mapsto T^{-1}) \in C^\infty(\mathrm{GL}(A,B),\mathrm{GL}(B,A))$ for Banach spaces $A$ and $B$), and using Proposition \ref{prop:Hexp_elem} (i), we deduce that $B_s \in C^\infty(\R,H^0_{\exp}(c))$. 
		
		It remains to show the previous result with $H^0_{\exp}(c)$ replaced by $H^\infty_{\exp}(c)$. We show that for all $\varepsilon > 0$ and all $k \in \mathbb{N}$, 
		\begin{equation}
			\label{eq:induct_Grushin}
			B_s \in C^\infty(\R,H^k_{\exp}(\rho')) \implies \partial_t^2 B_s \in C^\infty(\R,H^k_{\exp}(\rho' - \varepsilon)).
		\end{equation}
		If the property \eqref{eq:induct_Grushin} is true, then we deduce using Proposition \ref{prop:Hexp_elem} (ii) and induction that
		$$\forall k \in \N\,, \quad B_s \in C^\infty(\R, H^k_{\exp}(\rho' - \varepsilon_k))$$
		where $\varepsilon_k$ is any strictly increasing sequence with $\varepsilon_0 = 0$ and $\sup_{k \to \infty} \varepsilon_k < \frac{\rho'}{2}$. Then in particular, $B_s \in C^\infty(\R,H_{\exp}^\infty(\rho'/2))$. 
		
		To see why \eqref{eq:induct_Grushin} holds, given $B_s \in C^\infty(\R,H_{\exp}^\infty(\rho'))$, we write
		$$
		-\partial_t^2 B_s =  \alpha(s) tB_s + |z_1|\alpha(s)^\frac23\,B_s + F_s. 
		$$
		and the conclusion follows from the fact that for any $\varepsilon > 0$, 
		$$tB_s = \underbrace{t e^{-\varepsilon t}}_{\textup{bounded}} e^{\varepsilon t} B_s \in C^\infty(\R,H^k_{\exp}(\rho'-\varepsilon)).$$
		This concludes the proof. 		
	\end{proof}

	\subsection{Proof of Proposition \ref{prop:WKBconstruction}}
	\label{sec:proofWKBconstruction}

	\subsubsection*{Step 1: Exponential conjugation, rescaling in the normal direction and series expansion}
	
	Let $\varphi = \varphi_0+ h^{2/3} \varphi_1$, where $\varphi_0,\varphi_1$ are smooth bounded functions on $\R$ with bounded derivatives, and let $L^{\varphi}(h) := e^{\varphi/h} \, L(h) \,e^{-\varphi/h}$, \emph{\emph{i.e.}},
	\begin{align*}
		L^{\varphi}(h) = h^2D_t^2 + \left[m^{-\frac{1}{2}} (hD_s + i\varphi^\prime) m^{-\frac{1}{2}} \right]^2 + V(s) + t \alpha (s) - \frac{h^2 \kappa(s)^2}{4m(s,t)^2}\,.
	\end{align*}
	Here, we understand $L^\varphi(h)$ merely as a differential operator acting on smooth functions over $\R \times [0,\tfrac{R}{2}]$, without constraints on the domain or any special boundary conditions. 
	
	We introduce the unitary transformation $(\mathcal{U} f)(s,t) := h^{-1/3}f(s,h^{-2/3}t)$ and let
	$$\widetilde{L}^\varphi(h) = \mathcal{U}^* L^\varphi (h)\mathcal{U}\,,$$
	which acts on functions in $C^\infty(\R \times [0,h^{-\frac23} \tfrac{R}{2}])$. One has explicitly
	\begin{align*}
		\widetilde{L}^\varphi(h) &=  h^{2/3}D_t^2 + \left[(1-h^{2/3} t \, \kappa(s))^{-\frac{1}{2}} (hD_s + i\varphi^\prime) (1-h^{2/3} t \, \kappa(s))^{-\frac{1}{2}} \right]^2 \\
		& \qquad \qquad + V(s) + h^{2/3} t \alpha(s) - \frac{h^2 \kappa(s)^2}{4(1-h^{2/3} t \, \kappa(s))^2}\,,
	\end{align*}
%
	and this can be expanded in powers of $h^{\frac13}$ (indeed, note that the expression of $\widetilde{L}^\varphi(h)$ contains both $h^{2/3}$ and $h$, which can be rewritten as powers of $h^{1/3}$). In particular, we use that 
	$$\frac{1}{1 - h^{2/3} t \kappa(s)} = \sum_{n = 0}^\infty h^{2n/3} t^n \kappa(s)^n$$
	where the series converges normally with respect to the supremum norm over $\R \times (0,h^{-2/3}\tfrac{R}{2})$ (recalling that $|\kappa| \leq R^{-1}$ since $\partial \Omega$ is $R$-flat). The cancellation of the leading order, 
	$$\widetilde{L}^\varphi(h) = V - \varphi_0'^2 + O(h^{2/3}),$$
	leads to the function of $\varphi_0$ given by \eqref{eq:def_phi0phi1}. More generally, the expansion to order $N$ reads
	\begin{align}\nonumber
		\widetilde{L}^{\varphi}(h) & = \overbrace{V - \varphi_0'^2}^{=0} + h^{2/3}\overbrace{\left( \sum_{j = 0}^N h^{j/3} \ell_j \right)}^{=:\ell^{[N]}(h)}\\
		&\quad + h^{2(N+1)/3} \left(r_{N,0}(h^{2/3}\kappa(s) t) + r_{N,1}(h^{2/3}\kappa(s)t) D_s +
		r_{N,2}(h^{2/3}\kappa(s)t) D_s^2\right)\,,
		\label{eq:BKW_expand_m}
	\end{align}
	where $r_{N,\nu} \in C^\infty_{\rm bounded}([0,\frac12])$,  $\nu \in \{0,1,2\}$, and where $\ell_j$ are differential operators, the first of which are given by
	\begin{align}
		\label{eq:defLphi0}
		\ell_0 & = D^2_t + t \omega(s) -2\varphi^{\prime}_0(s)\varphi^{\prime}_1(s) \\\label{eq:defLphi1}
		\ell_1 & =  2\varphi^{\prime}_0(s) \partial_s + \varphi^{\prime\prime}_0(s).
	\end{align}
	and which, for $j \geq 2$, $\ell_j$, have the form
	$$\ell_j = \ell_{j,2}(s,t)\partial_s^2 +   \ell_{j,1}(s,t)\partial_s + \ell_{j,0}(s,t) \,,$$
	for some polynomials $\ell_{j,\nu}(s,t)$ of degree at most $j+1$ in $t$ with $C^\infty_{\rm bounded}(\R)$ coefficients in $s$.
	
	\subsubsection*{Step 2: reformulation as a triangular system of PDEs on $\R \times \R_+$}
	
	We now restrict our attention to the operator between brackets in \eqref{eq:BKW_expand_m}, \emph{i.e.},
	$$\ell^{[N]}(h) := \sum_{j = 0}^N h^{j/3}\ell_j,$$
	and let it act of functions in $C^\infty(\R \times \R_+)$; this is possible because the dependence of all $\ell_j$ with respect to $t$ is polynomial. We seek $\lambda^{\rm wkb}(h)$ and the functions $a_0,\ldots,a_N$ so that
	\begin{equation}
		\label{eq:BKW_remainder_rk}
		\Big(h^{2/3} \ell^{[N]}(h) - \lambda^{\rm wkb}(h)\Big)\widetilde{a}_h = h^{2/3+N}\sum_{n = 0}^N h^{n/3}r_n
	\end{equation} 
	for some $r_0,\ldots,r_N \in C^\infty(\R,\mathscr{S}(\overline{\R_+}))$, where $\widetilde{a}_h = \sum_{j = 0}^N h^{j/3} a_j$. Expanding $\lambda^{\rm wkb}(h) = h^{2/3}\sum_{j = 0}^N \lambda_j h^{j/3}$, the left-hand side of \eqref{eq:BKW_remainder_rk} can be rewritten as 
	$$\Big(h^{2/3} \ell^{[N]} - \lambda^{\rm wkb}(h)\Big)\widetilde{a}_h = h^{2/3} \sum_{j = 0}^N \sum_{k = 0}^N h^{\frac{j+k}{3}} (\ell_j - \lambda_j) a_k\,;$$
	therefore, if we can select the $a_0,\ldots,a_N$ and $\lambda_0,\ldots,\lambda_N$ so that
	\begin{equation}
		\label{eq:system_WKB}
		\sum_{j = 0}^n(\ell_j - \lambda_j) a_{n-j} = 0 \qquad \forall n \in \{0,\ldots,N\}\,,
	\end{equation}
	then \eqref{eq:BKW_remainder_rk} holds. Moreover, \eqref{eq:BKW_remainder_rk} implies the estimate \eqref{eq:estim_WKBconstruction} thanks to the properties of the remainders $r_{N,\nu}$ in \eqref{eq:BKW_expand_m}. Thus, to prove \eqref{eq:estim_WKBconstruction}, it remains to show that one can choose the $a_j$ and $\lambda_j$ such that \eqref{eq:system_WKB} holds.

	\subsubsection*{Step 3: Solving the system \eqref{eq:system_WKB}}
	
	For every $j \in \{0,\ldots,N\}$, we seek $a_j(s,t)$ under the form 
	\begin{equation}
		\label{eq:forme_an_tilde}
		a_j(s,t) = A_s(t) f_j(s) + B_j(s,t)
	\end{equation}
	where $A_s$ is defined in \eqref{eq:defAs}, and where $f_n \in C^\infty(\R)$ and $B_n \in C^\infty(\R; \mathscr{S}(\overline{\R_+}))$. As we see below, this corresponds to a decomposition of $a_j$ on the kernel and the image of the operator $(\ell_0 - \lambda_0)$. Corollary \ref{cor:construct_atilde} below shows that one choose the functions $f_j$ and $B_j$ in \eqref{eq:forme_an_tilde} so that \eqref{eq:system_WKB} holds; the proof involves a recursive construction, with Lemmas \ref{lem:WKB_homogenous} and \ref{lem:WKB_inhomogenous} below used for the initialization and the inductive step, respectively. 
	
	\begin{lemma}
		\label{lem:WKB_homogenous}
		Let $\ell_0$ be defined in \eqref{eq:defLphi0}, $\varphi_0,\varphi_1$ given by \eqref{eq:def_phi0phi1} and $\lambda = |z_1|$. Then, for any $f_0 \in C^\infty(\R)$, the function $a_0(s,t) := A_s(t) f_0(s)$ satisfies
		$$(\ell_0 - \lambda_0) a_0 = 0.$$
		Moreover, $a_0 \in C^\infty(\R;\mathscr{S}(\overline{\R_+}))$ and $a_0(s,0) = 0$ for all $s \in \R$. 
	\end{lemma}
	\begin{proof}
		The result can be checked by direct calculation, but in what follows we indicate a method to derive the correct choices for $\lambda_0$ and $a_0$ without knowing them already. 
		The equation reads
		\begin{equation}
			\label{eq:first_equation_WKB}
			(D_t^2 + \omega(s)) a_0(s,t) = (2\varphi'_0(s) \varphi'_1(s) + \lambda_0) a_0(s,t).
		\end{equation}
		Considering this equation for a fixed $s$, this prompts us to choose $2\varphi'_0(s) \varphi'_1(s) + \lambda_0$ as an eigenvalue of $D_t^2 + \omega(s)t$, that is (by the results recalled in \S\ref{sec.Airy})
		$$2\varphi'_0(s) \varphi'_1(s) + \lambda_0 \in \big\{|z_n| \omega(s)^{2/3} \,\mid\, n \geq 1\big\}.$$
		Choosing the least eigenvalue leads to the condition
		\begin{equation}
			\label{eq:solve_varphi1_mu0}
			2\varphi'_0(s) \varphi'_1(s) + \lambda_0 = |z_1|\omega(s)^{2/3}.
		\end{equation}
		For $s = 0$, using that $\varphi'_0(0) = 0$ and $\omega(0) = 1$ by \eqref{eq:def_omega}, one is led to
		\begin{equation}
			\label{eq:choice_mu0}
			\lambda_0 := |z_1|.
		\end{equation}
		In turn, inserting $\lambda_0 = |z_1|$ in \eqref{eq:solve_varphi1_mu0} tells us that $\varphi_1$ should satisfy
		$$\varphi'_1(s) = |z_1|\frac{\omega(s)^{2/3}-1}{2\varphi'_0(s)}\,,$$
		leading to the choice \eqref{eq:def_phi0phi1}. 
		Finally, according to the above, a solution $a_0$ is obtained by taking $a_0(s,\cdot)$ as an eigenfunction of $D_t^2 + \omega(s) t$ for every $s$, \emph{i.e.}, 
		\begin{equation}
			\label{eq:choice_a0}
			a_0(s,t) := A_s(t) f_0(s),
		\end{equation}
		for some yet unknown smooth function $f_0 \in C^\infty(\R)$.
	\end{proof}

	\begin{lemma}
		\label{lem:WKB_inhomogenous}
		Given $h \in C^\infty(\R;\mathscr{S}(\overline{\R_+}))$, there exists $B \in C^\infty(\R;\mathscr{S}(\overline{\R_+}))$, $g \in C^\infty(\R)$, $\lambda \in \R$ and $f \in C^\infty(\R)$ such that 
		$$(\ell_0 - \lambda_0)B = -(\ell_1 - \lambda_1) (A_s g) + h + \lambda A_s f_0$$
		where $\lambda_1 = \sqrt{\tfrac{V''(0)}2}$ and $f_0$ is given by \eqref{eq:def_f0_intro}. 
	\end{lemma}
	\begin{proof}
		We claim that one can choose $g$ and $\lambda$ such that for all $s \in \R$, 
		\begin{equation}
			\label{eq:claim_WKB_induct}
			\big\langle -(\ell_1 - \lambda_1) (A_s g) + h - \lambda A_s f_0 , A_s\big \rangle_{L^2(\R_+)} = 0.
		\end{equation}
		The existence of the function $B$ then follows by Lemma \ref{lem:Grushin}. 
		
		By the definition of $\ell_1$ in \eqref{eq:defLphi1}, the orthogonality condition \eqref{eq:claim_WKB_induct} reads
		\begin{align*}
			&-\big \langle (2\varphi'_0(s) + \varphi''_0(s))(A_s g),A_s\big \rangle_{L^2(\R_+)} + \lambda_1 g(s) \big\langle A_s,A_s\big \rangle_{L^2(\R_+)}\\ 
			&\hspace{6cm} = \langle h,A_s\rangle_{L^2(\R_+)} - \lambda f_0(s)\langle A_s,A_s\rangle_{L^2(\R_+)}.
		\end{align*}
		Using that $\langle A_s,A_s\rangle = 1$ and $\langle \partial_s A_s ,A_s\rangle = 0$, this is equivalent to 
		\begin{equation}
			\label{eq:transport_ODE}
			(2\varphi_0'(s)\partial_s + \varphi_0''(s) - \lambda_1)g  = H - \lambda f_0
		\end{equation}
		where $H \in C^\infty(\R)$ is given by $H(s) = \langle h,A_s\rangle_{L^2(\R_+)}$. Eq.~\eqref{eq:transport_ODE} is the transport equation arising in standard WKB constructions in dimension $1$ in the bottom of non-degenerate potential wells; it is well-known (see, \emph{e.g.}, \cite[Lemma A.2]{AFHR2025}) that, for $\lambda_1 = \varphi''_0(0) = \sqrt{\tfrac{V''(0)}{2}}$, there is a unique $g \in C^\infty(\R)$ and a unique $\lambda \in \R$ such that \eqref{eq:transport_ODE} holds. 
	\end{proof}
	
	\begin{corollary}
		\label{cor:construct_atilde}
		Let $N \in \mathbb{N}$, let $\varphi_0,\varphi_1$ be as in \eqref{eq:def_phi0phi1}, $\lambda_0 = |z_0|$, $\lambda_1 = \sqrt{\frac{V''(0)}{2}}$ and $a_0$ as in \eqref{eq:def_a0_intro}.  
		There exists $a_1,\ldots,a_N \in C^\infty(\R;\mathscr{S}(\overline{\R_+}))$ and $\lambda_2,\ldots,\lambda_N \in \R$ satisfying the PDE system \eqref{eq:system_WKB}.
	\end{corollary}
	\begin{proof}
		We seek $a_0,\ldots,a_N$ under the form \eqref{eq:forme_an_tilde}.  
		By Lemma \ref{lem:WKB_homogenous}, we may choose $f_0$ as in \eqref{eq:def_f0_intro} and $B_0 = 0$ to solve \eqref{eq:system_WKB} for $n = 0$. Next assume by induction that $B_0,\ldots,B_k$, $f_0,\ldots,f_{k-1}$ and $\lambda_0,\ldots,\lambda_{k}$ are constructed, with $\lambda_0$ and $\lambda_1$ as in the statement, and that \eqref{eq:system_WKB} holds for $n = 0,\ldots,k$ with $a_n := A_s f_n + B_n$   (with $f_k \in C^\infty(\R)$ arbitrary). The next equation is 
		$$(\ell_0 - \lambda_0) a_{k+1} = - \left[(\ell_1 - \lambda_1) a_k + \ldots + (\ell_{k+1} - \lambda_{k+1})a_0\right].$$
		Replacing the $a_n$ by their expressions in terms of $f_n$ and $B_n$, and using that $(\ell_0 - \lambda_0) (A_s f) = 0$ for any $f \in C^\infty(\R)$, this is equivalent to
		\begin{align*}
			(\ell_0 - \lambda_0) B_{k+1} 
			&= - \left[(\ell_1 - \lambda_1) (A_s f_k + B_k) + \ldots + (\ell_{k+1} - \lambda_{k+1})(A_s f_0)\right] \\
			&=: -(\ell_1 - \lambda_1) (A_s f_k) + h + \lambda_{k+1} A_s f_0 
		\end{align*}
		where $h \in C^\infty(\R;\mathscr{S}(\overline{\R_+}))$ only depends on previously constructed quantities. By Lemma~\ref{lem:WKB_inhomogenous}, there exist $B_{k+1}$, $f_k$ and $\lambda_{k+1}$ such that this equation holds. By induction, this completes the proof.
	\end{proof}
	
	\subsection{Proof of Lemma \ref{lem:WKBL2norm}}
	
	We start by the following lemma.
	\begin{lemma}\label{lem:Laplace}
		Let $K_1\subset K_2 \subset \R$ be two compact sets. There exists $h_0$ and $C > 0$ such that the estimate
		\begin{equation}
			\label{eq:estime_Laplace}
			\abs{\int_{-\infty}^{\infty} \exp\left(\frac{-\phiwkb(s)}{h}\right)^2\chi(s)^2a(s){d}s} \leq C \sqrt{h}\|a\|_{L^\infty(\supp \chi)}
		\end{equation}
	  	holds for any $h \in (0,h_0)$, any function $a\in C^\infty(\R)$ and any function $\chi \in C^\infty_c(\R)$ with $0 \leq\chi \leq 1$, such that $\supp \chi  \subset K_2$ and $\chi \equiv 1$ on $K_1$. Moreover, if $a(0) \neq 0$, then
		\begin{equation}
			\label{eq:equivalent_Laplace}
			\int_{\R} \exp\left(\frac{-\phiwkb(s)}{h}\right)^2\chi(s)^2a(s)\,ds \underset{h \to 0}{\sim} a(0)\left(\frac{\pi h}{\varphi^{''}_0(0)}\right)^{1/2}.
		\end{equation}
	\end{lemma}
	\begin{proof}
		Let $\varepsilon>0$. Since $\varphi_0$ and $\varphi_1$ vanish quadratically at $s = 0$ (by \eqref{eq:asymptotics_phi0phi1}), by Taylor approximation, there exists $\delta>0$ such that for all $|s|\leq \delta$, 
	\begin{equation}\label{eq:Taylor phi}
		\bigg|\phiwkb(s)-\frac{\varphi_0^{''}(0)}{2}s^2\bigg|<\frac{\varepsilon}{2}s^2.
	\end{equation}
	Reducing $\delta$ if necessary, one can assume that $[-\delta,\delta] \subset K_1$ 
	so that
	\begin{align*}
		\int_{\R} \exp\left(\frac{-\phiwkb(s)}{h}\right)^2\chi(s)^2 a(s)\,ds
		&=\int_{-\delta}^{\delta} \exp\left(\frac{-2\phiwkb(s)}{h}\right) a(s)\,ds\\
		& \qquad+\int_{K_2 \setminus (-\delta,\delta)} \exp\left(\frac{-2\phiwkb(s)}{h}\right)\chi(s)^2 a(s)\,ds\\
		&=:I_1(h)+I_2(h).
	\end{align*}
	We now estimate $I_1(h)$ and $I_2(h)$ separately. On the one hand, on the compact set $K_2 \setminus (-\delta,\delta)$, one has $\varphi_0\geq \varphi_0(\delta) > 0$ and $\varphi_1$ is bounded. Thus, there exists $c_0>0$ and $h_0$ such that
	\begin{equation*}
		\exp\left(\frac{-2\phiwkb(s)}{h}\right)
		=\exp\left(\frac{-2\varphi_0(s)-2h^{2/3}\varphi_1(s)}{h}\right)
		\leq \exp(-c_0/2h),
	\end{equation*} 
	for $h$ small enough, showing that
	\begin{equation}
		\label{eq:I2(h)}
		|I_2(h)| \leq \|a\|_{L^\infty(\supp \chi)} e^{-\frac{c_0}{2h}}.
	\end{equation}
	On the other hand, by \eqref{eq:Taylor phi}, one has 
	\begin{equation}\label{eq:integral bounded}
		\frac{1}{\sqrt{h}}\int_{-\delta}^\delta f_{\varepsilon}^h(s)\,ds \leq \frac{I_1(h)}{\sqrt{h}}  \leq 	\frac{1}{\sqrt{h}} \int_{-\delta}^\delta f_{-\varepsilon}^h(s)\,ds,
	\end{equation}
	where $$f_{\pm \varepsilon}^h(s)= \exp\left(- \frac{s^2(\varphi_0^{''}(0)\pm \varepsilon)}{h}\right) a(s)$$
	Using the change of variables $s=\left(\frac{h}{\varphi_0^{''}(0)-\varepsilon}\right)^{1/2}u$ and applying the dominated convergence theorem, one finds
	\begin{align*}
		\lim_{h\to 0}\frac{1}{\sqrt{h}}\int_{-\delta}^\delta f_{\pm\varepsilon}^h(s)\,ds
		&= \frac{a(0)}{(\varphi^{''}_1(0)\pm\varepsilon)^{1/2}}\int_\R \exp\left(-u^2\right)\,du =a(0) \left(\frac{\pi }{\varphi^{''}_1(0)\pm\varepsilon}\right)^{1/2}.
	\end{align*}
	Thus,  \eqref{eq:integral bounded} becomes 
	\begin{equation*}
		a(0)\left(\frac{\pi}{\varphi^{''}_1(0)+\varepsilon}\right)^{1/2}\le \underline{\lim}_{h \to 0}  \frac{I_1(h)}{\sqrt{h}}  \leq \overline{\lim}_{h \to 0} \frac{I_1(h)}{\sqrt{h}} \le a(0)\left(\frac{\pi  }{\varphi^{''}_1(0)-\varepsilon}\right)^{1/2},
	\end{equation*}
	and by sending $\varepsilon \to 0$, we conclude
	\begin{equation}
		\label{eq:I1(h)}
		\lim_{h \to 0}\frac{I_1(h)}{\sqrt{h}}  = \chi(0)^2 a(0) \left(\frac{\pi}{\varphi_1''(0)}\right)^{1/2}.
	\end{equation}
	This shows the asymptotic estimate \eqref{eq:equivalent_Laplace}, and the bound \eqref{eq:estime_Laplace} follows using \eqref{eq:I2(h)}.
	\end{proof} 
%
	
	\begin{proof}[Proof of Lemma \ref{lem:WKBL2norm}]
	One has
		\begin{align}\label{eq: decomp produit scalar}
			\|\chi \psi_h^{\rm wkb}\|_{L^2(\R \times \R_+)}^2= \sum_{0 \leq i,j \leq N} h^{\frac{2}{3} + \frac{i+j}{3} + \frac{1}{2}} \int_{0}^\infty I_{i,j}(v;h)\,dv
		\end{align}
		where for all $i,j \in \{0,\ldots,N\}$, $v \in \R_+$ and $h > 0$,
		$$I_{i,j}(v;h) := \frac{1}{\sqrt{h}}\int_{\R} e^{-2\phiwkb(s)/h} \chi(s,h^{2/3}v)^2 a_i(s,v) a_j(s,v)\,ds.$$
		
		We claim that there exists $C > 0$ such that for all $i,j \in \{0,\ldots,N\}$, $v \in \R_+$ and $h$ small enough, 
		\begin{equation}
			\label{eq:domination}
			|I_{i,j}(v;h)| \leq \frac{C}{1+v^2}.
		\end{equation}
		Admitting \eqref{eq:domination}, we deduce that 
		$$\|\chi \psi_h^{\rm wkb}\|_{L^2(\R \times \R_+)}^2 = h^{\frac76}\int_{0}^\infty I_{0,0}(v;h)\,dv + o(h^\frac76).$$
		Moreover Lemma \ref{lem:Laplace} gives the pointwise convergence 
		$$I_{0,0}(v;h) \to a_0(0,v)^2 \left(\frac{\pi}{\varphi_0''(0)}\right)^\frac12 \quad \textup{as } h \to 0$$ 
		for any $v \in \R_+$.
		Thus by the dominated convergence theorem and the fact that 
		$$\int_{0}^\infty a_0(0,v)^2\,dv = C_{\rm Ai}^2$$ 
		(from the explicit expression of $a_0$ in \eqref{eq:def_a0_intro}), we deduce that
		$$\|\chi \psi^{\rm wkb}\|^2 \underset{h \to 0}{\sim} C_{\rm Ai}^2 h^{7/6}\left(\frac{\pi}{\varphi''(0)}\right)^{\frac12}. $$
		It remains to show \eqref{eq:domination}. Let $A > 0$ be such that $\supp \chi \subset [-A,A] \times \R_+$. We write
		\begin{align*}
			|I_{i,j}(v;h)|&\leq \frac{\|\chi\|^2_\infty}{\sqrt{h}} \int_{-A}^A e^{-2\phiwkb(s)/h} a_i(s,v)a_j(s,v)\,ds\\
			& \leq  \frac{\|\chi\|^2_\infty}{\sqrt{h}} \int_{-\infty}^\infty e^{-2\phiwkb(s)/h} \widetilde{\chi}(s)^2 a_i(s,v)a_j(s,v)\,ds
		\end{align*}
		where $\widetilde{\chi} \in C^\infty_c(\R)$ is such that $0 \leq \widetilde{\chi} \leq 1$ and $\widetilde{\chi} \equiv 1$ on $[-A,A]$. By Lemma \ref{lem:Laplace}, there exists $C,h_0$ such that 
		$$|I_{i,j}(v;h)| \leq C \sup_{s \in \R} |\widetilde{\chi}(s)^2 a_i(s,v) a_j(s,v)| \quad \textup{for all } v \in \R_+, \,\, h \in (0,h_0).$$
		The idea is now to use the fact that $a_i,a_j \in C^\infty(\R,\mathscr{S}(\overline{\R_+}))$. In particular, the function $s \mapsto \widetilde{\chi}(s)^2a_i(s,\cdot)a_j(s,\cdot)$ is compactly supported and continuous with respect to the topology of $\mathscr{S}(\overline{\R_+})$ induced by the semi-norms $|f|_{\alpha,\beta} := \sup_{t \in \R_+} |(1 + t)^\alpha \partial_t^\beta f(t)|$, hence it is bounded. Thus, there exists $C > 0$ such that 
		$$|\widetilde{\chi}(s)^2a_i(s,\cdot)a_j(s,\cdot)|_{2,0} \leq C \quad \textup{for all } s \in \R.$$
		For any $v > 0$, we then write
		$$\widetilde{\chi}(s)^2 a_i(s,v)a_j(s,v) \leq \frac{1}{(1+ v)^2}|\widetilde{\chi}(s)^2a_i(s,\cdot)a_j(s,\cdot)|_{2,0} \leq \frac{C}{1+ v^2}$$
		and we obtain \eqref{eq:domination} by taking the supremum with respect to $s$. 
	\end{proof}

	\section{Tangential ellipticity and quantized eikonal equation}
	
	\label{sec:tangential_ellip}
	
	\subsection{Motivation}
	
	The approximate eigenfunctions $\psi^{\rm wkb}$ (or more precisely, $\chi \psi^{\rm wkb}$ in Corollary \ref{cor:approxL2}) constructed in the previous section lie at a $O(h^J)$ distance, with respect to the $L^2$ norm, of a true eigenfunction of $L(h)$. But in most regions of $\R \times (0,\tfrac{R}{2})$, when $h \to 0$, this error is already {\em much larger} than the approximate eigenfunction itself. Indeed, due to the factor $e^{-\phiwkb(s)/h}$, the approximate eigenfunction is bounded by $e^{-C/h}$ for some $C > 0$ in any region where $|s| \geq s_0 >0 $. Since our aim is to prove a pointwise estimate of the eigenfunction, we must bound the approximation error at any point of the neighborhood by a quantity smaller than the magnitude of our Ansatz in the limit $h \to 0$; for this, Corollary \ref{cor:approxL2} is clearly insufficient.

	To get the required improvement, we need to fully use the tangential ellipticity of $L(h)$, as we outline in the following sketched argument. Suppose that there exists a smooth function $s \mapsto \phi(s)$ which is bounded as well as its derivatives, vanishes quadratically at $s = 0$, and is such that the following ellipticity property holds
	\begin{equation}
		\label{eq:goal_ellipticity}
		\textup{Re} \left(e^{\phi/h} (L(h) - 	\lambda)e^{-\phi/h} \right) + Ch \mathds{1}_{\{|s|\lesssim \sqrt{h}\}} \gtrsim h
	\end{equation}
	(in the sense of quadratic forms), for any 
	$\lambda = \lambda_1(L(h)) + O(h)$.  
	If we apply this inequality to the function $u := e^{\phi/h}(\Id - \Pi_1(h)) (\chi \psi^{\rm wkb})$, we then obtain 
	\begin{align*}
	\|e^{\phi/h} (\Id - \Pi_1(h))(\chi \psi^{\rm wkb})\| &\lesssim h^{-1} \|e^{\phi/h}(L(h) - \lambda)(\Id - \Pi_1(h))(\chi \psi^{\rm wkb})\| \\
	& \qquad + \|\mathds{1}_{\{|s| \lesssim \sqrt{h}\}} e^{\phi/h} (\Id - \Pi_1(h))(\chi \psi^{\rm wkb})\|
	\end{align*}
	where $\|\cdot\|$ stands for the $L^2$-norm over $\R \times (0,\tfrac{R}{2})$. Choosing exactly $\lambda = \lambda_1(L(h))$, the first term in the right-hand side simplifies to $\|e^{\phi/h}(L(h) - \lambda) (\chi\psi^{\rm wkb})\|$. Moreover, due to the quadratic behavior of $\phi$ near $0$, one has $\|\mathds{1}_{\{s \lesssim \sqrt{h}\}}e^{\phi/h}\|_{L^\infty(\R \times (0,R/2))} < \infty$. This leads to 
	$$\|e^{\phi/h} (\Id - \Pi_1(h))(\chi \psi^{\rm wkb})\| \lesssim h^{-1} \|e^{\phi/h} (L(h) -\lambda) (\chi \psi^{\rm wkb})\| + \|(\Id - \Pi_1(h)) (\chi \psi^{\rm wkb})\|\,.$$
	Thus if an elliptic estimate such as \eqref{eq:goal_ellipticity} holds, we get an exponential bound on $(\Id - \Pi_1(h))(\chi \psi^{\rm wkb})$ from: (i) an $L^2$ bound of the same quantity (note that Corollary \ref{cor:approxL2} gives such a bound), and (ii) an exponential bound on the residual error $(L(h) - \lambda)(\chi \psi^{\rm wkb})$ (note that Proposition \ref{prop:WKBconstruction} gives such a bound when $\phi = \phiwkb$ and $\lambda = \lambda^{\rm wkb}(h)$). 
	
	Importantly, the elliptic bound \eqref{eq:goal_ellipticity} {\em does not hold} with $\phi = \phiwkb$, see Remark \ref{rem:phiwkb_not_subsolution} below. But there exists a suitable weight function $\phi_h$ that is sufficiently close to $\phiwkb$ for the purpose of the proof, for which \eqref{eq:goal_ellipticity} holds. This function $\phi_h$ will be constructed in Section \ref{sec:subsolution}. 
	
	
	To analyze the requirements on $\phi$ for \eqref{eq:goal_ellipticity} to hold, we expand
	\begin{equation}
	\begin{split}
		e^{\phi/h} (L(h) - \lambda) e^{-\phi/h} &= (hD_t)^2 + (m^{-1/2} (hD_s + i \phi') m^{-1/2})^2 + t \alpha(s) + V(s) - \frac{h^2 \kappa(s)^2}{4m(s,t)^2}\\
		& = (hD_t)^2 + (m^{-1/2} (hD_s) m^{-1/2})^2 - \frac{\phi'(s)^2}{m(s,t)^2}\\
		& \qquad + m^{-1/2} (hD_s) m^{-1} (i \phi') m^{-1/2} + m^{-1/2} (i \phi') m^{-1} (hD_s) m^{-1/2}\\
		& \qquad + t \alpha(s) + V(s) - \frac{h^2 \kappa(s)^2}{4m(s,t)^2} - \lambda\,.
	\end{split}
	\label{eq:calculation_Lphi}
	\end{equation}
	Since multiplication by $i \phi'$ is a skew-symmetric operation on $L^2$, whereas $(hD_s)$ is self-adjoint, the operator 
	$$m^{-1/2} (hD_s) m^{-1} (i \phi') m^{-1/2} + m^{-1/2} (i \phi') m^{-1} (hD_s) m^{-1/2}$$
	appearing above is skew-symmetric. Moreover, $(m^{-1/2}(hD_s)m^{-1/2})^2$ is self-adjoint and non-negative. Thus 
	$$\textup{Re}\left(e^{\phi/h} (L(h) - \lambda) e^{-\phi/h}\right) \geq (hD_t)^2 + t \alpha(s) + V(s) - \frac{\phi'(s)^2}{m(s,t)^2}  - \lambda - \frac{h^2 \kappa(s)^2}{4m(s,t)^2}\,.$$
	Consider the following $s$-dependent, one-dimensional ``Airy-like'' operator 
	\begin{equation}
	\label{eq:def_Aphi1}
	\mathscr{A}^\phi(s;h) := (hD_t)^2 + t \alpha(s) + V(s) - \frac{\phi'(s)^2}{m(s,t)^2}
	\end{equation}
	acting on $L^2((0,\tfrac{R}{2}))$, with domain 
	\begin{equation}
		\label{eq:def_Aphi2}
		\mathrm{D}_{\mathscr{A}}(R) := H^2((0,\tfrac{R}{2})) \cap H^1_0((0,\tfrac{R}{2})).
	\end{equation}
	Then, using the min-max theorem, the Fubini theorem and the density of smooth compactly supported functions in $H^1_0(\mathbb{R} \times (0,\tfrac{R}{2}))$, 
	one has
	\begin{equation}
	\label{eq:lower_bound_Lphi}
	\textup{Re}\left(e^{\phi/h} (L(h) - \lambda) e^{-\phi/h}\right) \geq \lambda_1(\mathscr{A}^\phi(s;h)) - \lambda - \frac{h^2 \kappa(s)^2}{4m(s,t)^2}
	\end{equation}
	in the sense of quadratic forms on $H^1_0(\R \times (0,\tfrac{R}{2}))$, 
	where $\lambda_1(\mathscr{A}(s;h))$ denotes the (operator of pointwise multiplication by the) smallest eigenvalue of $\mathscr{A}(s;h)$. Up to the $O(h^2)$ term which will play no role in what follows, and recalling that 
	$\lambda_1(L(h)) \sim |z_1|h^{2/3}$
	(by Corollary \ref{cor:approxL2}), 
	the critical case to consider is when
	\begin{equation}
		\label{eq:eikonal}
		\lambda_1(\mathscr{A}^\phi(s;h)) - |z_1|h^{2/3} = 0.
	\end{equation}
	The key result of this section, Proposition \ref{prop:tangential_ellipticity}, is that the ellipticity \eqref{eq:goal_ellipticity} will hold so long as $\phi$ remains sufficiently smaller than the critical function $\phi$ given by the solution to eq.~\eqref{eq:goal_ellipticity}, with the latter being essentially the WKB phase $\phiwkb$ (see Remark \ref{rem:phiwkb_not_subsolution} below).

	
	\subsection{Subsolutions}
	
	Here and in the remainder of this section, we fix $R > 0$, $\Omega$ an admissible domain with an $R$-flat boundary, and $L(h)$ is the operator defined in Definition \ref{def:L(h)}. 
	Motivated by the above discussion, and following \cite[Definition 2.1]{AFHR2025}, we introduce the following definition. 
	
	\begin{definition}[Subsolution]
	\label{def:subsolution}
	Let $h_0 > 0$ and for $h \in (0,h_0)$, let $\phi_h : \R \to \R_+$ be a smooth function, with $\phi_h$ and $\phi_h'$ bounded on $\R$. Given $\beta,\rho > 0$, We say that $(\phi_h)_{h \in (0,h_0)}$ is a {\em family of subsolutions (of the eikonal equation \eqref{eq:eikonal})}, with constants $(\rho,\beta,h_0)$, if it satisfies
	$$\lambda_1(\mathscr{A}^{\phi_h}(s;h)) - |z_1|h^{2/3} \geq  (1+\rho) h \mathds{1}_{\{|s| \geq \beta\sqrt{h}\}} - h$$
	for all $s \in \R$ and all $h \in (0,h_0)$, 
	where $\mathscr{A}^{\phi_h}(s;h)$ is defined by taking $\phi = \phi_h$ in \eqref{eq:def_Aphi1}--\eqref{eq:def_Aphi2}. 
	\end{definition}
	We now prove the ellipticity property \eqref{eq:goal_ellipticity} when $\phi$ is a subsolution. We state the result using the semiclassical Sobolev norm
	$$\|u\|^2_{H^M_h(K)} := \sum_{|\alpha|\leq M} h^{2|\alpha|}\|\partial^\alpha u\|^2_{L^2(K)}.$$
	When $K$ is not specified, the norms are over $\R \times (0,\frac{R}{2})$. 
	\begin{proposition}[Tangential ellipticity]
		\label{prop:tangential_ellipticity}
		For every $M \in \mathbb{N}$ and $0 < \rho' < \rho$, there exists $C_{\rho,\rho',M} > 0$ such that the estimate
		\[\|\psi\|_{H^{M+2}_h}\leq C_{\rho,\rho',M} (1 + \|\phi'_h\|_{W^{M,\infty}})^2\left( h^{-1}\|e^{\phi_h/h}(L(h)-\lambda)e^{-\phi_h/h}\psi\|_{H^M_h}+\|\mathds{1}_{\{|s| \leq \beta \sqrt{h}\}}\psi\|_{L^2}\right)\] 
		holds for all $\beta, h_0 > 0$, $h\in (0,h_0)$, $\lambda \in D(h^{\frac23}|z_1|,\rho'h)$, $\psi \in \DL(R) \cap H^{M+2}_h(\R \times (0,\frac R2))$ and for any subsolution $(\phi_h)_{h \in (0,h_0)}$  with constants $(\rho,\beta,h_0)$ in the sense of Definition \ref{def:subsolution}. 
	\end{proposition}
	To prove Proposition \ref{prop:tangential_ellipticity}, we use the following elliptic regularity of $L(h)$. 
	\begin{lemma}[Elliptic regularity of $L(h)$]
		For any $M \in\mathbb{N}$, there exists $C_M >0$ such that 
		$$\|u\|_{H^{M+2}_h} \leq C_M (\|L(h)u\|_{H^M_h} + \|u\|_{L^2})$$
		for all $u \in\mathrm{D}_L(R) \cap H^{M+2}_h(\R\times (0,\tfrac R2))$ and $h > 0$ small enough.  
	\end{lemma}
	This can be shown via a standard technique, \emph{e.g.}, as in \cite[Theorem 4.18]{mclean2000strongly}. For the reader's convenience, more details are provided in Appendix \ref{sec:elliptic_regularity}. 

	We deduce a similar result for the conjugated operator $L^{\phi_h} := e^{\phi_h/h} L(h) e^{-\phi_h/h}$. 
	\begin{corollary}[Elliptic regularity of $L^{\phi_h}(h)$]
		\label{cor:ellip_Lphi}
		For any $M \in \mathbb{N}$, there exists $C_M > 0$ and $h_0 > 0$ such that the estimate 
		$$\|u\|_{H_h^{M+2}} \leq C_M(1+\|\phi'_h\|_{W^{M,\infty}})^2(\|L^{\phi_h}(h)u\|_{H_h^M} + \|u\|_{L^2})$$
		holds for any $h \in (0,h_0)$, $u \in \mathrm{D}_L(R) \cap H_h^{M+2}(\R \times (0,\tfrac{R}{2})$, $\rho,\beta > 0$ and any family of subsolutions $(\phi_h)_{h \in (0,h_0)}$ (for some constants $(\rho,\beta,h_0)$).
	\end{corollary}
	\begin{proof}
		This follows by induction using the elliptic regularity of $L(h)$ and the fact that 
		$$L^{\phi_h}(h) - L(h) = R^{\phi_h}(h)$$
		where $R^{\phi_h}(h)$ is a differential operator of order $1$ such that 
		$$\|R^{\phi_h}(h) u\|_{H^{M}_h} \leq C_M (\|(\phi'_h)^2\|_{W^{M,\infty}} + \|\phi'_h\|_{W^{M,\infty}}) \|u\|_{H^{M+1}_h}$$
		(from the explicit calculation \eqref{eq:calculation_Lphi}).
	\end{proof}
	
	
	\begin{proof}[Proof of Proposition \ref{prop:tangential_ellipticity}]
		Using elliptic regularity of $L^{\phi_h}(h)$ (Corollary \ref{cor:ellip_Lphi} above), we have
		$$\|\psi\|_{H_h^{M+2}} \leq C_{\rho,\rho',M}(1 + \|\phi'_h\|_{W^{M,\infty}}^2) \left(\|(L^{\phi_h}(h) - \lambda) \psi\|_{H^{M}_h} + (1 + |\lambda|)\|\psi\|_{L^2}\right).$$
		Since $|\lambda| = O(h^{2/3})$, it only remains to show the estimate in $L^2$ norm
		\begin{equation}
		\label{eq:Lphi_ellip_L2}
		\|\psi\|_{L^2} \leq C_{\rho,\rho',M} \left(h^{-1}\|(L^{\phi_h}(h) - \lambda) \psi\|_{L^2} + C\|\mathds{1}_{\{|s|\leq \beta \sqrt{h}\}}\psi\|_{L^2}\right).
		\end{equation}
		
		To see this, we use the lower bound \eqref{eq:lower_bound_Lphi}, the definition of a subsolution, and the assumption on $\lambda$, to obtain the estimate
		$$\left\langle (L^{\phi_h}(h) - \lambda) \psi ,\psi \right\rangle \geq \left\langle \left((1 + \rho) h\mathds{1}_{\{|s|\geq \beta \sqrt{h}\}} - (1 + \rho')h \right) \psi,\psi\right\rangle - Ch^2 \|\psi\|^2_{L^2}.$$
		Adding the operator $(1 + \rho)h \mathds{1}_{\{|s|\leq \beta\sqrt{h}\}}$ on both sides, we obtain
		\begin{align*}
		\left\langle (L^{\phi_h}(h) - \lambda) \psi ,\psi \right\rangle + (1 + \rho)h\left\langle \mathds{1}_{\{|s|\leq \beta \sqrt{h}\} }\psi,\psi\right\rangle &\geq \big((\rho - \rho')h - Ch^2\big) \|\psi\|^2_{L^2} \\
		& \geq \frac{\rho - \rho'}{2}h \|\psi\|^2_{L^2}
		\end{align*}
		for $h$ small enough. We deduce \eqref{eq:Lphi_ellip_L2} using the Cauchy-Schwarz inequality.
	\end{proof}


	\subsection{First eigenvalue asymptotics for Airy-type operators}

	To make the requirements in Definition \ref{def:subsolution} more explicit, we now investigate the asymptotic behavior, for all $s \in \R$, of $\lambda_1(\mathscr{A}^\phi(s;h))$ as $h \to 0$. Given $u : [0,L] \to \R$ a bounded, twice-differentiable function on $[0,L]$, we use the notation $\lambda_1^{D}((hD_t)^2 + a(t))$ to denote the first eigenvalue of the Dirichlet realization of $(hD_t)^2 + a(t)$ acting on $L^2([0,L])$. 	
	\begin{proposition}[First eigenvalue asymptotic of Airy-type operators]
		\label{prop:lambda1_airy}
		Let $L > 0$, and let $0 < c_- < c_+$. There exists $C(L,c_-,c_+)$ and $h_0 > 0$ such that the inequality
		$$\Big|\lambda_1^{D}((hD_t)^2 + a(t)) - a(0) - |z_1|a'(0)^{\frac23}h^{\frac23}\Big| \leq C(L,c_-,c_+) h^{4/3}$$
		holds for all $h \in (0,h_0)$ and for all $a :[0,L] \to \R$ satisfying $a'(t) \in [c_-,c_+]$ for all $t \in [0,L]$ and $\max_{[0,L]}|a''| < c_+$.  
%
%
	\end{proposition}
	
	\begin{remark}[$\phiwkb$ and the eikonal equation]
		\label{rem:phiwkb_not_subsolution}
		For a fixed $s \in \mathbb{R}$, let us apply Proposition \ref{prop:lambda1_airy} with $a(t) := t\alpha(s) + V(s) - \frac{\phi'(s)^2}{m(s,t)^2}$. On has $a(0) = V(s) - \phi'(s)^2$ and $a'(0) = \alpha(s) - 2\kappa(s)\phi'(s)^2$. Thus, with $\mathscr{A}^\phi$ as in \eqref{eq:def_Aphi1}--\eqref{eq:def_Aphi2}, one has
		$$\lambda_1(\mathscr{A}^{\phi}(s;h)) - |z_1|h^{2/3}= V(s) - \phi'(s)^2 + h^{2/3}|z_1|\left((\alpha(s) - 2 \kappa(s)\phi'(s)^2)^{2/3}-1\right) + h^{4/3} \varepsilon(h)$$
		Using this expression, one can check that $\phiwkb$ almost solves the eikonal equation \eqref{eq:eikonal}, leaving only a $O(h^{4/3})$ reminder. In particular, $(\phiwkb)_{h \in (0,h_0)}$ is not a family of subsolutions in the sense of Definition \ref{def:subsolution}.  
	\end{remark}
	
	For the proof of Proposition \ref{prop:lambda1_airy}, we need the following Agmon estimate, which follows from an immediate adaptation of the proof of Proposition \ref{prop:Agmon_x1}.
	
	\begin{lemma}
			\label{lem:Agmon_airy}
			Let $c > 0$, let $\phi(t) := \frac{2\sqrt{c}}{3}t^{\frac32}$ and let $\phi_\varepsilon = (1 - \varepsilon)^{1/2}$. For all $\rho > 0$ and $\varepsilon > 0$, there exists $C_{\rho,\varepsilon}$ such that the inequality 
			$$\|hD_t(e^{\phi_\varepsilon/h} \psi)\|_{L^2(U)} +\|\sqrt{t}(e^{\phi_\varepsilon/h} \psi)\|_{L^2(U)}  + h^{1/3}\|e^{\phi_\varepsilon/h} \psi\|_{L^2(U)} \leq C_{\rho,\varepsilon}h^{1/3} \|\psi\|_{L^2(U)}$$
			holds for any open set $U \subset \R_+$, $h > 0$ and $\psi \in \{f \in H^2(U) \cap H^1_0(U) \mid tf \in L^2(U)\}$ satisfying $((hD_t)^2 + a(t))\psi = \lambda \psi$ on $U$ with $\lambda \leq \rho h^{2/3}$ and $a(t) \geq ct$. 
		\end{lemma}
	
	\begin{proof}[Proof of Proposition \ref{prop:lambda1_airy}]
		The proof uses similar ideas as in Proposition \ref{prop:reduction_tube}. We denote by $c$ and $C$ generic constants depending only on $L, c_-$ and $c_+$. 	
		Without any loss in generality, we can assume that $a(0) = 0$. 
		We denote by $\mathcal{A}$ the Dirichlet realization of $(hD_t)^2 + a(t)$ on $L^2([0,L])$ and by $\mathcal{A}^{[1]}$ the self-adjoint realization of $(hD_t)^2 + a'(0)t$ on $L^2(\R_+)$. Let $Q$ and $Q^{[1]}$ be the associated quadratic forms, \emph{i.e.}, 
		$$Q(f) := \int_{0}^L h^2 |D_t f|^2 + a(t)|f|^2\,dt\,, \quad Q^{[1]}(f) := \int_{0}^\infty h^2|D_t f|^2 + a'(0)t |f|^2\,dt.$$ 
		Let $\lambda(h)$ and $\lambda^{[1]}(h)$ be their respective smallest eigenvalue, and let $\psi_h, \psi_h^{[1]}$ be associated $L^2$-normalized eigenfunctions (on $[0,L]$ and $\R_+$, respectively). By the properties of the Airy operator recalled in \S\ref{sec.Airy}, we have explicitly 
		$$\lambda^{[1]}(h) =  |z_1| a'(0)^{2/3} h^{2/3}.$$

		Let $\chi \in C^\infty_c(\R)$ be such that $\supp \chi \subset (-L,L)$ and $\chi \equiv 1$ on $[-\frac{L}{2},\frac{L}{2}]$. Then by the Agmon estimate of Lemma \ref{lem:Agmon_airy} and the same technique as in the proof of Proposition \ref{prop:reduction_tube}, 
		$Q^{[1]}((1-\chi) \psi^{[1]}_h) \leq e^{-c/h}$
		and as a consequence, 
		$$Q^{[1]}(\chi \psi^{[1]}_h) \leq \lambda^{[1]}(h) + e^{-c/h}\,, \quad \|\chi \psi_h\|_{L^2} \geq 1 - e^{-c/h}.$$
		Hence, the min-max theorem, 
		\begin{align*}
			\lambda(h) = \min_{\psi \in H^1_0([0,L])} \frac{Q(\psi)}{\|\psi\|^2_{L^2}}
			& \leq \frac{Q(\chi \psi^{[1]}_h)}{\|\chi \psi^{[1]}_h\|^2_{L^2}} \\
			& \leq \frac{Q^{[1]}(\chi \psi_h^{[1]})+\int_{0}^L (a(t) - a'(0)t) |\chi \psi_h^{[1]}|^2\,dt}{(1 - e^{-c/h})^2}\\
			& \leq \lambda^{[1]}(h) + e^{-c/h} + C\frac{\sup |a''|}{2} \|t \chi \psi_h^{[1]}\|^2_{L^2} 
		\end{align*}
		using the Taylor-Lagrange inequality. Now, we write 
		\begin{align*}
			\|t \chi \psi_h^{[1]}\|^2 = \|t e^{-ct^{3/2}/h} e^{ct^{3/2}/h} \psi_h^{[1]}\|^2_{L^2} &\leq \|t e^{-ct^{3/2}/h}\|^2_{\infty} \|e^{ct^{3/2}/h} \psi_h^{[1]}\|^2_{L^2}\\
			& \leq Ch^{4/3}(\sup_{y \in \R_+} ye^{-cy^{3/2}})^2 \|\psi_h^{[1]}\|^2_{L^2},
		\end{align*}
		using again the Agmon estimate of Lemma \ref{lem:Agmon_airy}. This shows that 
		$$\lambda(h) \leq \lambda^{[1]}(h) + C h^{4/3}.$$
		In particular, $\lambda(h) = O(h^{2/3})$, which allows us to apply the Agmon estimate of Lemma \ref{lem:Agmon_airy} to $\psi_h$. We can therefore run the previous argument symmetrically and deduce 
		$$\lambda^{[1]}(h) \leq \lambda(h) + Ch^{4/3}.$$
		This completes the proof. 		
%
	\end{proof}
	
 	Although this is not directly useful to prove Theorem \ref{thm:main_part1}, let us mention that Proposition~\ref{prop:lambda1_airy} allows to see that $s \mapsto (1-\varepsilon) \varphi_0(s)$ is a subsolution for all $\varepsilon > 0$ as we show now (we shall require the finer subsolution constructed in \S\ref{sec:subsolution}). 
	\begin{corollary}[A simple subsolution]
		\label{cor:subsolution_simple}
		There exists $R > 0$ such that if $\partial \Omega$ is $R$-flat, then for every $\varepsilon > 0$ and $\rho > 0$, there exists $h_0 > 0$ and $\beta > 0$ such that $\Phi_\varepsilon := (1 - \varepsilon) \varphi_0$ is a subsolution in the sense of Definition \ref{def:subsolution} with constants $(\rho,\beta,h_0)$. 
	\end{corollary}
	\begin{proof}
		One has
		$\mathscr{A}^{\Phi_\varepsilon} = (hD_t)^2 + t\alpha(s) + V(s) - \frac{(1-\varepsilon)^2V(s)}{m(s,t)^2}$. For a fixed $s \in \R$, we then apply Proposition \ref{prop:lambda1_airy} with $a(t) = t\alpha(s) + V(s) - \frac{(1-\varepsilon)^2V(s)}{m(s,t)^2}$; it is easy to check that choosing $R$ large enough ensures that the constants $c_-,c_+$ can be chosen independently of $s$ (using the fact that $1 - \frac{1}{R} \leq \alpha \leq 1$ and $|\kappa|\leq \frac{1}{R}$). Thus, 
		$$\lambda_1(\mathscr{A}^{\Phi_\varepsilon}) - |z_1|h^{2/3} \geq \eta V(s) + |z_1|h^{2/3} \overbrace{\left[(\alpha(s) - 2 \kappa(s)(1 -\varepsilon)^2 V(s)) - 1\right]}^{=: g}- h$$
		for $h$ small enough, where $\eta := 1 - (1 - \varepsilon)^2 > 0$. Using the fact that $V$ is quadratic at the origin and $\liminf_{\pm \infty} V > 0$, one has
		$$\frac{\eta}{2} V - (1 + \rho) h \mathds{1}_{\{|s|\geq \beta \sqrt{h}\}} \geq 0$$
		for $\beta$ large enough. Moreover, 
		$$\frac{\eta}{2}V + |z_1|h^{2/3}g \geq 0$$
		on $\R$ for $h$ small enough by Lemma \ref{lem:Vmin} below applied with $f = \frac{\eta}{2} V$. Thus, 
		$\lambda_1(\mathscr{A}^{\Phi_\varepsilon}) - |z_1|h^{2/3} \geq (1 + \rho) h\mathds{1}_{\{|s|\geq \beta \sqrt{h}\}} - h$ for $h$ small enough, as required. 
	\end{proof}
	The proof of Corollary \ref{cor:subsolution_simple} used the following elementary lemma.
	\begin{lemma}
		\label{lem:Vmin}
		Let $f: \R\to \R$, $g : \R \to \R$ be of class $C^2$ and such that 
		\begin{enumerate}
			\item $\liminf_{|x| \to \infty} f(x) > 0$
			\item $f$ admits a unique global minimum at $x_0$, and it is non-degenerate, \emph{\emph{i.e.}}, $f'(x_0) = 0$ and $f''(x_0) > 0$. 
			\item $g'(x_0) = 0$.
		\end{enumerate}
		Then, there exists $\varepsilon_0 > 0$ such that for all $(x,\varepsilon) \in \R \times (0,\varepsilon)$  
		$$f(x) + \varepsilon g(x) \geq f(x_0) + \varepsilon g(x_0)$$
		with equality if and only if $x = x_0$. 
	\end{lemma}

	\section{Construction of subsolutions}
	
	\label{sec:subsolution}
	
	As explained at the beginning of \S\ref{sec:tangential_ellip}, we now construct a family of subsolutions $(\phi_h)_{h> 0}$ of the eikonal equation \eqref{eq:eikonal} in the sense of Definition \ref{def:subsolution}, that is as close as possible to $\phiwkb$ (recall that $\phiwkb$ is not a subsolution, as pointed out in Remark \ref{rem:phiwkb_not_subsolution}). The main result is the following.

	\begin{proposition}[The subsolutions $\phi_h$]
	\label{prop:subsolution}
	Let $I \subset \R$ be a closed interval and let $A > 0$ be such that $[-2A,2A] \Subset I$. There exists $R > 0$ such that, for any admissible domain $\Omega$ and any $\rho > 0$, there exist $c,C,h_0,\beta,\nu > 0$ and a family $(\phi_h)_{h \in (0,h_0)}$, with $\phi_h \in C^\infty_{\rm bounded}(\R)$ for all $h\in (0,h_0)$, such that
	\begin{enumerate}[(i)]
	\item For all $(s,h) \in I \times (0,h_0)$, 
	$$e^{\phi_h(s)/h} \leq Ce^{\phiwkb(s)/h} $$ 
	\item for all $(s,h) \in [-A,A] \times (0,h_0)$, 
	$$e^{\phiwkb(s)/h} \leq Ch^{-\nu} e^{\phi_h(s)/h}$$
	\item for all $(s,h) \in I \setminus [-2A,2A]$, 
	$$\phi_h(s) \leq\phiwkb(s) - c$$
	\item if $\partial \Omega$ is $R$-flat, then $\phi_h$ is a subsolution of \eqref{eq:eikonal} with constants $(\rho,\beta,h_0)$ in the sense of Definition \ref{def:subsolution}. 
	\item For all $h \in (0,h_0)$, $$\|e^{\phi_h/h} \mathds{1}_{\{|s|\leq \beta \sqrt{h}\}}\|_{L^\infty(\R)} \leq C.$$
	\end{enumerate}
	\end{proposition}

	The construction of such a subsolution is a classical step in WKB approximations, see \emph{e.g.} Appendix A of Chapter 6 in \cite{dimassi1999spectral}. However, here we must refine the usual arguments since the eikonal equation has a more complicated form, and the WKB phase now depends on $h$.
	
	We first outline the principle of our construction. Recall that the requirement of Definition \ref{def:subsolution} for $\phi_h$ is that 
	$$\lambda(\mathscr{A}^{\phi_h}(s;h)) \geq |z_1|h^{2/3} + (1 + \rho) h \mathds{1}_{\{|s|\geq \beta \sqrt{h}\}} - h$$
	Moreover, Proposition \ref{prop:lambda1_airy} tells us that, under suitable conditions (that will be satisfied for our choice of $\phi_h$),
	$$\lambda_1(\mathscr{A}^{\phi_h}(s;h)) = V(s) - \phi_h'(s)^2 + |z_1|h^{2/3} (\alpha - 2\kappa \phi_h'^2)^{2/3}(s) + O(h^{4/3}).$$
	Our approach is then to define $\phi_h$ (via fixed points) so that 
	$$V(s) - \phi_h'^2 + |z_1|h^{2/3} (\alpha - 2\kappa \phi_h'^2)^{2/3}(s) = |z_1|h^{2/3} + (1 + \rho) h \mathds{1}_{\{|s|\geq \beta \sqrt{h}\}}$$
	holds exactly (more precisely, we replace $\mathds{1}_{\{|s|\geq \beta \sqrt{h}\}}$ by a smooth cutoff function). This way, property (iv) of Proposition \ref{prop:subsolution} will be automatically satisfied, and the remaining properties will be deduced from the fact that $\phiwkb{ }'^2$ almost solves the same equation as $\phi_h'^2$ above, but without the term $\rho h \mathds{1}_{\{|s|\geq \beta\sqrt{h}\}}$. 
	
	We introduce the space
	$$E_0 := \big\{f \in C^0(\R) \,\mid\, f(0) = 0\,,\,\, |f|\leq 2\big\},$$
	which is a Banach space for the uniform norm $\|\cdot\|_\infty$. Define 
	$$T_h : E_0 \to E_0 \,, \quad (T_hy)(s) := V(s) + |z_1|h^{2/3}\left((\alpha - 2 \kappa y)^{2/3}(s) - 1 \right) - (1 + \rho) h \psi_h(s)$$
	where $\psi_h := 1 - \chi(\tfrac{s}{\beta \sqrt{h}})$, with $\chi \in C^\infty_c(\R)$, $0 \leq \chi\leq 1$, $\supp \chi \subset [-1,1]$ and $\chi \equiv 1$ on $[-\tfrac12,\tfrac12]$  (thus, $\mathds{1}_{\{|s|\geq \beta \sqrt{h}\}} \leq \psi_h \leq \mathds{1}_{\{|s|\geq \frac12\beta \sqrt{h}\}}$). If $\partial \Omega$ is $R$-flat for a sufficiently large $R$, then $T_h$ is well-defined for $h$ small enough, thanks to the inequalities $1 - \frac1R \leq \alpha \leq 1$  and $|\kappa| \leq \frac{1}{R}$ and the fact that $\alpha(0) =  1$ and $\psi_h(0) = 0$.
	
	\begin{lemma}[Contraction property of $T_h$]
	\label{lem:contraction}
	For $R$ large enough, there exists $C > 0$ such that for any admissible domain $\Omega$ with an $R$-flat boundary and any $h$ small enough, 
	$$|T_h y_1(s) - T_h y_2(s)|\leq Ch^{2/3} |y_1(s) - y_2(s)| \qquad \forall (s,y_1,y_2) \in \R \times E_0^2.$$
	\end{lemma}
	\begin{proof}
	Under the assumptions of the lemma, $\frac12 \leq\alpha - 2 \kappa y\leq \frac32$ for all $y \in E_0$, and the result follows from the fact that $x \mapsto x^{2/3}$ is Lispchitzian on $[\frac12,\frac32]$. 
	\end{proof}
	
	In particular, $T_h$ is strictly contracting on $E_0$ for $h$ small enough, hence there exists a unique $y_h \in E_0$ satisfying $T_h y_h = y_h$. 
	
	\begin{lemma}[Properties of $y_h$]
	\label{lem:yhCinf}
		The function $y_h$ is infinitely differentiable, satisfies $y_h(0) = y_h'(0) = 0$ and 
		\begin{equation}
		\label{eq:yh''(0)}
		y_h''(0) = \kappa(0) - 2|z_1|h^{2/3} \kappa(0)^2 + O(h^{4/3}).
		\end{equation}
		Moreover, $y_h(s) > 0$ for all $s \neq 0$. 
	\end{lemma}
	\begin{proof}
	Fix $h > 0$ small enough and consider $F_h : \R \times [-2,2] \to \R$ defined by 
	$$F_h(s,y) := V(s) - y + |z_1|h^{2/3}\big[ (\alpha(s) - 2\kappa (s)y)^{2/3}- 1\big] - (1 + \rho) h \psi_h.$$ 
	Then by definition of $y_h$, $F_h(s,y_h(s)) = 0$ for all $s \in \R$. Moreover, $F_h$ is infinitely differentiable on $\R \times [-2,2]$ and for every $s \in \R$, 
	$$\left|\frac{\partial F_h}{\partial y}(s,y_h(s))\right| \geq 1 - Ch^{2/3} \geq \frac12$$
	for $h$ small enough. Thus, $y_h$ is infinitely differentiable by the implicit function theorem. We have $y_h(0) = 0$ by definition. Moreover, 
	\begin{align*}
	y_h'(0) &= (Ty_h)'(0)\\
	& = V'(0) + \frac23 |z_1|h^{2/3} (\alpha - 2\kappa y)^{-1/3}(0)(\alpha'(0) - 2\kappa'(0) y_h(0) - 2\kappa(0) y_h'(0)) - (1 + \rho) h \psi_h'(0)\\
	& = -\frac{4}{3}|z_1|h^{2/3} \kappa(0) y_h'(0)
	\end{align*}
	which implies that $y_h'(0) = 0$. Finally, using the expansion $y_h(s) = \frac{y_h''(0)}{2}s^2 + O(s^{3})$ on both sides of the equality $y_h = T_h y_h$ leads to 
	$$y_h''(0) = \kappa(0)\frac{1 - \frac{2}{3}|z_1|h^{2/3} \kappa(0)}{1 + \frac{4}{3}|z_1|h^{2/3}\kappa(0)}$$
	which implies \eqref{eq:yh''(0)}. 
%
	By what precedes, we see that for $h_0$ and $s_0$ small enough, $y_h(s) \geq c s^2$ for all $h \in (0,h_0)$ and $|s|\leq s_0$. But for $|s|\geq s_0$, 
	$$y_h(s) = Ty_h(s) \geq \inf_{|s|\geq s_0} V(s) - Ch^{2/3} \geq \frac{1}{2} \inf_{|s|\geq s_0} V(s) > 0$$
	due to the fact that $\liminf_{|s|\to \infty}V(s) > 0$. 
	\end{proof}
	
	Thanks to Lemma \ref{lem:yhCinf}, we can define
	$$\phi_h(s) := \left|\int_{0}^s \sqrt{y_h(u)}\,du\right|,$$
	and this function is infinitely differentiable and satisfies $\phi_h'^2 = y_h$.
	Since a subsolution also needs to be bounded on $\R$, we define the smoothly truncated version
	$$\phi_{h,A}(s) := \left|\int_{0}^s \chi(\tfrac{s}{2A}) \sqrt{y_h(u)}\,du\right|,$$	
	where, as before, $\chi \in C^\infty_c(\R)$, $0 \leq \chi \leq 1$, $\chi \equiv 1$ on $[-\frac12,\frac12]$ and $\chi \equiv 1$ on $[-1,1]$. Thus, $\phi_{h,A} = \phi_h$ on $[-A,A]$ and $\phi_{h,A}$ is constant for $s \notin [-2A,2A]$. 
	
	\begin{lemma}
		\label{lem:phih_A_subsolution}
		There exists $R > 0$ such that for any admissible domain $\Omega$ with an $R$-flat boundary, there exists $h_0 > 0$ such that $(\phi_{h,A})_{h \in (0,h_0)}$ is a subsolution with constants $(\rho,\beta,h_0)$ in the sense of Definition \ref{def:subsolution}. 
	\end{lemma}
	\begin{proof}
		By definition, $\mathscr{A}^{\phi_{h,A}}(s;h) = (hD_t)^2 + a(t)$ where 
		$$a(t) := t \alpha(s) + V(s) - \frac{\phi_{h,A}'^2}{m(s,t)^2}.$$
		In order to apply Proposition \ref{prop:lambda1_airy}, let us check that there exists $0 < c_- < c_+$ such that $c_- \leq a'(t) \leq c_+$ and $|a''(t)|\leq c_+$ for all $h$ small enough and $s \in \R$.  We compute 
		$$a'(t) = \alpha(s) - \frac{2\phi_{h,A}'(s)^2}{m(s,t)^3} \partial_t m(s,t) = \alpha(s) + \frac{2\phi_{h,A}'(s)^2 \kappa(s)}{m(s,t)^3}.$$
		If $\partial \Omega$ is $R$-flat, we have $1 - \frac{1}{R} \leq \alpha \leq 1$, $|\kappa|\leq \frac{1}{R}$ and $\frac{1}{2} \leq m(s,t)\leq 1 + \frac{1}{R}$. Moreover, $\phi_{h,A}'(s)^2 = \chi(\tfrac{s}{2A})^2 \phi_h'(s)^2 \leq \phi_h'(s)^2 \leq 2$ (since $\phi_h'^2 = y_h \in E_0$). Hence, we can choose $R$ large enough to ensure that
		$\frac{1}{2} \leq a'(t) \leq 2$, and the same arguments give $|a''(t)| \leq 2$ for $R$ large enough. 
		
		We deduce from Proposition \ref{prop:lambda1_airy} that 
		$$\lambda_1(\mathscr{A}^{\phi_{h,A}}) \geq a(0) + h^{2/3}|z_1| a'(0)^{2/3} - h = V(s) - \phi_{h,A}'^2 + |z_1|h^{2/3}(\alpha - 2\kappa \phi_{h,A}'^2)^{2/3}(s) - h$$
		for $h$ small enough. Recalling that $T_h\phi_h'^2 = \phi_h'^2$ and using the contraction property of $T_h$, 
		\begin{align*}
			 \lambda_1(\mathscr{A}^{\phi_{h,A}}) - |z_1|h^{2/3} - \rho h \psi_h + h
			 &\geq T_h \phi_{h,A}'^2- \phi_{h,A}'^2\\
			 & =  (T_h \phi_{h,A}'^2 - T_h \phi_{h}'^2) + (\phi_{h}'^2 - \phi_{h,A}'^2) \\
			 & \geq (\phi_h'^2 - \phi_{h,A}'^2) ( 1 - Ch^{2/3}) \\
			 & = (1 - \chi^2) \phi_h'^2 (1 - Ch^{2/3}) \geq 0
		\end{align*}	
		for $h$ small enough, completing the proof. 
	\end{proof}
	
	We now compare $\phi_h$ and $\phiwkb$ (to alleviate notation, we drop the `wkb' superscript in the remainder of this section). 
	\begin{lemma}
	\label{lem:estim_phiwkb_fixedpoint}
	There exists $C > 0$ such that 
	$$- Ch^{4/3}s^2 \leq  \varphi_h'(s)^2 - (T_h\varphi_h'^2)(s) \leq C h^{4/3}s^2 + (1 + \rho) h \psi_h$$
	for all $s\in \R$ and $h$ small enough. 
	\end{lemma}
	\begin{proof}
	 	One has 
	 	\begin{align*}
	 		\varphi_h'^2 &= (\varphi_0' + h^{2/3}\varphi_1')^2\\
	 		& = V + |z_1|h^{2/3}((\alpha - 2\kappa V)^{2/3} - 1) + h^{4/3} \varphi_1'^2\\
	 		& = T_h V + (1 + \rho) h \psi_h + h^{4/3}\varphi_1'^2,
	 	\end{align*}
	 	thus, 
	 	\begin{align*}
	 	T_h\varphi_h'^2 - \varphi_h'^2
	 	& = (T_h\varphi_h'^2 - T_hV) + T_hV - \varphi_h'^2 = (T_h\varphi_h'^2 - T_hV) -(1 + \rho) h \psi_h - h^{4/3} \varphi_1'^2.
	 	\end{align*}
	 	The conclusion follows using that $(1+ \rho) h \psi_h \geq 0$ and $0 \leq h^{4/3} \varphi_1'^2 \leq Ch^{4/3}s^2$, and
	 	$$|T_h \varphi_h'^2 - T_h V| \leq Ch^{2/3}(\varphi_h'^2- V) = Ch^{2/3}(2h^{2/3}\varphi_0'(s)\varphi_1'(s) + h^{4/3}\varphi_1'^2) \leq Ch^{4/3}s^2$$ 
	 	(since both $\varphi_0$ and $\varphi_1$ vanish quadratically at $s = 0$ by \eqref{eq:asymptotics_phi0phi1}). 
	\end{proof}
	\begin{lemma}
		\label{lem:estim_log_subsol}
	For any closed interval $I \subset \R$, there exists $C_I > 0$ such that 
	$$-C_I h^{\frac43}s^2 \leq \varphi_h(s)-\phi_h(s) \leq C_I h \log h.$$
	for all $s \in I$ and $h$ small enough. 
	\end{lemma}
	\begin{proof}
	The key idea is to write
	\begin{align*}
		\varphi_h(s) - \phi_h(s) &= \int_{0}^s \frac{\varphi_h'^2(u) - \phi_h'^2(u)}{\varphi_h'(u) + \phi_h'(u)}\,du.
	\end{align*}
	We estimate $X := \varphi_h'^2(u) - \phi_h'^2(u)$ as follows: since $\phi_h'^2 = T_h \phi_h'^2$,
	$$X = \varphi_h'^2 - T_h \varphi_h'^2 + T_h\varphi_h'^2 - T_h \phi_h'^2 =: X_1 + X_2.$$
	By the contraction property of $T_h$, we have $|X_2|\leq Ch^{2/3}|X| \leq C h^{2/3} (|X_1| + |X_2|)$, which implies $|X_2|\leq Ch^{2/3}|X_1|$, hence 
	$$X_1 - Ch^{2/3}|X_1| \leq X \leq |X_1|(1 + Ch^{2/3})$$
	Using Lemma \ref{lem:estim_phiwkb_fixedpoint}, we have $|X_1| \leq (1 +\rho)h \psi_h + Ch^{4/3} s^2$ and $X_1 \geq -C h^{4/3} s^2$, thus
	$$ -Ch^{4/3} s^2 - C(1 + \rho) h^{\frac53}\psi_h \leq X \leq Ch^{4/3} s^2 + C(1+\rho) h \psi_h.$$
	There exist $c_1, c_2 > 0$ such that $c_1 s \leq \phi_h'(s) + \varphi_h'(s) \leq c_2s$ for all $h$ small enough and for all $s \in I$, as can be shown using the definition of $\varphi_h$ and the properties of $y_h = \phi_h'^2$ from Lemma \ref{lem:yhCinf}. Thus, for $s \in I$ and $s \geq 0$, 
	$$-c \int_{0}^s \frac{h^{4/3} u^2 + (1+\rho) h^{5/3} \psi_h(u)}{u}\,du \leq \varphi_h(s) - \phi_h(s) \leq \int_{0}^s \frac{h^{4/3}s^2 + (1+\rho )h \psi_h(u)}{u}\,du.$$ 
	We deduce the claimed estimate by recalling that $\mathds{1}_{\{|s|\geq \frac{\beta \sqrt{h}}{2}\}} \leq \psi_h \leq \mathds{1}_{\{|s|\leq \beta \sqrt{h}\}}$. The estimate for $s \leq 0$ is obtained similarly.
	\end{proof}
	
	\begin{proof}[Proof of Proposition \ref{prop:subsolution}]
		We show that $\phi_{h,A}$ has the required properties. The properties (i) and (ii) follow immediately from Lemma \ref{lem:estim_log_subsol} and the fact that $\phi_{h,A} \leq \phi_h$ and $\phi_{h,A} = \phi_h$ on $[-A,A]$. The property (iv) is Lemma \ref{lem:phih_A_subsolution}, and the property (v) follows from (i) and the fact that $\varphi_0$ and $\varphi_1$ vanish quadratically at $s = 0$. Finally, let $s \in I \setminus [-2A,2A]$, say, $s \geq 2A$. Then $\phi_{h,A}(s) = \phi_{h,A}(2A-\delta)$ for some $\delta > 0$ small enough (since $\supp \chi \subset (-1,1)$). Thus, using that $\phi_{h,A} \leq \phi_h$ and $|\phi_h - \varphi_h|\leq C h \log h$ by Lemma \ref{lem:estim_log_subsol}, 
		\begin{align*}
			\varphi_h(s) - \phi_{h,A}(s) 
			&\geq \varphi_h(s) - \varphi_h(2A - \delta) + \varphi_h(2A - \delta) - \phi_{h,A}(2A - \delta)\\
			& \geq \varphi_0(s) - \varphi_0(2A - \delta) - Ch^{2/3} + \varphi_h(2A - \delta) - \phi_{h}(2A - \delta)\\
			& \geq \varphi_0(2A) - \varphi_0(2A - \delta) - Ch^{2/3} - C h \log h\\
			& \geq \frac{1}{2}(\varphi_0(2A) - \varphi_0(2A - \delta)) > 0
		\end{align*}
		for $h$ small enough, since $\varphi_0$ is strictly increasing on $(0,\infty)$. This proves (iii) when $s \geq 2A$. The case $s \leq -2A$ is handled similarly.  	
	\end{proof}

	\section{Proofs of Theorem \ref{thm:main_part1} and Corollary \ref{cor:main}}
	
	\label{sec:proofs}
	
	First we show how to obtain Corollary \ref{cor:main} from Theorem \ref{thm:main_part1}. Let $\Psi_h$ be the groundstate of $\mathscr{L}(h)$ (for $h$ small enough), and let $K$ be a compact set containing $[-A,A] \times [0,\varepsilon] \subset K$ for some $\varepsilon > 0$. Let $\mathcal{K} := X(K)$. Since the eigenvalue $\lambda(h)$ is simple for $h$ small enough, Theorem \ref{thm:main_part1} implies that there exists $\theta_h \in \mathbb{R} \setminus \{0\}$ such that 
	\begin{equation}
		\label{eq:error_WKB_cor}
		\|e^{\varphi^{\rm wkb}/h}(\theta_h\Psi_h - \Psi_h^{\rm wkb})\|_{L^\infty(\mathcal{K})} = O(h^M).
	\end{equation}
	In particular, using as in the proof of Corollary \ref{cor:approxL2} that for $h$ small enough, $\phiwkb \geq 0$ on $\mathcal{K}$, it follows that 
	$$\Big|\|\theta_h \Psi_h\|_{L^2(\mathcal{K})} - \|\Psi_h^{\rm wkb}\|_{L^2(\mathcal{K})}\Big| = \|\theta_h \Psi_h -\Psi_h^{\rm wkb}\|_{L^2(\mathcal{K})} = O(h^M).$$

	Thanks to the Agmon estimate with respect to $x_1$ (Proposition \ref{prop:Agmon_x1}), one can see that 
	$$\|\theta_h \Psi_h\|_{L^2(\mathcal{K})} \underset{h\to0}\sim \|\theta_h \Psi_h\|_{L^2(\Omega)} = |\theta_h|$$
	using that $x_1 \geq c > 0$ for $x \in \Omega \setminus \mathcal{K}$ (due to the properties on $\Omega$ from Definition \ref{def:admissible}). On the other hand, writing 
	$$\|\chi \Psi_h^{\rm wkb}\|_{L^2(\Omega_R)} \leq \|\Psi_h^{\rm wkb}\|_{L^2(\mathcal{K})} \leq \|\underline{\chi}\Psi_h^{\rm wkb}\|_{L^2(\Omega_R)}$$
	where $\chi,\underline{\chi} \in C^\infty_c(\R^2)$ are both equal to $1$ in a neighborhood of the origin, with $\supp \chi \cap \overline{\Omega_R} \subset \mathcal{K}$ and $\underline{\chi} \equiv 1$ on $\mathcal{K}$, combined with \eqref{eq:estim_norme_wkb} and the fact that $\mathcal{U}_X$ is unitary, we see that
	$\|\Psi_h^{\rm wkb}\|_{L^2(\mathcal{K})} \underset{h\to0}\sim C_{\rm Ai}h^{\frac76}$. Thus, $\theta_h \underset{h\to0}{\sim} \pm C_{\rm Ai} h^{\frac76}$.
	
	Finally, given $(s,t) \in [-A,A] \times \R_+$, $x_h := X(s,h^{2/3}t)$ is well-defined and belongs to $K$ for $h$ small enough, hence by eq.~\eqref{eq:error_WKB_cor}, 
	$$|\theta_h\Psi_h(x_h) - \Psi_h^{\rm wkb}(x_h)| \leq e^{-\phiwkb(s)/h}\|e^{\phiwkb/h} (\theta_h\Psi_h - \Psi_h^{\rm wkb})\|_{L^\infty(K)}  = O(h^M) e^{-\phiwkb(s)/h}.$$
	But by the definition of $\Psi_h^{\rm wkb}$,
	\begin{align*}
	\Psi_h^{\rm wkb}(x_h) &= \frac{1}{\sqrt{1 - h^{2/3}t\kappa(s)}}e^{-\phiwkb(s)/h}(a_0(s,t) + h^{1/3}a_1(s,t) + \ldots + h^{N/3}a_N(s,t))\\
	& = e^{-\phiwkb(s)/h}(a_0(s,t) + O(h^{1/3}))
	\end{align*} 
	Therefore, taking $M \geq 1$, we obtain
	$$\Psi_h(x_h) = \frac{1}{\theta_h}e^{-\phiwkb(s)/h}(a_0(s,t) + O(h^{1/3})) \underset{h \to 0}{\sim}  \frac{1}{\theta_h}e^{-\phiwkb(s)/h}a_0(s,t) $$
	since $a_0(s,t)$ does not vanish on $\R \times \R_+$ (indeed, $\textup{Ai}(\omega(s)^{1/3}t - |z_1|) \neq 0$ for all $t > 0$ since by definition, $|z_1|$ is the smallest zero of $x \mapsto \textup{Ai}(-x)$ on $\R$). Finally, we have $\theta_h \sim C_{\rm Ai}h^{\frac 76}$ since $\Psi_h \geq 0$.

	We now turn to the proof of Theorem \ref{thm:main_part1}. We prove a WKB approximation for the flat operator $L(h)$, and then use Proposition \ref{prop:reduction_tube} (iii) to obtain the result for $\mathscr{L}(h)$. 
	
	\begin{proposition}[WKB approximation for $L(h)$]
		\label{prop:WKBapproximation}
		Let $K \subset \R \times [0,\frac{R}{2})$ be a compact set. There exists $R > 0$ such that if $\partial\Omega$ is $R$-flat, then for every $M \in \mathbb{N}$, there exists a WKB Ansatz $(\psi_h^{\rm wkb},\lambda_h^{\rm wkb})$ of order $J$ large enough such that 
		\begin{equation}
		\label{eq:estim_WKBapprox}
		\|e^{\phiwkb/h}(\psi_h^{\rm wkb}-\psi_h)\|_{W^{M,\infty}(K)} = O(h^M)
		\end{equation}
		where for every $h$, $\psi_h$ is an eigenfunction of $L(h)$ associated to $\lambda(h)$. 
	\end{proposition}

	\begin{proof}[Proof of Theorem \ref{thm:main_part1} using Proposition \ref{prop:WKBapproximation}]
		We choose $R > 0$ large enough so that we can apply Proposition \ref{prop:reduction_tube}(iii) with $B = A+2$. With this choice, let $M \in \mathbb{N}$, let $K \subset [-A,A] \times [0,\tfrac{R}{2})$ be a compact set. Then, taking a larger value of $R$ if necessary, we can take $(\psi_h^{\rm wkb})_{h > 0}$ and $(\psi_h)_{h > 0}$ as in Proposition \ref{prop:WKBapproximation}, \emph{i.e.}, such that 
		$$\|e^{\phiwkb/h} (\psi_h^{\rm wkb} - \psi_h)\|_{W^{M,\infty}(K)} = O(h^M).$$
		By Proposition \ref{prop:reduction_tube}, for every $h > 0$, there exists $\Psi_h$ an eigenfunction of $\mathscr{L}(h)$ associated to the first eigenvalue of $\mathscr{L}(h)$ such that for $h$ small enough, 
		$$\|\mathcal{U}_X\Psi_h - \psi_h\|_{W^{M,\infty}(K)} \leq e^{-B/h}.$$
		
		Let $\mathcal{K} := X(K)$ and let $\Psi_h^{\rm wkb} := \mathcal{U}_X^{-1} \psi_h^{\rm wkb}$, where $\mathcal{U}_X$ is the unitary transformation defined in \eqref{eq:def_Uphi} (thus, $\Psi_h^{\rm wkb}$ is indeed of the form \eqref{eq:Ansatz_N}). Since $X$ is a smooth diffeomorphism, the map $\mathcal{U}_X$ induces an isomorphism from $W^{M,\infty}(\mathcal{K})$ to $W^{M,\infty}(K)$. Hence, 
		$$\|e^{\phiwkb/h} (\Psi_h - \Psi_h^{\rm wkb})\|_{W^{M,\infty}(\mathcal{K})} \leq C \|e^{\phiwkb/h} (\mathcal{U}_X \Psi_h - \psi_h^{\rm wkb})\|_{W^{M,\infty}(K)}.$$
		We deduce that
		\begin{align*}
			\|e^{\phiwkb/h} (\Psi_h - \Psi_h^{\rm wkb})\|_{W^{M,\infty}(\mathcal{K})} &\leq C \Big(\|e^{\phiwkb/h}\|_{W^{M,\infty}(K)} \|(\mathcal{U}_X \Psi_h - \psi_h)\|_{W^{M,\infty}(K)} \\
			& \qquad \qquad + \|e^{\phiwkb/h} (\psi_h - \psi^{\rm wkb}_h)\|_{W^{M,\infty}(K)}\Big)\\
			& \leq C e^{-B/h} \|e^{\phiwkb/h}\|_{W^{M,\infty}(K)} + O(h^M). 
		\end{align*}
		Finally, for all $s \in [-A,A]$ and $h$ small enough, 
		$$\phiwkb(s) \leq |\varphi_0(s)| + h^{2/3}|\varphi_1(s)| \leq \max_{s \in [-A,A]} |\varphi_0(s)| + 1 = \int_{0}^A \sqrt{V(s)}\,ds + 1 \leq A + 1$$
		using that $0 \leq V(s) \leq 1$, since $\Omega$ is admissible. It follows that 
		$$e^{-B/h}\|e^{\varphi^{\rm wkb}_h/h}\|_{W^{M,\infty}} = O(h^{-M} e^{(A+1)/h})e^{-B/h} = O(h^{-M} e^{-1/h}) = O(h^M).$$ 
		Thus, $\|e^{\phiwkb/h} (\Psi_h - \Psi_h^{\rm wkb})\|_{W^{M,\infty}(\mathcal{K})} = O(h^M)$, concluding the proof. 
	\end{proof}

	\begin{proof}[Proof of Proposition \ref{prop:WKBapproximation}]
	Let $J > 0$ and let $(\psi^{\rm wkb}_h,\lambda^{\rm wkb}(h))$ be as in Proposition \ref{prop:WKBconstruction} and let $a_h$ be the associated WKB amplitude. Let $A > 0$ and $A' \in (0,\tfrac{R}{2})$ be such that $K \subset [-A,A] \times [0,A']$, and let $\chi \in C^\infty_c(\mathbb{R}^2)$ be such that $\chi \equiv 1$ on $[-2A,2A]\times [-A',A']$. We put $$\psi_h := \Pi_1(h) (\chi \psi^{\rm wkb}),$$	
	where $\Pi_1(h)$ is the spectral projection of $L(h)$ associated to $\lambda_1(L(h))$, and introduce
	$$u := \chi \psi_h^{\rm wkb} - \psi_h \in \mathrm{D}_L(R).$$
	We then have $\|u\|_{L^2} = O(h^{J})$ by Corollary \ref{cor:approxL2}. Moreover, since $\|\chi \psi^{\rm wkb}\|_{L^2} \sim Ch^{7/12}$ for some $C > 0$, one must have $\|\psi_h\| \geq Ch^{7/12} - O(h^J)$, hence, taking $J$ large enough guarantees that $\psi_h \neq 0$ for $h$ small enough. Thus $\psi_h$ is indeed an eigenfunction of $L(h)$ associated to $\lambda_1(L(h))$. The fact that $u$ belongs to  $\mathrm{D}_L(R)$ follows from the fact that $\chi$ vanishes in a neighborhood of $\R \times \{R/2\}$, and $\psi_h^{\rm wkb}$ is smooth and vanishes on $\R \times \{0\}$ (due to the properties of $a_0,\ldots,a_N$). 
	
	Let $\phi_h$ be a subsolution as in Proposition \ref{prop:subsolution} with the above choice for $A$, with $I$ such that $\chi(s,t) = 0$ for $s \notin I$,  and $\rho > 0$ large enough so that $\lambda(h),\lambda^{\rm wkb}(h) \in D(|z_1|h^{2/3},\rho'h)$ where $\rho' = \rho/2$ (this is possible by Proposition \ref{cor:approxL2}). Then by Proposition \ref{prop:tangential_ellipticity}, 
		\begin{align*}
		\|e^{\phi_h/h} u\|_{H_h^{M+2}} &\leq C h^{-1} \|e^{\phi_h/h}(L(h) - \lambda_1(L(h))) u\|_{H^M_h} + C \|\mathds{1}_{\{|s|\leq \beta \sqrt{h}\}}e^{\phi_h/h}u\|_{L^2}\\
		& = Ch^{-1}\|e^{\phi_h/h} (L(h) - \lambda_1(L(h))) (\chi \psi^{\rm wkb}_h)\|_{H^M_h} + C \|\mathds{1}_{\{|s|\leq \beta \sqrt{h}\}} e^{\phi_h/h}u\|_{L^2}
		\end{align*}
		since $(L(h) - \lambda_1(L(h))) \psi_h = 0$ (here and in what follows, all norms are over $\R \times (0,\tfrac{R}{2})$ if not specified, and $C$ denotes any constant that does not depend on $h$ provided it is small enough). By the property (v) in Proposition \ref{prop:subsolution}, we have 
		$$\|\mathds{1}_{\{|s|\leq \beta \sqrt{h}\}}e^{\phi_h/h}u\|_{L^2} \leq C \|u\|_{L^2} = O(h^{J}).$$
		We claim that 
		\begin{equation}
			\label{eq:claim1}
			\Big\|e^{\phi_h/h} \big(L(h) - \lambda_1(L(h))\big) (\chi \psi^{\rm wkb}_h)\Big\|_{H^M_h} = O(h^{J}).
		\end{equation}
		We start by showing how the estimate \eqref{eq:estim_WKBapprox} follows from this claim. By \eqref{eq:claim1} and what precedes, we have 
		$$\|e^{\phi_h/h} u\|_{H^{M+2}_h} = O(h^{J-1}).$$
		By the Sobolev embedding theorem (see, \emph{e.g.},  \cite[Theorem 3.26]{mclean2000strongly}), there exists $r \in \N$ such that the inclusion $H^{r} \subset L^\infty$ is continuous, hence
		$$\max_{\alpha_1 + \alpha_2 \leq M}\|\partial_s^{\alpha_1}\partial_t^{\alpha_2} e^{\phi_h/h}(\chi \psi^{\rm wkb}_h - \psi_h)\|_{L^\infty} \leq  O(h^{J-1-M-r})$$
		(using that $\|u\|_{H^{M+r}} \leq h^{-M-r} \|u\|_{H_h^{M+r}}$).
		Since $\chi \equiv 1$ on $K$, it follows that 
		$$\max_{\alpha_1 + \alpha_2 \leq M}\|\partial_s^{\alpha_1}\partial_t^{\alpha_2} e^{\phi_h/h}(\psi_h^{\rm wkb} - \psi_h)\|_{L^\infty(K)} = O(h^{J-1-M-r}).$$
		Finally, we use the property (ii) of Proposition \ref{prop:subsolution} to replace $\phi_h$ by $\varphi_h$. More precisely, using the properties of the exponential, the fact that $\phi_h$ and $\phiwkb$ only depend on $s$, and that all derivatives of $\phiwkb$ and $\phi_h$ order $\geq 1$ are bounded, 
		\begin{align*}
		\partial_s^{\alpha_1}\partial_t^{\alpha_2} e^{\phiwkb/h}&= \partial_s^{\alpha_1} \partial_t^{\alpha_2} e^{(\phiwkb-\phi_h)/h} e^{\phi_h/h}\\
		& = e^{(\phiwkb-\phi_h)/h} \partial_s^{\alpha_1} \partial_t^{\alpha_2} e^{\phi_h/h} + [e^{(\varphi_h^{\rm wkb}-\phi_h)/h},\partial_s^{\alpha_1}\partial_{t}^{\alpha_2}] e^{\phi_h/h}\\
		& = e^{(\phiwkb - \phi_h)/h} \left( \partial_s^{\alpha_1} \partial_t^{\alpha_2}+ h^{-\alpha_1} P(s,hD_s)\partial_t^{\alpha_2}\right) e^{\phi_h/h}
		\end{align*}
		where $P$ is a differential operator of order at most $\alpha_1$ with smooth and bounded coefficients. Therefore, 
		$$\max_{|\alpha|\leq M}\|\partial_s^{\alpha_1}\partial_t^{\alpha_2} e^{\phiwkb/h}(\psi_h^{\rm wkb}-\psi_h)\|_{L^\infty(K)} = O(h^{J - 1 - M - \nu - r}),$$
		and the conclusion follows by taking $J =2M + 1 + \nu + r$.

		\subsection*{Proof of Claim \eqref{eq:claim1}}
		
		We will use the following elementary lemma:
			\begin{lemma}
			\label{lem:sobolev_ah}
			Let $a \in C^\infty(\R,\mathscr{S}(\R))$ and let $a_h(s,t) := a(s,h^{-2/3}t)$. Let $\chi \in C^\infty_c(\R^2)$. Then for all $M \in \mathbb{N}$,  
			$$\|\chi a_h\|_{H^M_h} = O(h^{2/3}) \quad \textup{as } h \to 0.$$ 
			Moreover, if there exists $c > 0$ such that $\chi(s,t) = 0$ for all $|t| \geq c$, then for all $M,M' > 0$, 
			$$\|\chi a_h\|_{H^M_h} = O(h^{M'}) \quad \textup{as } h \to 0.$$
		\end{lemma}
		\begin{proof}
			The first result is straightforward for $M = 0$. For the second estimate with $M = 0$, we use that $t^{M'} a(s,t)$ is $L^2$ for any $M'$ and $t^{-M'} \chi(s,t)$ is bounded, since $\chi$ vanishes near $t = 0$). For $M \neq 0$, we write
			$$\|\chi a_h\|^2_{H^M_h} \leq C_M \sum_{|\alpha|+|\beta|} h^{2|\alpha|+2|\beta|\leq M} \|\partial^\alpha \chi \partial^\beta a_h\|^2_{L^2} \leq C_M \|\chi\|^2_{W^{m,\infty}} \sum_{\beta \leq M} h^{2|\beta|}h^{-4\beta_2/3}\|\widetilde{\chi}{a}_{h,\beta}\|_{L^2}^2$$ 
			where $\widetilde{\chi} \equiv 1$ on $\supp \chi$ and $a_{h,\beta} := \partial^\beta a(s,h^{-2/3}t)$, and we apply the result with $M = 0$ to $a_{h,\beta}$. 
		\end{proof}

		Using the short-hand  
		$L^\phi := e^{\phi/h} L e^{-\phi/h}$, letting $\lambda = \lambda_1(L(h))$, and omitting some dependence in $h$ to alleviate the notation, we write
		\begin{align*}
		e^{\phi/h}(L - \lambda) (\chi \psi^{\rm wkb}) &= e^{\frac{\phi - \varphi^{\rm wkb} }{h}} \big((\lambda^{\rm wkb} - \lambda) \chi a_h + (L^{\varphi^{\rm wkb}}- \lambda^{\rm wkb}) \chi a_h )\big)\\
		&= e^{\frac{\phi - \varphi^{\rm wkb} }{h}} \left((\lambda^{\rm wkb} - \lambda) \chi a_h +  [L^{\varphi^{\rm wkb}},\chi] a_h + \chi (L^{\varphi^{\rm wkb}}-\lambda^{\rm wkb})a_h\right)\\
		& =  e^{\frac{\phi - \varphi^{\rm wkb}}{h}} \left((\lambda^{\rm wkb} - \lambda) \chi a_h +  [L^{\varphi^{\rm wkb}},\chi] a_h + \chi e^{\varphi^{\rm wkb}/h}(L-\lambda^{\rm wkb})\psi^{\rm wkb}\right).
		\end{align*} 
		By Proposition \ref{prop:WKBconstruction} (applied with the compact set $\supp \chi$) and Corollary \ref{cor:approxL2}, and using Proposition \ref{prop:subsolution} (i), we deduce 
		\begin{align}
		\nonumber
		\|e^{\phi/h}(L - \lambda) (\chi \psi_h^{\rm wkb})\|_{H^{m}_h}& \leq C h^{J}\|\chi a_h\|_{H_h^{m}} + C h^{J} + \|e^{(\phi - \varphi^{\rm wkb})/h}[L^{\varphi^{\rm wkb}},\chi] a_h\|_{H_h^{m}}\\
		& \leq Ch^J + \|e^{(\phi - \varphi^{\rm wkb})/h}[L^{\varphi^{\rm wkb}},\chi] a_h\|_{H_h^{m}}
		\label{eq:claim1_step1}
		\end{align}
		In the last step, we used the fact that $\|\chi a_h\|_{H^m_h} \leq C$ by Lemma \ref{lem:sobolev_ah}, since $a_h$ is a finite linear combination of functions of the form $(s,t) \mapsto h^{n/3}a_n(s,h^{-2/3}t)$ with $a_n \in C^\infty(\R,\mathscr{S}(\R))$. 
		
		Next, we observe that $L^{\varphi^{\rm wkb}}$ takes the form
		$$L^{\varphi^{\rm wkb}} = \sum_{|\alpha|\leq 2}c_\alpha(s,t) h^{|\alpha|}\partial_t^{\alpha_1}\partial_s^{\alpha_2}$$
		for some smooth functions $c_\alpha$ that are bounded as well as all their derivatives on $\R \times (0,\tfrac{R}{2})$ (by the same calculation as in \eqref{eq:calculation_Lphi}). Using this, it is easy to check that $[L^{\varphi^{\rm wkb}},\chi] : H^{m+1}_h \to H^m_h$  is continuous for all $m \in \mathbb{N}$; furthermore, this commutator is supported on the set 
		$$\R^2 \setminus ([-2A,2A] \times [0,A']) \subset \{|s|\geq 2A\} \cup \{t \geq A'\}$$  (because $\chi \equiv 1$ on $[-2A,2A] \times [0,A]$). On $\{|s|\geq 2A\}$, $e^{(\phi - \varphi^{\rm wkb})/h}$ is exponentially small (thanks to Proposition \ref{prop:subsolution}(iv)), and on $\{|t|\geq A'\}$, $a_h$ is of size $O(h^\infty)$ (by Lemma \ref{lem:sobolev_ah}). More precisely, 
		\begin{align*}
		\|e^{(\phi - \varphi^{\rm wkb})/h}[L,\chi]a_h\|_{H^m_h} &\leq \|e^{(\phi - \varphi^{\rm wkb})/h}[L^{\varphi^{\rm wkb}},\chi]a_h\|_{H^m_h(\{|s|\geq 2A\})}\\
		& \qquad \qquad  + \|e^{(\phi - \varphi^{\rm wkb})/h}[L^{\varphi^{\rm wkb}},\chi]a_h\|_{H^m_h(\{t\geq A\})} \\
		& \leq \big\|e^{(\phi - \varphi^{\rm wkb})/h}\big\|_{W^{m,\infty}(\R \setminus [-2A,2A])}\cdot \|\chi_1 a_h\|_{H^{m+1}_h}\\
		& \qquad \qquad  + \big\|e^{(\phi - \varphi^{\rm wkb})/h}\big\|_{W^{m,\infty}(\R)} \cdot \|\chi_2 a_h\|_{H^{m+1}_h}
		\end{align*}
		where $\chi_1, \chi_2\equiv 1$ on the support of $\chi$ and $\chi_2$ can be chosen so that $\chi_2(s,t) = 0$ for all $|t|\leq A'/2$. We bound the first term using the fact that $\phi - \varphi^{\rm wkb} \leq 0$ on $\R$ and $\phi - \varphi^{\rm wkb} \leq -c$ on $\R \setminus [-2A,2A]$ by Proposition \ref{prop:subsolution}(i) and (iv), which also implies 
		$$\|e^{(\phi - \varphi^{\rm wkb})/h}\|_{W^{m,\infty}(\R)} \leq C \qquad \textup{and} \qquad  \|e^{(\phi - \varphi^{\rm wkb})/h}\|_{W^{m,\infty}(\R \setminus [-2A,2A])} \leq C e^{-c/h}$$
		due to the properties of the exponential and the boundedness of all derivatives of $\phi - \varphi^{\rm wkb}$ of order $\geq 1$. We bound $\|\chi_2 a_h\|_{H^{m+1}_h}$ using the second statement in Lemma \ref{lem:sobolev_ah}. This gives 
		$$\|e^{(\phi - \varphi^{\rm wkb})/h}[L,\chi]a_h\|_{H_h^m} \leq Ch^J + Ce^{-c/h}. $$
		Using this in \eqref{eq:claim1_step1} shows \eqref{eq:claim1}. 
	\end{proof}

	\section{Application to tunneling}
\label{sec:tunneling}

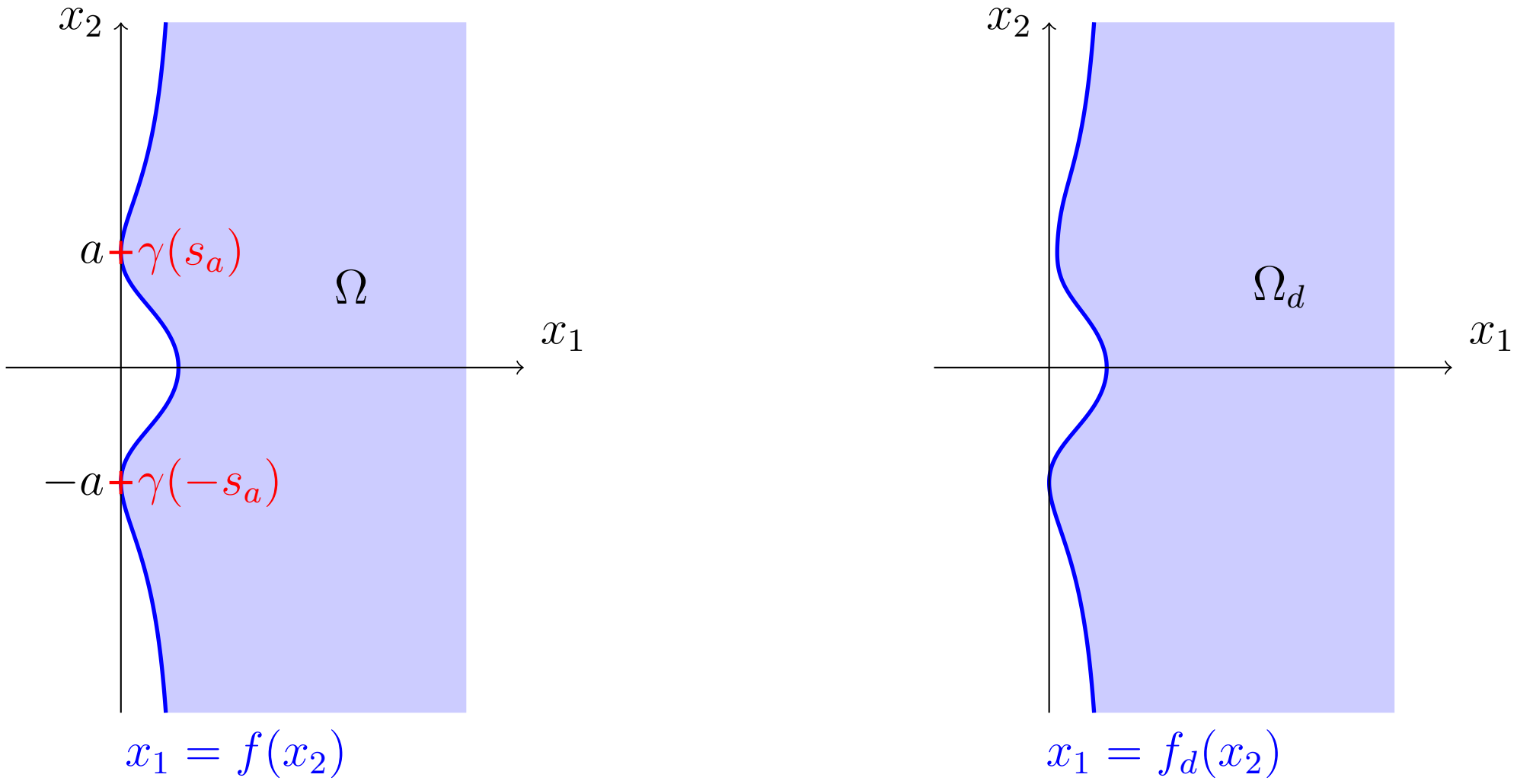
\begin{figure}
		\centering
		\begin{minipage}{0.48\textwidth}
			\begin{tikzpicture}
				\fill[blue!20!white] plot[domain=-3:3,samples=500] ({0.5*((\x*\x - 1)*(\x*\x - 1))/(1+\x*\x*\x*\x)},{\x}) -- (3,3)--(3,-3)--cycle;
				\draw[blue,line width=1] plot[domain=-3:3,samples=500] ({0.5*((\x*\x - 1)*(\x*\x - 1))/(1+\x*\x*\x*\x)},{\x});
				\node at (2,0.7) {$\Omega$};
				\draw[->] (-1,0)--(3.5,0) node[above right] {$x_1$};
				\draw[->] (0,-3)--(0,3) node[left] {$x_2$};
				\tikzmath{\x1 = -2.5; \y1= \x1*\x1; \z1 = \y1*\y1; \Ax = 0.5*(\y1-1)*(\y1-1)/(1+\z1);\r=0.8; \Ay=\x1; \tx = \r*0.5*4*\x1*\z1/((1 + \z1)*(1+\z1); \ty = \r; \Bx = \Ax - \r*\ty; \By=\Ay+\r*\tx);\Cx = \Ax + \r*\tx; \Cy = \Ay + \r*\ty;}
				\node[left] at (0,1) {$a$};
				\node[left] at (0,-1) {$-a$};
				\draw[red,line width=0.8pt] (-0.1,1)--(0.1,1);
				\draw[red,line width=0.8pt] (0,0.9)--(0,1.1);
				\draw[red,line width=0.8pt] (-0.1,-1)--(0.1,-1);
				\draw[red,line width=0.8pt] (0,-0.9)--(0,-1.1);
				\node[right,red] at (0,1) {$\gamma(s_a)$};
				\node[right,red] at (0,-1) {$\gamma(-s_a)$};
				\node[blue,below] at (1,-3) {$x_1 = f(x_2)$};
			\end{tikzpicture}
		\end{minipage}
		\begin{minipage}{0.48\textwidth}
			\begin{tikzpicture}
				\fill[blue!20!white] plot[domain=-3:3,samples=500] ({0.5*((\x*\x - 1)*(\x*\x - 1))/(1+\x*\x*\x*\x) + 0.07*exp(-8*(\x - 1)*(\x - 1))},{\x}) -- (3,3)--(3,-3)--cycle;
				\draw[blue,line width=1] plot[domain=-3:3,samples=500] ({0.5*((\x*\x - 1)*(\x*\x - 1))/(1+\x*\x*\x*\x) + 0.07*exp(-8*(\x - 1)*(\x - 1))},{\x});
				\node at (2,0.7) {$\Omega_d$};
				\draw[->] (-1,0)--(3.5,0) node[above right] {$x_1$};
				\draw[->] (0,-3)--(0,3) node[left] {$x_2$};
				\tikzmath{\x1 = -2.5; \y1= \x1*\x1; \z1 = \y1*\y1; \Ax = 0.5*(\y1-1)*(\y1-1)/(1+\z1);\r=0.8; \Ay=\x1; \tx = \r*0.5*4*\x1*\z1/((1 + \z1)*(1+\z1); \ty = \r; \Bx = \Ax - \r*\ty; \By=\Ay+\r*\tx);\Cx = \Ax + \r*\tx; \Cy = \Ay + \r*\ty;}
				\node[blue,below] at (1,-3) {$x_1 = f_d(x_2)$};
			\end{tikzpicture}
			
%
%
%
%
%
%
%
%
%
%
%
%
%
%
%
		\end{minipage}
		\caption{Left: The double-well domain $\Omega$. Right: the sealed domain $\Omega_d$.}
		\label{fig:double_well}
	\end{figure}

	We conclude this work by briefly presenting an application of Theorem \ref{thm:main_part1} to tunneling. We consider a ``double-well domain'' $\Omega$, which is symmetric about the $x_2$-axis, such as the one depicted in Figure \ref{fig:double_well}, that is, $\Omega$ is analogous an admissible domain (Definition \ref{def:admissible}), but now with two leftmost points. More precisely, $\Omega = \{(x_1,x_2) \in \R^2 \,\mid\, x_1 > f(x_2) \}$ for some even function $f \in C^\infty_{\rm bounded}(\R)$, $f \geq 0$, with exactly two non-degenerate minima, $f(\pm a) = 0$. We again consider the unbounded operator $\mathscr{L}(h) = -h^2 \Delta + x_1$ with the domain $\mathrm{D}_{\mathscr{L}}$ defined as before, and introduce the parametrization $\gamma$ of $\partial \Omega$ and the functions $V$, $\alpha$ and $\omega$ as in \eqref{eq:defValpha}--\eqref{eq:def_omega}. Let $s_a > 0$ be the unique positive number such that $\gamma(s_a) = (a,0)$. 
	\begin{theorem}
		\label{thm:tunnel}
		Given $A > 0$, there exists $R > 0$ such that, if $\Omega$ is a double-well domain with an $R$-flat boundary and such that $s_a \leq A$, then the two smallest eigenvalues of $\mathscr{L}(h)$ satisfy
		$$\lambda_2(h) - \lambda_1(h) \sim c_0 h^{1/2} e^{-S(h)/h}$$
		where $S(h) = \int_{-s_a}^{s_a} \sqrt{V(u)}\,du + |z_1|h^{2/3} \int_{-s_a}^{s_a} \frac{\omega(u)^{2/3} - 1}{\varphi_0'(u)}\,du$ and $c_0$ is given by
		$$c_0=4\sqrt{\frac{V(0)}{\pi}}\left(\frac{V''(-s_a)}{2}\right)^{\frac14}\exp\left(-\int_{-s_a}^0 \frac{(\sqrt{V})'-\sqrt{\frac{V''(-s_a)}{2}}}{\sqrt{V}}\, {\rm d} u\right)\,.$$
	\end{theorem} 
	
	For the sake of conciseness, we only give an outline of the proof, especially since the method of proof is classical (for instance, see  \cite{helffer1984multiple,dimassi1999spectral,bonnaillie2017semiclassical,duraffour2025example,AFHR2025}). We introduce an admissible domain $\Omega_d \subset \Omega$ by ``sealing the top well'', \emph{i.e.}, $\Omega_d = \{(x_1,x_2) \in \R^2 \,\mid\, x_1 > f_d(x_2)\}$ where $f_d = f + \Sigma$ and $\Sigma \in C^\infty_c(\R)$, $\Sigma \geq 0$, $\Sigma(a) > 0$, $\supp \Sigma_d \subset [a-\eta,a+\eta]$ with $\eta$ small enough (see Figure \ref{fig:double_well}). Let  $\mathscr{L}_d(h)$ be the Dirichlet realization of $-h^2 \Delta + x_1$ on $\Omega_d$ and let $\Psi_d(h)$ be its groundstate, with $\lambda_d(h)$ the associated eigenvalue. Let $\chi_d$ be a smooth function depending only on $x_2$ and such that $0 \leq \chi_d \leq 1$, $\chi_d(x_2) = 1$ for $x_2 \in (-\infty,a - 2\eta]$ and $\chi_d(x_2) = 0$ for $x_2 \in [a - \eta,+\infty)$. By construction, $\chi_d$ vanishes on $\Omega \setminus \Omega_d$, hence $\chi_d \Psi_d$ can be extended by zero into an element of $H^2(\Omega) \cap H^1_0(\Omega)$, still denoted by $\chi_d \Psi_d$. We also put $(\chi_u \Psi_u)(x_1,x_2) := (\chi_d \Psi_d)(x_1,-x_2)$ and denote by $\Omega_u$ the symmetric of $\Omega_d$ about the horizontal axis. 
	
	As a starting point, we admit the following ``interaction formula"
	$$\lambda_2(h) - \lambda_1(h) = 2\big \langle (\mathscr{L}(h) - \lambda_d(h))(\chi_d \Psi_d),(\chi_u \Psi_u) \big \rangle_{L^2(\Omega)} + O(e^{-C/h})$$
	where $C > S(0)$. This can be shown by (i) writing the matrix of $\mathscr{L}(h)$ on the space $\Pi(h) \textup{Span}(\{\chi_d \Psi_d,\chi_u \Psi_u\})$, where $\Pi(h)$ is the spectral projection on the eigenspace associated to the two smallest eigenvalues of $\mathscr{L}(h)$ (counted with multiplicity), and (ii) using that $\Pi(h) (\chi_d\Psi_d) = \chi_d \Psi_d + O(e^{-\frac{C}{2h}})$ for some $C > S(0)$, as can be shown by using an Agmon estimate with respect to the weight $(1- \varepsilon)\varphi_0$ in the tube $\Omega_R$ (see Proposition \ref{prop:tangential_ellipticity} and Corollary \ref{cor:subsolution_simple}), and the crude Agmon estimate in the $x_1$ variable outside $\Omega_R$ (see Proposition \ref{prop:Agmon_x1}). 
	
	It turns out that the leading term $w(h) := 2\big \langle (\mathscr{L}(h) - \lambda_d(h))(\chi_d \Psi_d),(\chi_u \Psi_u) \big \rangle_{L^2(\Omega)}$ can be expressed in a more explicit way via the following integration by parts argument (see also \cite[eq.~(2.25)]{helffer1984multiple} and \cite[Lemma 5.13]{AFHR2025}). 
	\begin{proposition}[Wronskian argument]
		\begin{equation}
			\label{eq:wronskien_arg}
			w(h) = -4h^2\int_{f(0)}^{+\infty}  \Psi_d(x_1,0)\partial_{x_2} \Psi_d(x_1,0)\,dx_1.
		\end{equation}
	\end{proposition}
	\begin{proof}
		Let $\widetilde{\Psi}_d,\widetilde{\Psi}_u \in H^1_0(\Omega)$ be such that $\widetilde{\Psi}_d \equiv \Psi_d$ and $\widetilde{\Psi}_u \equiv \Psi_u$ on $\supp \chi_d'$. Then, using integration by parts, the fact that $\chi_d \mathscr{L} = \chi_d \mathscr{L}_d$, $\chi_u \equiv 1$ on $\supp \partial_{x_2} \chi_d$, and that $\chi_d$ only depends on $x_2$, 
		\begin{align*}
			w(h) &= 2\big\langle [-h^2\partial_{x_2}^2,\chi_d] \widetilde{\Psi}_d, \widetilde{\Psi}_u\big\rangle_{L^2(\Omega)}\\
			&= 2h^2 \big\langle \partial_{x_2} \chi_d, (\partial_{x_2}\widetilde{\Psi}_d) \widetilde{\Psi}_u - \widetilde{\Psi}_d(\partial_{x_2} \widetilde{\Psi}_u) \big \rangle\\
			& = 2h^2 \int_{-\infty}^{\infty} \chi_d'(x_2) W(x_2)\,dx_2
		\end{align*}
		where $W(x_2) := \int_{f(x_2)}^{+\infty}  [(\partial_{x_2}\widetilde{\Psi}_d) \widetilde{\Psi}_u - \widetilde{\Psi}_d(\partial_{x_2} \widetilde{\Psi}_u)](x_1,x_2) \,dx_1$. We claim that $W(x_2)$ is constant on $\supp \chi_d'$. Assuming that this is true, we obtain 
		$$w(h) = 2 h^2 W(0) \int_{-\infty}^{\infty} \chi_d'(x_2)\,dx_2 = 2h^2 W(0) (\chi_d(+\infty)- \chi_d(-\infty)) = -2h^2 W(0).$$
		The identity \eqref{eq:wronskien_arg} follows by recalling that $\Psi_u(x_1,x_2) = \Psi_d(x_1,-x_2)$. 
		
		To prove the claim, we compute
		\begin{align*}
			W'(x_2) &= \overbrace{[(\partial_{x_2}\widetilde{\Psi}_d) \widetilde{\Psi}_u - \widetilde{\Psi}_d(\partial_{x_2} \widetilde{\Psi}_u)](f(x_2),x_2)}^{= 0} \cdot f'(x_2)\\
			& \qquad + \int_{f(x_2)}^{\infty} [(\partial^2_{x_2}\widetilde{\Psi}_d) \widetilde{\Psi}_u - \widetilde{\Psi}_d(\partial^2_{x_2} \widetilde{\Psi}_u)](x_1,x_2) \,dx_1
		\end{align*}
		where the first term in the right-hand side vanishes since $\widetilde{\Psi}_d,\widetilde{\Psi}_u \in H^1_0(\Omega)$ and ${(f(x_2),x_2) \in \partial \Omega}$. Moreover, since $\supp \chi_d' \subset \Omega_d \cap \Omega_u$, we have $(-h^2 \Delta + x_1) \widetilde{\Psi}_d = \lambda_d(h) \widetilde{\Psi}_d$ on $\supp \chi_d'$, and by symmetry, $(-h^2 \Delta + x_1) \widetilde{\Psi}_u = \lambda_d(h) \widetilde{\Psi}_u$. Thus, 
		$$W'(x_2) = -\int_{f(x_2)}^{\infty} [(\partial^2_{x_1}\widetilde{\Psi}_d) \widetilde{\Psi}_u - \widetilde{\Psi}_d(\partial^2_{x_1} \widetilde{\Psi}_u)](x_1,x_2) \,dx_1$$
		and integration by parts shows that this is equal to $0$. 
	\end{proof}
	To conclude the proof of Theorem \ref{thm:tunnel}, it remains to replace $\Psi_d$ in \eqref{eq:wronskien_arg} by the WKB Ansatz constructed in \S\ref{sec:WKB} (only keeping the leading term), and use Theorem \ref{thm:main_part1} to control the errors caused by this approximation. 
		
	\appendix
	
	\section{Tubular coordinates}
	\label{app:tube}
	
	\begin{proof}[Proof of Lemma \ref{lem:tubular} and Lemma \ref{lem:penetration_depth}]
	For $R$ large enough (observing that $\vec n(0) = - \vec e_1$),
	$$R^{-2} \geq |\vec n(s) - \vec n(0)|^2 = \vec |\vec n(s) + \vec e_1|^2 \geq  2 + 2 n_1(s)$$ 
	and it follows that
	\begin{equation}
		\label{eq:bornes_n1n2}
		|\vec n(s) \cdot \vec e_1| \geq 1 - R^{-2}\,, \quad |\vec n(s)\cdot \vec e_2| \leq \sqrt{2}R^{-1} \qquad \forall s \in\R.
	\end{equation}
	But since $|\gamma'| = 1$ and $\gamma' \cdot \vec n =0$, and using condition (i) of Definition \ref{def:Rflat}, we also have
	\begin{equation}
		\label{eq:bornes_gamma1gamma2}
		|\gamma'(s) \cdot \vec e_1| \leq \sqrt{2}R^{-1}\,, \quad \gamma'(s) \cdot \vec e_2 \geq 1 - R^{-2} \qquad \forall s \in\R.
	\end{equation}
	Thus, denoting $\vec u(s,t) := \frac{\partial X}{\partial s}(s,t)$ and $\vec v(s,t) := \frac{\partial X}{\partial t}(s,t)$, we see that
	\begin{align*}
		|\textup{det}(\vec u(s,t),\vec v(s',t'))|
		& = \left|\begin{array}{cc}
			(1 - t \kappa(s))\gamma'(s) \cdot \vec e_1 & n(s') \cdot \vec e_1\\
			(1 - t \kappa(s)) \gamma'(s) \cdot \vec e_1 & n(s') \cdot \vec e_2
		\end{array}\right|\\
		& = |1 - t \kappa(s)| \cdot \left| \begin{array}{cc}
			\gamma'(s) \cdot \vec e_1 & n(s') \cdot \vec e_1 \\
			\gamma'(s)\cdot \vec e_2 & n(s')\cdot \vec e_2 \\
		\end{array}\right|\\
		& \geq \frac12\left|(1 - R^{-2})^2 - 2R^{-2}\right|
	\end{align*}
	for any $(s,t),(s',t') \in \R \times [0,\frac{R}{2}]$. 
	Hence, choosing $R$ large enough ensures that there exists $c_0 > 0$ such that 
	\begin{equation}
		\label{eq:free}
		|\det (\vec u(s,t),\vec v(s',t'))| \geq c_0 > 0 \qquad \textup{for all } (s,t),(s',t')\in \R \times [0,\tfrac{R}{2}].
	\end{equation}
	This implies that $X$ is injective on $\R \times [0,\tfrac{R}{2}]$: indeed, by the mean value theorem,
	$$X(s,t) - X(s',t') = X(s,t) - X(s,t') + X(s,t') - X(s',t')= \vec u(s,\tau)(t-t') + \vec v(\sigma,t') (s-s')$$
	for some $(\tau,\sigma) \in \R \times [0,\tfrac{R}{2}]$; thus $X(s,t) = X(s',t')$ is only possible if $t-t' = s-s' = 0$ since $\vec u(s,\tau)$ and $\vec v(\sigma,t')$ is a free family of $\R^2$ by \eqref{eq:free}. Moreover, taking $s = s'$ and $t = t'$ in \eqref{eq:free} shows that the differential of $X$ is everywhere invertible on $\R \times (0,\tfrac{R}{2})$; thus, by the global inversion theorem, $X$ is a smooth diffeomorphism from $\R \times (0,\tfrac{R}{2})$ over its image $\Omega_{R}$. 
	
	Let us now show that $\Omega_{R} \subset \Omega$ by contradiction, \emph{i.e.}, suppose that there exists $(s,t) \in \R \times (0,\tfrac{R}{2})$ such that $X(s,t) \notin \Omega$. Since $X(s,\tau) \in \Omega$ for $\tau> 0$ small enough, it follows by continuity that there exists $t_0 > 0$ such that $X(s,t_0) \in \partial \Omega$, that is,
	$X(s,t_0) = X(s_0,0)$ for some $s_0 \in \R$. But this contradicts the injectivity of $X$ on $\R \times [0,\tfrac{R}{2}]$ shown above.  
	
	Finally, let $\vec p \in \Omega \setminus \Omega_{R}$. 
	We can find at least one orthogonal projection of $\vec p$ on $\partial \Omega$, \emph{i.e.}, a pair $(s_0,t_0)$ such that $\vec p = X(s_0,t_0)$. Since $\vec p \notin \Omega_{R}$, we must have $t_0 \geq \tfrac{R}{2}$.  Hence, using  \eqref{eq:bornes_n1n2}  and choosing $R_0 \geq \frac{1}{\sqrt{\varepsilon}}$, 
	$$\vec p \cdot \vec e_1 \geq t_0 |\vec n(s_0) \cdot \vec e_1| - |\gamma(s_0)\cdot \vec e_1| \geq \frac{R}{2}(1 - R^{-2})- \|\gamma \cdot \vec e_1\|_\infty \geq (1 - \varepsilon) \tfrac{R}{2} - 1,$$
	showing \eqref{eq:penetrate}. 	
	\end{proof}

	\section{Elliptic regularity of $L(h)$}
	\label{sec:elliptic_regularity}	
	
	In this appendix, we prove the estimate
	\begin{equation}
	\label{eq:elliptic_regularity}
	\|u\|_{H^{M+2}_h} \leq C \|L(h)u\|_{H^M_h} + \|u\|_{L^2}
	\end{equation}
	for all $u \in H^1_0(\R \times (0,\frac{R}{2})) \cap H^{M+2}_h(\R \times (0,\frac{R}{2}))$, where throughout this paragraph, $C$ denotes a generic constant independent of $h$ small enough and $u$. The argument closely follows \cite[Theorem 4.18]{mclean2000strongly}, but we make the minor adjustments required to obtain an estimate on the whole domain $\R \times (0,\tfrac{R}{2})$ and capture the dependence in the semiclassical parameter $h$. We only need to show this estimate when $u$ belongs to the set $X^\infty$ of elements of $H^1_0(\R \times (0,\tfrac{R}{2}))$ that are the restriction to $\R \times (0,\tfrac{R}{2})$ of a smooth compactly supported function on $\R^2$. Indeed, this set of functions is dense in $\mathrm{D}_L(R)$ (this follows from \cite[Lemma 3.5]{AFHR2025b}). 
	
	We denote by $\textup{Diff}^\ell_h$ the vector space of smooth semiclassical partial differential operators of order $\ell$ on $\R^2$, \emph{i.e.}, operators of the form
	$$P(h) = \sum_{|\alpha|\leq \ell} a_\alpha(s,t) (hD_s)^{\alpha_1} (hD_t)^{\alpha_2},$$ 
	where $a_\alpha: \R^2 \to \R$ is a bounded smooth function with bounded derivatives for all $|\alpha|\leq \ell$. 
	The main ingredient of the proof is that if $P \in \textup{Diff}_h^{\ell_P}$ and $Q \in \textup{Diff}_h^{\ell_Q}$, then $PQ \in \textup{Diff}_h^{\ell_P+ \ell_Q}$, $\frac{1}{h}[P,Q] \in \textup{Diff}_h^{\ell_P + \ell_Q -1}$, and $\|P(h) u\|_{H^M_h} \leq C\|u\|_{H^{M+\ell_P}_h}$.

	We start by noting that for $u \in H^1_0(\R \times (0,\frac{R}{2})) \cap H^2(\R \times (0,\frac{R}{2}))$, the explicit expression of the quadratic form associated to $L(h)$ gives
	$$\langle L(h) u,u\rangle \geq \|(hD_t)u\|^2_{L^2} + \|(m^{-1/2}(hD_s)m^{-1/2})^2 u\|^2_{L^2} - Ch^2 \|u\|^2_{L^2}.$$
	Since $m$ is smooth and bounded below by $\frac12$, it follows that 
	$$\|u\|^2_{H^1_h} \leq C \left(\langle L(h)u,u\rangle + \|u\|^2_{L^2}\right).$$
	We apply this result to $v := hD_s u$, which also satisfies the Dirichlet condition (since the direction of differentiation is tangential to the boundary), hence belongs to $H^1_0(\R \times (0,\frac{R}{2}))$. This gives
	\begin{align*}
	\|(hD_s)u\|^2_{H^1_h} &\leq C \left(\big\langle L(h)u,(hD_s)^2u\big\rangle + \big\langle [L(h),(hD_s)]u,(hD_s)u\big\rangle + \|(hD_s)u\|_{L^2}\right)\\
	& \leq C \left(\|L(h) u\|^2_{L^2} + \|u\|^2_{H^1_h} +  \|u\|^2_{L^2}\right) + \frac{1}{2} \|(hD_s)^2 u\|_{L^2}
	\end{align*}
	Absorbing the last term in the left-hand side and using the previous bound on the $H^1_h$ norm, this gives
	$$\|(hD_s) u\|^2_{H^1_h} \leq C \left(\langle L(h)u,u\rangle + \|u\|^2_{L^2}\right).$$
	Next, writing
	\begin{equation}
	\label{eq:mclean_second_trick}
	(hD_t)^2 u = L(h) u - m^{-2}(hD_s)^2 u + hR(h) u
	\end{equation}
	where $R(h)\in \textup{Diff}_h^{1}$, we also deduce that
	$$\|(hD_t)^2 u\|_{L^2}^2 \leq C \left(\|L(h) u\|^2_{L^2} + \|u\|^2_{L^2}\right),$$
	and thus, by summing the two previous estimates, 
	$$\|u\|^2_{H^2_h} \leq C \left(\|L(h) u\|^2_{L^2} + \|u\|^2_{L^2}\right).$$
	
	To obtain the estimate in the $H^{M+2}$ norm, the proof proceeds by induction. Assume that \eqref{eq:elliptic_regularity} holds for all $M \leq M_0$. On the one hand, we can apply this estimate to $v := (hD_s) u$ and use that $\frac{1}{h}[L(h),(hD_s)] \in \textup{Diff}_h^{1}$ to 
	to obtain 
	\begin{align*}
	\|(hD_s) u\|_{H_h^{M_0+2}} &\leq C \left(\|(hD_s)L(h) u\|_{H_h^{M_0}} + \|u\|_{H_h^{M_0+1}} + \|u\|_{L^2}\right)\\
	& \leq C(\|L(h)u\|_{H^{M_0+1}_h} + \|u\|_{L^2}).
	\end{align*}
	On the other hand, applying $(hD_t)^{M_0+1}$ on both sides of \eqref{eq:mclean_second_trick}, we see that 
	$$(hD_t)^{M_0 + 3}u = (hD_t)^{M_0+1}L(h) +  P(h)(hD_s) + hQ(h)$$
	where $P,Q \in \textup{Diff}_h^{M_0+2}$. Hence, using the previous estimate on $\|(hD_s)u\|_{H_h^{M_0+2}}$, 
	\begin{align*}
	\|(hD_t)^{M_0+3}u\|_{L^2} &\leq C \left(\|L(h) u\|_{H_h^{M_0+1}} + \|(hD_s) u\|_{H^{M_0+2}_h} + \|u\|_{H_h^{M_0+2}}\right)\\
	& \leq C(\|L(h)u\|_{H^{M_0+1}_h} + \|u\|_{L^2}).
	\end{align*}
	We thus control all derivatives of $u$ up to order $M_0 + 3$, completing the induction.

	\section{Agmon geodesics in domains with $R$-flat boundaries}
	
	Here, we give a sketched proof of the following result:
	\begin{proposition}
		If $\Omega$ is an admissible domain with an $R$-flat boundary for $R > 4$, then for any two points $A,B \in \partial \Omega$, the infimum 
		$$d(A,B) := \inf \left\{ \int_{0}^1 |\gamma'(t)|\sqrt{\gamma(t)\cdot e_1}\,dt \,\,\Big| \,\,\gamma : [0,1] \to \overline{\Omega} \textup{ is piecewise $C^1$ and } \gamma(0) = A,\, \gamma(1) = B\right\}$$
		is attained for a path $\gamma$ lying entirely in $\partial \Omega$. 
	\end{proposition}
	\begin{proof}[Sketch of the proof]
		The argument proceeds in two steps. In the first step, we show that given any path $\gamma$ joining $A$ and $B$, there is a path $\widetilde{\gamma}$ at least as short as $\gamma$, that stays in a tubular neighborhood of $\partial \Omega$. In the second step, we use tubular coordinates to prove that of all paths staying in the tubular neighborhood, the one remaining on the boundary is the shortest.
		
		The first step can be shown using the fact that the tubular neighborhood $\Omega_R$ (defined in \S \ref{sec:tube}) contains a vertical line $x_1 = a$ for some $a > 1$ whenever $R > 4$ (this follows from Definition \ref{def:admissible} and Lemma \ref{lem:penetration_depth}). If the path $\gamma$ contains a segment $\gamma_1$ situated to the right of this vertical line, with endpoints on the line, then the length $\ell(\gamma_1,\sqrt{x_1}dx_1dx_2)$ of this segment in the Agmon metric satisfies
		$$\ell(\gamma_1,\sqrt{x_1}dx_1d_x2) \geq \sqrt{a}\ell(\gamma_1,dx_1dx_2) = \ell(\widetilde{\gamma}_1,\sqrt{x_1}dx_1dx_2)$$
		where $\widetilde{\gamma}_1$ is the straight-line path joining the end-points of $\gamma_1$. Thus, replacing all such segments by the corresponding straight-lines, we obtain a shorter path which remains in $\overline{\Omega_R}$. 
		
		For the second step, we simply remark that if $\gamma : [0,1] \to \R \times [0,\tfrac{R}{2}]$, $\gamma(u) = (s(u),t(u))$ joins two points $A = (s_A,0)$ and $B = (s_B,0)$, then the path $\widetilde{\gamma}(u) := (s(u),0)$ also joins $A$ and $B$, but is shorter since
		\begin{align*}
			\ell(\gamma,\sqrt{V(s) + t\alpha(s)}dsdt) &= \int_{0}^1 \sqrt{s'(u)^2 + t'(u)^2} \sqrt{V(s(u)) + t(u) \alpha(s(u))}du\\
			& \geq \int_{0}^1 \sqrt{s'(u)^2} \sqrt{V(s(u))}du = \ell(\widetilde{\gamma},\sqrt{V(s) + t\alpha(s)}dsdt)
		\end{align*}
		since $t\alpha(s) \geq 0$ for all $(s,t) \in \R \times [0,\tfrac{R}{2}]$. 
	\end{proof}

	\label{app:geodesics}
	
	\bibliographystyle{abbrv}
	\bibliography{biblio.bib}
	
\end{document}